\documentclass[reqno, 12pt]{amsart}
\usepackage{amsmath,amssymb,mathrsfs,amsthm,amsfonts,mathtools}
\usepackage[inline]{enumitem}
\usepackage[dvipsnames]{xcolor}
\usepackage{graphicx} 
\usepackage{amsthm}

\usepackage{tikz}
\tikzset{
	diagram line/.style={draw,line width=0.9pt},
	diagram vertex/.style={circle,fill,inner sep=1.4pt}
}
\usepackage[paper=letterpaper,margin=1in]{geometry}
\usetikzlibrary{decorations.pathmorphing}

\definecolor{hypercolor}{HTML}{003399}
\usepackage{hyperref}
 	
\hypersetup{colorlinks=true, linkcolor=hypercolor,citecolor=hypercolor}

\usepackage{newtxtext}

\numberwithin{equation}{section}
\allowdisplaybreaks

\newcommand{\e}{\varepsilon}
\newcommand{\vecs}{\vec{s}}
\newcommand{\vect}{\vec{t}}
\newcommand{\vecx}{\vec{x}}
\newcommand{\vecy}{\vec{y}}
\newcommand{\vecalpha}{\vec{\alpha}}
\newcommand{\yc}{y_\mathrm{c}}
\newcommand{\yr}{y_\mathrm{r}}

\newcommand{\sfY}{\mathsf{Y}}
\newcommand{\sfZ}{\mathsf{Z}}
\newcommand{\tilsfZ}{\tilde{\mathsf{Z}}}
\newcommand{\hatsfZ}{\widehat{\mathsf{Z}}}
\newcommand{\calZ}{\mathcal{Z}}

\renewcommand{\c}{\mathrm{c}}
\renewcommand{\r}{\mathrm{r}}
\newcommand{\ic}{\mathrm{i}}
\newcommand{\fc}{\mathrm{f}}
\newcommand{\lag}{\mathrm{L}}
\newcommand{\gd}{{\scriptscriptstyle\mathrm{gd}}}

\newcommand{\model}{{\scriptscriptstyle\mathrm{model}}}
\newcommand{\shf}{{\scriptscriptstyle\mathrm{SHF}}}

\newcommand{\ham}{\mathcal{H}}

\newcommand{\jfn}{\mathsf{j}}

\newcommand{\Molli}{\Phi}
\newcommand{\hk}{\mathsf{k}}
\newcommand{\img}{\mathbf{i}}

\newcommand{\R}{\mathbb{R}}

\newcommand{\vb}{\,|\,}
\newcommand{\Vb}{\,\big|\,}
\newcommand{\VB}{\,\Big|\,}
\newcommand{\bk}[1]{\langle #1\rangle}
\newcommand{\Bk}[1]{\big\langle #1\big\rangle}
\newcommand{\BK}[1]{\Big\langle #1\Big\rangle}
\newcommand{\cdott}{\hspace{2pt}\cdot\hspace{2pt}}

\renewcommand{\Pr}{\mathrm{P}}
\newcommand{\ind}{1}				
\renewcommand{\d}{\mathrm{d}}
\newcommand{\D}{\mathrm{D}}

\renewcommand{\hat}{\widehat}

\newcommand{\be}{\begin{equation}}
\newcommand{\ee}{\end{equation}}
\newcommand{\bea}{\begin{eqnarray}}
\newcommand{\eea}{\end{eqnarray}}

\theoremstyle{remark}
\newtheorem*{remark}{Remark}

\title{Weak noise large deviations of the 2d stochastic heat equation}

\author{Pierre Le Doussal}
\address{Laboratoire de Physique de l'\'Ecole Normale Sup\'erieure, ENS, Universit\'e PSL, CNRS, Sorbonne Universit\'e, Universit\'e Paris-Cit\'e, 75005 Paris, France}
\email{ledou@lpt.ens.fr}

\begin{document}
\begin{abstract}

We study the weak-noise large deviations of the stochastic heat
equation (SHE) $\partial_tZ=\frac12\nabla^2Z+\beta_\e\xi_\e Z$ in its
marginal dimension $d=2$, with space-time white noise $\xi_\e$
mollified on scale $\e$. Equivalently, $Z$ is the continuum directed-polymer partition
function, and $\log Z$ the Cole--Hopf solution of the 2d KPZ equation. We consider
$H=\log\int\d x\,f(x)Z(T,x)$ for a fixed test function $f$. In the
subcritical regime $\beta_\e^2=\beta_0^2/\log\e^{-1}$,
$\beta_0^2<2\pi$, we argue diagrammatically that, once ultraviolet
bubble chains are resummed into effective vertices, the leading
cumulants of $e^H$ are tree diagrams, so that
$P(H)\sim\exp[-(1-\beta_0^2/2\pi)\phi_0(H)/\beta_\e^2]$ as $\e\to0$.
The tree rate function $\phi_0$ is given by an imaginary-time 2d
nonlinear Schr\"odinger system, equivalently by an optimal-control
problem, and the same argument shows that it governs the weak-disorder
limit $\theta\to-\infty$ of the Critical 2d Stochastic Heat Flow, at
speed $|\theta|/4\pi$. For flat initial data we prove that
$\phi_0(H)=c_\gd H+O(\log H)$ as $H\to+\infty$, with a universal slope
$c_\gd=5.8504\ldots$, the mass of the Townes soliton. Through the tree
reduction, this leads to a power-law upper tail for $Z$; $c_\gd$ is
also the threshold for large bound states of the attractive 2d Bose
gas. For the lower tail, a collapsing optimal fluctuation gives
$\phi_0(H)\leq(\frac{4\pi}{3}+o(1))|H|^3/(\log|H|)^2$ as
$H\to-\infty$, which we conjecture to be sharp. Exact symmetries and a numerical solution of the deterministic
variational problem show that the optimal upper-tail history is built
on a Townes profile with a time-dependent scale, and suggest no
$\log H$ term.
At a physical level, the subcritical regime and the
weak-disorder limit appear as two windows of a single
renormalization-group flow. We use this picture to discuss typical
fluctuations, cumulants and the crossover to strong coupling, with
implications for coarse-grained KPZ heights, the Critical 2d KPZ
Process, vortex lines and exciton-polariton condensates.

\end{abstract}

\maketitle

\section{Introduction}
\label{s.intro}

\subsection{The KPZ equation, the SHE, and the marginal dimension \texorpdfstring{$d=2$}{d=2}}
\label{s.intro.kpz}

The Kardar--Parisi--Zhang (KPZ) equation \cite{kardar1986dynamic} is a basic model for randomly
growing interfaces and, through the Cole--Hopf transformation, is
closely related to the stochastic heat equation (SHE) and to directed
polymers in random media, for reviews see e.g.
\cite{halpinhealy1995kinetic,quastel2012introduction,
ledoussal2026dynamic}. In general spatial dimension $d$, one may write the spatially
regularized KPZ equation as
\begin{align}
	\label{e.intro.kpz.general}
	\partial_t h
	=
	\nu \nabla^2 h
	+
	\frac{\lambda}{2}|\nabla h|^2
	+
	\sqrt{2D}\,\xi_{\e} ,
\end{align}
where $\xi_\e$ is a space-time white noise mollified in space on a
microscopic scale $\e$, normalized as in \eqref{e.xi.e} below. The
strength of the nonlinearity at that scale is measured by the
dimensionless bare coupling \cite{kardar1986dynamic}
\begin{align}
	\label{e.intro.g.general}
	g_{\rm KPZ}
	:=
	\frac{\lambda^2D}{\nu^3}\,
	\e^{\,2-d}.
\end{align}
Simple power counting shows that the effective coupling at a scale
$r\gg\e$ behaves as $g_{\rm KPZ}(r/\e)^{2-d}$. For $d<2$ the
nonlinearity thus grows under coarse graining: at large scales the
fluctuations are no longer described by the linear Edwards--Wilkinson
equation, obtained for $\lambda=0$, but by the strong-coupling KPZ
behavior. For $d>2$, a weak nonlinearity instead decreases under
coarse graining, so that there is a weak-coupling phase, in which the
large-scale fluctuations are of Edwards--Wilkinson type, separated
from the strong-coupling rough phase by a roughening transition
\cite{kardar1986dynamic,frey1994two}; the existence of this
weak-disorder phase in $d\geq3$ is also established rigorously for the
associated continuous directed polymer/SHE \cite{mukherjee2016weak}.
The case $d=2$ is marginal: power counting is inconclusive, and the
dynamical renormalization group (RG)
\cite{kardar1986dynamic,frey1994two} shows that the effective coupling still
grows, but only logarithmically with the scale. 

Throughout this paper we use the normalization $\nu=1/2$, $\lambda=1$
and $2D=\beta^2$. The Cole--Hopf transformation $h_\e=\log Z_\e$ then
maps \eqref{e.intro.kpz.general}, after the usual deterministic
renormalization, onto the SHE
\begin{align}
	\label{e.intro.she}
	\partial_t Z_\e
	=
	\frac12\nabla^2 Z_\e
	+
	\beta\, \xi_\e Z_\e ,
\end{align}
where the noise is white in time and mollified in space on scale
$\e$:
\begin{align}
	\label{e.xi.e}
	\bk{\xi_\e(t,x)\xi_{\e}(s,y)}
	=
	\delta(t-s)\delta_\e(x-y),
	\qquad
	\delta_\e(x)
	=
	\e^{-d}\Molli(\tfrac{x}{\e}),
\end{align}
for a smooth, nonnegative $\Molli$ that decays sufficiently fast and is
normalized by $\int \d x\,\Molli(x)=1$. The solution $Z_\e$ is also the
partition function of a directed polymer in a random environment. In
this normalization $g_{\rm KPZ}=4\beta^2\e^{2-d}$. For fixed $\beta$, the effective coupling becomes of order one at a
crossover time $t_\times$, with corresponding length
$\ell_\times=\sqrt{t_\times}$, which separates Edwards--Wilkinson
fluctuations for $t\ll t_\times$ from the nonlinear regime for
$t\gg t_\times$. 

In one spatial dimension, the KPZ equation and the associated SHE are
by now understood at a remarkably detailed mathematical level. Among
the landmarks are the derivation of KPZ from weakly asymmetric
particle systems \cite{bertini1997stochastic}, the solution theory for
the singular equation \cite{hairer2013solving}, and the exact-solvable
developments for the equation itself, reviewed in
\cite{corwin2012kardar}. More broadly, the KPZ equation sits at the
center of a vast universality class containing many exactly solvable
models and exhibiting remarkable integrable structures; see, e.g.,
\cite{borodin2016lectures,corwin2014macdonald}. Its universal
$1{:}2{:}3$ large-scale limit, which describes the nonlinear regime
$t\gg t_\times$, is the KPZ fixed point, constructed in
\cite{matetski2021kpz}; in $d=1$, $t_\times\propto1/D^2\propto1/\beta^4$
does not depend on the cutoff.

The situation in $d=2$ is substantially more delicate. There, the
logarithmic growth of the effective coupling gives
\begin{align}
	\label{e.intro.tx}
	t_\times
	\asymp
	\e^2 e^{4\pi/\beta^2},
\end{align}
which is exponentially large at weak noise, but depends on the cutoff
and tends to zero as $\e\to0$ at fixed $\beta$. This is the signature
of marginality: nontrivial continuum limits require a logarithmically
vanishing microscopic disorder strength, whose cumulative effect
nevertheless remains of order one. At fixed $\beta$ and $t\gg t_\times$, the strong-coupling regime is
believed to be described by a two-dimensional counterpart of the KPZ
fixed point, with nontrivial exponents: a roughness exponent
$\chi\simeq0.39$ and a dynamic exponent $z=2-\chi\simeq1.61$, so that
height fluctuations grow as $t^{\chi/z}$ with $\chi/z\simeq0.24$. In
the absence of the exact-solvable and integrable structures of the
one-dimensional theory, this regime is known only from numerical
simulations of growth models and directed polymers
\cite{halpinhealy2012twoplusone,pagnani2015numerical,halpinhealy2015kpz}, and no mathematical construction is available. 

The two-dimensional problem is also of direct physical relevance.
Directed polymers in $2+1$ dimensions describe
vortex lines in type-II superconductors with point disorder, where
$\ell_\times$ is the pinning length, which grows exponentially with
temperature in the thermal depinning regime
\cite{blatter1994vortices,nattermann2000vortex,nelson1990correlations,gorokhov1999marginal,muller2001marginal,ledoussal2010novel}.
More recently, the phase of two-dimensional driven-dissipative
exciton-polariton condensates was shown to obey a KPZ equation
\cite{altman2015two}, and the crossover between Edwards--Wilkinson and
KPZ scaling predicted on scales of order $\ell_\times$
\cite{tang1990multicritical,nattermann1992kinetic} has been observed
upon tuning the effective nonlinearity \cite{fontaine2026crossing};
see also \cite{widmann2026observation,bloch2026comment}.
We return to these systems in Section~\ref{s.outlook}.

From the mathematical point of view, \eqref{e.intro.tx} implies that a
nontrivial continuum limit of the two-dimensional SHE
\eqref{e.intro.she} and KPZ equation \eqref{e.intro.kpz.general}
requires the noise strength to depend on the cutoff, $\beta=\beta_\e$,
with $\e\to0$ at fixed macroscopic times. Such cutoff-dependent
scalings have been the setting of substantial recent mathematical
progress, which we now briefly recall; see
\cite{caravenna2024critical,zygouras2024directed} for broader accounts
and for the associated marginal-disorder picture. One first considers
the \emph{subcritical regime}\footnote{The terms
``subcritical'' and ``critical'' refer here to the scaling
$\beta=\beta_\e$ in $d=2$, with threshold $\beta_0^2=2\pi$; they should
not be confused with the criticality of the roughening transition at fixed $\beta$ which
occurs for $d>2$.},
\begin{align}
	\label{e.beta}
	\beta_\e^2
	=
	\frac{\beta_0^2}{\log \e^{-1}},
	\qquad
	\beta_0^2<2\pi ,
\end{align}
for which $t_\times\asymp\e^{2-4\pi/\beta_0^2}\to\infty$: all
macroscopic times then lie on the Edwards--Wilkinson side of the
crossover. Early work on the renormalized two-dimensional SHE goes back
to \cite{bertini1998two}, and the subcritical regime and its
fluctuations were developed in
\cite{caravenna2017universality,chatterjee2020constructing,
caravenna2020two,gu2020gaussian,nakajima2023fluctuations}.
Consistently with the above picture, the subcritical theory exhibits
Edwards--Wilkinson fluctuations, with a coupling-dependent effective
noise strength.

The threshold $\beta_0^2=2\pi$ is precisely where $t_\times$ becomes
of order one. At this value, the moments of the mollified
two-dimensional SHE were analyzed in \cite{gu2021moments}, leading to
an explicit renormalized delta-Bose-gas semigroup. A finer
second-order tuning around it, parametrized by $\theta\in\mathbb R$,
places the crossover at macroscopic times, and leads to the Critical
2d Stochastic Heat Flow (SHF), a one-parameter family of universal
measure-valued random flows constructed in
\cite{caravenna2023critical}. More recently, the SHF has been
characterized axiomatically and obtained directly as a limit of the
mollified SHE in \cite{tsai2024stochastic}, and the Critical 2d KPZ
Process has been constructed from suitably regularized logarithms of
the SHF \cite{berger2026critical}. For $\beta_0^2>2\pi$, by contrast,
$t_\times\to0$, and no continuum limit is known. In RG language, the two scalings thus probe the weak-coupling part and
the crossover region of a single flow of the effective coupling; see
Remark~\ref{r.shf.rg} and Appendix~\ref{a.rg}.

\subsection{Weak-noise large deviations}
\label{s.intro.wn}

The works recalled above describe scaling limits, typical
fluctuations, moments and the critical objects themselves. Our main goal
here is different: we study order-one weak-noise large deviations of
the two-dimensional SHE, first in the subcritical regime
\eqref{e.beta} and then in the weak-disorder limit of the Critical 2d
SHF. Since $\beta_\e\to0$, the subcritical regime is automatically a
weak-noise regime. We first recall what is known about weak-noise
large deviations in the other dimensions, $d=1$ and $d>2$.

Weak-noise large deviations of the KPZ equation are much better
developed in one dimension, where weak noise is equivalent to short
times $t\ll t_\times$. The optimal-fluctuation, or weak-noise,
approach leads to a pair of nonlinear Hamilton equations which can be
viewed as a nonlinear Schr\"odinger (NLS) system in imaginary time.
This approach has been used to determine large-deviation tails in a
variety of geometries
\cite{kolokolov2007optimal,kolokolov2008universal,
kolokolov2009explicit,meerson2016large}. More recently, the
one-dimensional weak-noise theory was shown to possess an integrable
Zakharov--Shabat structure, allowing the corresponding NLS problem to
be solved by inverse scattering
\cite{krajenbrink2021inverse,krajenbrink2022inverse}. See also
\cite{lin2021short,gaudreaulamarre2023kpz,tsai2023integrability} for
rigorous developments of the one-dimensional large-deviation and
weak-noise theory. One of the main points of the present work is that
an NLS description also emerges in $d=2$, but only after the marginal
ultraviolet divergences have been resummed.

A closely related weak-noise problem for the KPZ equation in $d>2$,
i.e.\ above the marginal dimension, was studied in the physics
literature by Meerson, Sasorov and Vilenkin
\cite{meerson2018nonequilibrium}. Their equation is
\eqref{e.intro.kpz.general}, with a spatial noise correlation length
which corresponds, up to a constant depending on the shape of the
correlator, to our $\e$. They write the noise as $\sqrt{D}\,\xi$, so
that, in our normalization, their dimensionless noise strength,
denoted $\epsilon$ in \cite[Eq.~(6)]{meerson2018nonequilibrium}, is
\begin{align}
	\label{e.intro.meerson.g}
	g_{\rm M}
	:=
	\frac{8\beta^2}{\e^{d-2}}
	=
	2g_{\rm KPZ},
\end{align}
and their weak-noise regime is $g_{\rm M}\ll1$.

For a flat initial condition, let $H_{\rm M}$ denote the one-point
height at the origin after subtracting the systematic interface shift.
For $d>2$ and $g_{\rm M}\ll1$, \cite{meerson2018nonequilibrium} finds
that its full probability distribution approaches, at large time, a
nonequilibrium stationary distribution
$P_t(H_{\rm M})\to P_{\rm M}(H_{\rm M})$, the relaxation time being of
order $\e^2/\nu=2\e^2$ \cite[Sec.~I]{meerson2018nonequilibrium}. In the
weak-noise limit the stationary distribution takes the large-deviation
form
\begin{align}
	\label{e.intro.meerson.ldp}
	P_{\rm M}(H_{\rm M})
	\asymp
	\exp\left\{
	-\frac{1}{g_{\rm M}}\Phi_{\rm M}(H_{\rm M})
	\right\},
	\qquad
	g_{\rm M}\ll1 ,
\end{align}
where $\Phi_{\rm M}(H_{\rm M})=s(-2H_{\rm M})$ in terms of the function
$s$ of \cite[Eq.~(7)]{meerson2018nonequilibrium}; the factor $-2$
accounts for their rescaling of the height by $\nu/|\lambda|=1/2$ and
for their sign convention $\lambda<0$. The central part of
$\Phi_{\rm M}$ is quadratic, corresponding to Edwards--Wilkinson
fluctuations \cite[Eq.~(8)]{meerson2018nonequilibrium}, while the two
tails are strongly asymmetric. In our sign convention
\cite[Eqs.~(9)--(10)]{meerson2018nonequilibrium},
\begin{align}
	\label{e.intro.meerson.tails}
	\Phi_{\rm M}(H_{\rm M})
	&\simeq
	2C_s H_{\rm M},
	&& H_{\rm M}\to+\infty,
	\nonumber\\
	\Phi_{\rm M}(H_{\rm M})
	&\simeq
	8C_f |H_{\rm M}|^3,
	&& H_{\rm M}\to-\infty .
\end{align}
Here $C_s$ and $C_f$ depend on the dimension and on the spatial noise
correlator; for instance, for a Gaussian correlator in $d=3$ the
numerical solution of \cite{meerson2018nonequilibrium} gives
$C_s\simeq163$ and $C_f\simeq0.23$
\cite[Fig.~6]{meerson2018nonequilibrium}. In particular, the
coefficient of the linear slow tail is nonuniversal. We will return
below to the consequence of this linear tail for the SHE or
directed-polymer partition function.

The problem addressed in this paper is the marginal counterpart of
this weak-noise theory. In $d=2$, $g_{\rm M}$ is dimensionless, and
simply setting $d=2$ in the $d>2$ theory misses the logarithmic
ultraviolet renormalization: as recalled in
Section~\ref{s.intro.kpz}, the coupling must vanish as in
\eqref{e.beta}, while bubble diagrams remain of order one and have to
be resummed.

\subsection{Main results}
\label{s.intro.results}

\paragraph{\it Reduction to trees and NLS.}
We now return to $d=2$, and consider the SHE \eqref{e.intro.she} in
the subcritical regime \eqref{e.beta}. For bounded nonnegative initial
data $f_\ic$ and a nonnegative final test function $f_\fc$, we
consider
\begin{align}
	\label{e.intro.observable}
	Z_{T,\e}(f_\fc|f_\ic)
	:=
	\int_{\R^4}\d x\,\d y\,
	f_\fc(x)Z_\e(T,x|0,y)f_\ic(y),
	\qquad
	H_\e
	:=
	\log Z_{T,\e}(f_\fc|f_\ic),
\end{align}
where $Z_\e(t,x|0,y)$ denotes the solution of \eqref{e.intro.she}
started from $\delta(\cdot-y)$. Thus $Z_{T,\e}(f_\fc|f_\ic)$ is a
smeared solution of the SHE, and $H_\e$ a coarse-grained KPZ free
energy (Section~\ref{s.sub.kpz}). The weak-noise cumulant generating
function $\psi$ and the height rate function $\phi$ are defined by
\begin{align}
	\label{e.intro.ld}
	\log\BK{
	\exp\left(
	-\frac{u}{\beta_\e^2}
	Z_{T,\e}(f_\fc|f_\ic)
	\right)}
	&=
	-\frac{1}{\beta_\e^2}\psi(u)
	+
	o(\beta_\e^{-2}),
	\nonumber\\
	\log\Pr\left[
	Z_{T,\e}(f_\fc|f_\ic)
	=
	e^H+o(1)
	\right]
	&=
	-\frac{1}{\beta_\e^2}\phi(H)
	+
	o(\beta_\e^{-2}),
\end{align}
with $\e\to0$ at fixed $T$, $u\geq0$ and $H$.

The central diagrammatic observation is that the marginal
renormalization can be performed before taking the weak-noise
large-deviation limit. 
Strings of ultraviolet-divergent bubbles
collapse into effective vertices, each carrying the renormalized
weight $g_{\rm R}:=\beta_\e^2/(1-\beta_0^2/2\pi)$, which is the
effective coupling of Section~\ref{s.intro.kpz} evaluated at the
macroscopic scale (see Appendix~\ref{a.rg} for a precise statement).  
Once these bubble chains
have been resummed, the leading connected cumulants are precisely the
diagrams with the minimal number of effective vertices, namely the
connected trees. If $\psi_0$ and $\phi_0$ denote the corresponding
tree cumulant generating function and rate function, this gives the
simple relations
\begin{align}
	\label{e.intro.tree.reduction}
	\psi(u)
	&=
	\left(1-\frac{\beta_0^2}{2\pi}\right)
	\psi_0\left(
	\frac{u}{1-\beta_0^2/2\pi}
	\right),
	\nonumber\\
	\phi(H)
	&=
	\left(1-\frac{\beta_0^2}{2\pi}\right)
	\phi_0(H).
\end{align}
Since $(1-\beta_0^2/2\pi)/\beta_\e^2=1/g_{\rm R}$, these relations
state that the large deviations of $H_\e$ are those of the tree theory
at speed $1/g_{\rm R}$:
$\Pr[H_\e\simeq H]\approx\exp(-\phi_0(H)/g_{\rm R})$. All the
dependence on the subcritical coupling $\beta_0$ is thus contained in
$g_{\rm R}$, while the nontrivial large-deviation function is encoded
in a tree theory independent of $\beta_0$ and of the mollifier.

The tree theory has an equivalent weak-noise or optimal-control
description. Given a field $\rho(t,x)$, let $\sfZ[f_\ic,\rho]$ solve
\begin{align}
	\partial_t\sfZ
	=
	\frac12\nabla^2\sfZ+\rho\sfZ,
	\qquad
	\sfZ(0,\cdott)=f_\ic .
\end{align}
Then the tree rate function is represented by
\begin{align}
	\label{e.intro.phi0.var}
	\phi_0(H)
	=
	\inf_\rho
	\left\{
	\frac12\int_0^T\d t\int\d x\,\rho(t,x)^2
	\ \Big|
	\sfZ[f_\ic,\rho](T,f_\fc)=e^H
	\right\}.
\end{align}
The Euler--Lagrange equations for this variational problem form the
imaginary-time NLS system. The diagrammatic tree reduction and the NLS
optimal-fluctuation theory are therefore two descriptions of the same
limiting object.
\medskip

\paragraph{\it Tails of the rate function.}

We extract several consequences of this representation. First, the
quadratic expansion of $\phi_0$ around its minimum gives the typical
fluctuations and reproduces the renormalized Edwards--Wilkinson noise
strength $(1-\beta_0^2/2\pi)^{-1/2}$ found in the rigorous subcritical
theory \cite{caravenna2020two}. Beyond the Gaussian level, we
compute in closed form the leading skewness, both of $H_\e$ and of the
linearly smeared KPZ height, see \eqref{e.typ.k3} and
\eqref{e.typ.k3.height}. More importantly, the two tails of $\phi_0$
exhibit characteristic two-dimensional behavior.

For the flat initial condition and a broad class of final test
functions, we prove that the positive tail is controlled exactly, at
leading order, by the ground-state solution $R_\gd$ of the stationary
two-dimensional focusing NLS, the Townes soliton. Writing
\begin{align}
	c_\gd
	:=
	\int_{\R^2}\d x\,R_\gd(x)^2
	=
	5.850448\ldots ,
\end{align}
we obtain
\begin{align}
	\label{e.intro.upper}
	\phi_0(H)
	=
	c_\gd H+O(\log H),
	\qquad
	H\to+\infty .
\end{align}
The coefficient $c_\gd$ is therefore universal: the microscopic
mollifier has disappeared after the $d=2$ renormalization.
Beyond this leading order, we identify exact symmetries and
conservation laws of the tree theory, specific to $d=2$, which are
imaginary-time counterparts of classical properties of the critical
NLS and of the heat equation
\cite{appell1892equation,talanov1970focusing,vlasov1971averaged,
glassey1977blowing,sulem1999nonlinear} (Section~\ref{s.sub.sym}).
Using them together with a numerical solution
(Appendix~\ref{a.numerics}, Figure~\ref{f.num.phi0}), we find that the
optimal upper-tail history is built on a Townes profile whose scale varies in
time, and we conjecture that $\phi_0(H)=c_\gd H+O(1)$, i.e.\ that the
logarithmic correction in \eqref{e.intro.upper} is absent
(Section~\ref{r.sub.soliton}).

The negative tail is governed instead by a collapsing optimal
fluctuation. For compactly supported $f_\fc$, we construct an
admissible collapsing history which proves
\begin{align}
	\label{e.intro.lower.bound}
	\limsup_{H\to-\infty}
	\frac{(\log|H|)^2}{|H|^3}\phi_0(H)
	\leq
	\frac{4\pi}{3}.
\end{align}
We expect this bound to be sharp, and conjecture
\begin{align}
	\label{e.intro.lower.conj}
	\phi_0(H)
	\sim
	\frac{4\pi}{3}
	\frac{|H|^3}{(\log|H|)^2},
	\qquad
	H\to-\infty .
\end{align}
The logarithmic denominator is a signature of the marginal dimension:
for $d<2$ the corresponding inviscid optimal-fluctuation problem has
algebraic scaling
\cite{kolokolov2007optimal,kolokolov2008universal,
kolokolov2009explicit}, whereas in the $d>2$ weak-noise theory the
fast tail is cubic and the collapse is cut off at the microscopic
correlation scale \cite{meerson2018nonequilibrium}. 
\medskip

\paragraph{\it Comparison with $d>2$ and moments.}
Let us now return to the positive tail and to the comparison with
$d>2$. Under the Cole--Hopf transformation $Z_{\rm M}=e^{H_{\rm M}}$
\cite[Eq.~(96)]{meerson2018nonequilibrium}, the linear stationary tail
\eqref{e.intro.meerson.tails} gives, in the weak-noise regime, the
power-law density \cite[Sec.~VI]{meerson2018nonequilibrium}
\begin{align}
	\label{e.intro.meerson.power}
	F_{\rm M}(Z_{\rm M})
	\sim
	Z_{\rm M}^{-1-\gamma_{\rm M}},
	\qquad
	\gamma_{\rm M}=\frac{2C_s}{g_{\rm M}},
	\qquad
	Z_{\rm M}\to\infty ,
\end{align}
understood, like \eqref{e.intro.meerson.ldp}, at logarithmic accuracy
for $g_{\rm M}\ll1$, with $g_{\rm M}\to0$ taken before
$Z_{\rm M}\to\infty$. Since $\gamma_{\rm M}=O(1/g_{\rm M})\gg1$, this
tail controls the moments $\langle Z_{\rm M}^n\rangle$ only for $n$ of
order $1/g_{\rm M}$.

Our two-dimensional result has the same qualitative consequence.
Combining \eqref{e.intro.tree.reduction} and \eqref{e.intro.upper},
the upper tail of the subcritical SHE obeys, at logarithmic accuracy,
\begin{align}
	\label{e.intro.d2.power}
	\Pr\!\left[
	Z_{T,\e}(f_\fc|f_\ic)\geq Z
	\right]
	=
	Z^{-\mu_\e+o(\beta_\e^{-2})},
	\qquad
	\mu_\e
	=
	\frac{c_\gd}{g_{\rm R}}
	=
	\frac{1-\beta_0^2/2\pi}{\beta_\e^2}\,c_\gd ,
\end{align}
with $\e\to0$ taken before $Z\to\infty$. Equivalently, moments of
order $n$ have a finite large-deviation rate at speed $1/g_{\rm R}$
for $n\,g_{\rm R}<c_\gd$, while for $n\,g_{\rm R}>c_\gd$ their
logarithm grows faster than $1/g_{\rm R}$. We show in
Section~\ref{r.sub.bosons} that this threshold coincides with the
condition for the formation of large-$n$ bound states of the
two-dimensional attractive delta Bose gas
\cite{rajeev1999bound,rajeev1999condensation,hammer2004universal},
which provides an independent, replica-side derivation of the slope
$c_\gd$.

There is, however, an important difference between the two results.
The $d>2$ theory of \cite{meerson2018nonequilibrium} concerns the
\emph{large-time stationary distribution} at fixed microscopic
correlation length $\e$. The action minimization selects a localized
optimal fluctuation whose physical width is of order $\e$, and the
coefficient $C_s$ consequently depends on the microscopic noise
correlator. Our $d=2$ result is instead obtained at \emph{fixed
macroscopic time $T$}, after taking $\e\to0$. No microscopic length
remains in the renormalized tree theory: the scale of the optimal
Townes profile is selected by the large deviation itself, and the
leading coefficient is the universal constant $c_\gd$. Power-law upper
tails in the weak-disorder phase have also been proved for directed
polymers in $d\geq3$ \cite{junk2024tail,lacoin2025localization}.
\medskip

\paragraph{\it The weak-disorder SHF.}
The second part of the paper concerns the Critical 2d Stochastic Heat
Flow. At the finer critical tuning
$\beta_\e^2=2\pi/\log\e^{-1}+(\pi\theta+c_{\rm model})/(\log\e^{-1})^2$,
where $\theta\in\mathbb R$ parametrizes the SHF and $c_{\rm model}$ is
a regularization-dependent constant, the crossover time of
Section~\ref{s.intro.kpz} is $t_\times\asymp e^{-\theta}$, and the
limit $\e\to0$ gives the stochastic heat flow $\calZ^\theta$. We study
its weak-disorder regime $\theta\to-\infty$, i.e.\ $t_\times\gg T$.
The same diagrammatic mechanism applies: the renormalized SHF
interaction shrinks to a point, and the leading cumulants again reduce
to the same tree diagrams. If $\psi_\shf$ and $\phi_\shf$ denote the
corresponding large-deviation functions, with speed $|\theta|/(4\pi)$,
which is again $1/g_{\rm R}$ at leading order, we obtain
\begin{align}
	\label{e.intro.shf.tree}
	\psi_\shf(u)
	=
	\psi_0(u),
	\qquad
	\phi_\shf(H)
	=
	\phi_0(H),
	\qquad
	\theta\to-\infty .
\end{align}
Thus the same tree/NLS theory controls both the subcritical
two-dimensional SHE and the weak-disorder side of the Critical 2d SHF.
The two descriptions also match as the subcritical coupling approaches
criticality, $\beta_0^2\uparrow2\pi$. In particular, the Townes upper
tail and the marginal collapsing lower tail carry over directly to the
weak-disorder SHF. We also discuss the interpretation of these large deviations, at a
fixed smoothing scale, in terms of the recently constructed Critical
2d KPZ Process \cite{berger2026critical}. The first corrections
to the weak-disorder large deviations, of relative order $1/|\theta|$,
are discussed in Appendix~\ref{a.largetheta}, where the variance of
the SHF is computed exactly for all $\theta$. Finally, at a physical,
non-rigorous level, the RG picture of Appendix~\ref{a.rg} accounts
within a single framework for rigorous results on typical
fluctuations, such as the pointwise variance in the subcritical regime
\cite{caravenna2017universality} and the $\log\log$ variance of the
Critical 2d KPZ Process \cite{berger2026critical}, and suggests
predictions for its covariance kernel and higher cumulants.
\medskip

\paragraph{\it Note added.}
After this work was completed, the leading order of the asymptotics
\eqref{e.boson.growth}
of the ground-state energy of two-dimensional bosons with point
interactions was proved in \cite{frank2026large}, and improved moment
and tail bounds for the SHF at fixed $\theta$ were obtained in
\cite{li2026near}; see Appendix~\ref{a.bosons}.
\medskip

\paragraph{\it Organization of the paper.}
In Section~\ref{s.sub} we study the subcritical regime. We first
develop the diagrammatics of the two-dimensional SHE and resum the
ultraviolet bubble chains, then derive the reduction to tree diagrams
and its NLS/variational description, together with the exact
symmetries and conservation laws of the tree theory in $d=2$
(Section~\ref{s.sub.sym}). We discuss the corresponding process-level
large-deviation picture, the behavior near the typical value and the
two tails of the tree rate function, including its numerical solution
and the structure of the optimal upper-tail history, and finally its
interpretation in terms of the subcritical KPZ height.
Section~\ref{s.shf} treats the Critical 2d SHF and its weak-disorder
limit, including the matching with the subcritical regime and the
relation to the Critical 2d KPZ Process. Section~\ref{s.outlook}
contains a discussion and an outlook, including physical realizations.
Appendix~\ref{a.lower.tail} gives the trial construction used for the
lower-tail bound. Appendix~\ref{a.var} collects remarks on the
variational problem (definition for $\rho\in L^2$, more general initial
data, third cumulants), Appendix~\ref{a.legendre} discusses the
Legendre structure underlying the upper tail, its two branches and the
location of the fold singularity, and Appendix~\ref{a.bosons} the
relation with bound states of the two-dimensional Bose gas and the
moment threshold. Appendix~\ref{a.rg} gives a renormalization-group
interpretation of our results, based on the running coupling and the
Callan--Symanzik equation, compares it with rigorous results, and
derives predictions, including for the stationary state of polariton
condensates. Appendix~\ref{a.largetheta} discusses the systematic
large-$|\theta|$ expansion of the weak-disorder SHF.
Appendix~\ref{a.structure} derives the symmetries and conservation laws
of Section~\ref{s.sub.sym} and uses them to describe the structure of
the optimal upper-tail history, and Appendix~\ref{a.numerics} describes
the numerical solution of the tree theory.

 \medskip

{\bf Acknowledgments}. This work grew from extensive discussions with
Li-Cheng Tsai during the 2025 Harvard CMSA Program on Classical,
Quantum, and Probabilistic Integrable Systems, and during a visit in
May 2026 to the mathematics department of the University of Utah, which
I thank for its hospitality. I am greatly indebted to Li-Cheng for
teaching me about the SHF, and for providing the proof of the upper
bound on the upper tail. I also acknowledge support from ANR Grant
No.~ANR-23-CE30-0020-01 EDIPS.

\medskip

{\bf AI statement}. This work grew out of a research project conceived
and developed without AI assistance, including its central theoretical
framework and a substantial part of its analytical results. In the
later stages of manuscript preparation, generative AI tools (Claude
Opus 5.5 from Anthropic, and GPT-5.6 from OpenAI) were used to assist
in developing additional derivations (including parts of some proofs),
exploring alternative approaches, checking the literature and
references, improving the exposition, and generating code for
numerical tests. The author critically assessed and validated all
AI-assisted contributions and takes full responsibility for the
content of the manuscript.

\section{Subcritical regime}
\label{s.sub}

\subsection{Diagrammatics of the 2d SHE}
\label{s.sub.diagram}

Let us recall the diagrammatics of the SHE, starting with the well known connection between the SHE and the delta Bose gas.
Using the Feynman--Kac formula, we express the fundamental solution of the SHE, or equivalently the corresponding point to point partition function, as
\begin{align}
	\label{e.fk}
	Z_\e(t,x|0, y)
	=
	\int_{x(0)=y} \D[x]\, \delta(x(t)-x)
	: \exp \int_{0}^t \d s\, \Big( -\frac{1}{2} \dot{x}(s)^2 + \beta_\e \xi_\e(s,x(s)) \Big) :
\end{align}
and use it together with \eqref{e.xi.e} to write the $n$ point function as
\begin{align}
\label{e.fk.}
\begin{split}
	\BK{ \prod_{i=1}^n Z_\e(t,x_i|0, y_i) }
	=
	&\prod_{i=1}^n \int_{x_i(0)=y_i} \D[x_i]\, \delta(x_i(t)-x_i)
\\ 
	&\cdot \exp \int_{0}^t \d s\,
	\Big( -\frac{1}{2} \sum_{i=1}^{n}\dot{x}_i^2 + \beta^2_\e \sum_{\alpha}\delta_{\e\,\alpha}\Big)\ .
\end{split}
\end{align}

Hereafter, we adopt the notation $\alpha=(i,j)$, with $1\le i<j\le n$,
to label the $\binom{n}{2}$ distinct unordered pairs of
replica indices. We write
$\delta_{\e\,\alpha}(\vec{x}) =\delta_{\e\, ij}(\vecx)
:=\delta_\e(x_i-x_j)$,
where $\vec{x}=(x_1,\ldots,x_n)$, with $x_i\in\R^2$.
All sums over $\alpha$ run over these pairs, each counted
exactly once. The diagonal terms $i=j$ have been removed
by Wick ordering in \eqref{e.fk}.

Next, the rhs of \eqref{e.fk.} is recognized as the propagator of the delta Bose gas in imaginary time.
More precisely, defining the Hamiltonian of $n$ bosons interacting via an attractive, $\e$ mollified delta potential
\begin{align}
\label{e.deltabose.ham}
	\ham_\e := \ham_0 + V_\e\ ,
	\qquad
	\ham_0 := -\frac{1}{2} \sum_{i=1}^n \nabla_i^2\ ,
	\qquad
	V_\e := - \beta_\e^2 \sum_{\alpha} \delta_{\e\, \alpha}\ ,
\end{align}
we rewrite \eqref{e.fk.} as
\begin{align}
\label{e.deltabose}
	\BK{ \prod_{i=1}^n Z_\e(t,x_i|0, y_i) }
	= 
	\Bk{ \vecx \Vb e^{-t \ham_\e} \Vb \vecy }
	= 
	\Bk{ \vecx \Vb e^{-t \ham_0 - t V_\e} \Vb \vecy }\ .
\end{align} 

The diagrams of $Z_\e$ can now be obtained by expanding the rhs of \eqref{e.deltabose}.
Expand it using $e^{-t\ham_0}$ as the bare propagator, time order the result, and expand each $V_\e$ into a sum of $\delta_{\e\,\alpha}$.
Doing so gives
\begin{align}
\label{e.diagram.expansion}
\begin{split}
	&e^{-t \ham_0 - t V_\e}
	=
	e^{-t \ham_0 } 
\\
	&\quad+ 
	\sum_{\vecalpha}
	\int_{t>t_{|\vecalpha|}>\cdots>t_1>0} \d \vect\, 
	e^{-(t-t_{|\vecalpha|})\ham_0} \beta^2_\e\delta_{\e\,\alpha_{|\vecalpha|}} \cdots
	e^{-(t_2-t_1)\ham_0} \beta^2_\e\delta_{\e\,\alpha_1} e^{-t_1\ham_0}\ .
\end{split}
\end{align}
As before, each $\alpha_k$ is an unordered pair of indices in $1,\ldots,n$.
The sum runs over all nonempty strings $\vecalpha=(\alpha_1,\ldots,\alpha_\ell)$ of pairs, and we write $\ell=|\vecalpha|$ for the length of the string.
Beware that the amplitude in the physical space $(t,x)$ of the integrand in \eqref{e.diagram.expansion} is positive, so there is \emph{no cancellation} in the expansion \eqref{e.diagram.expansion} or any subsequent diagrammatic treatment.
Indeed, the terms in \eqref{e.diagram.expansion} can be conveniently encoded in diagrams.
We adopt the convention that time runs from left to right, with $n$ legs entering from the left representing the $y_1,\ldots,y_n$ in \eqref{e.deltabose} and another $n$ legs exiting to the right representing the $x_1,\ldots,x_n$ in \eqref{e.deltabose}.
Each vertex represents a $\delta_{\e\,\alpha}=\delta_{\e\,ij}$ and carries a weight of $\beta_\e^2$.
The vertex connects four edges, which we view as a ``collision'' between the $i$ and $j$th particles, with two edges representing the particles entering the collision and two edges representing particles departing from the collision; see Figure~\ref{f.vertex}.
The vertices are time ordered.
Finally, each line in the diagram just represents the free propagator of a particle $\exp(\frac{s}{2}\nabla^2_i)$.
See Figure~\ref{f.dgm.ex} for the example of $n=3$ and $\vecalpha=(12,12,12,23,12)$.

\begin{figure}[ht]
\fbox{\begin{minipage}{.42\linewidth}
\centering
\begin{tikzpicture}[baseline=(current bounding box.center),scale=0.82,transform shape]
	\coordinate (v) at (0,0);
	\draw[diagram line] (-1.9,0.9) -- (v) -- (1.9,0.9);
	\draw[diagram line] (-1.9,-0.9) -- (v) -- (1.9,-0.9);
	\node[diagram vertex] at (v) {};
	\node[left] at (-1.9,0.9) {$i$};
	\node[left] at (-1.9,-0.9) {$j$};
	\node[right] at (1.9,0.9) {$i$};
	\node[right] at (1.9,-0.9) {$j$};
	\draw[->] (-1.4,-1.5) -- (1.4,-1.5)
		node[midway,above] {$t$};
	\node at (0,-1.6) {};
\end{tikzpicture}
\caption{The basic interaction vertex for $\alpha=ij$.}
\label{f.vertex}
\end{minipage}}%
\hfill
\fbox{\begin{minipage}{.52\linewidth}
\centering
\begin{tikzpicture}[baseline=(current bounding box.center)]
	\coordinate (l1) at (0,2);
	\coordinate (l2) at (0,1);
	\coordinate (l3) at (0,0);
	\coordinate (v1) at (1,1.5);
	\coordinate (v2) at (2,1.5);
	\coordinate (v3) at (3,1.5);
	\coordinate (v4) at (4,.5);
	\coordinate (v5) at (5,1.5);
	\coordinate (r1) at (6,2);
	\coordinate (r2) at (6,1);
	\coordinate (r3) at (6,0);	
	\draw[diagram line] (l1) -- (v1);
	\draw[diagram line] (l2) -- (v1);	
	\draw[diagram line] (v1) .. controls (1.2,2) and (1.8,2) .. (v2);
	\draw[diagram line] (v1) .. controls (1.2,1) and (1.8,1) .. (v2);	
	\draw[diagram line] (v2) .. controls (2.2,2) and (2.8,2) .. (v3);
	\draw[diagram line] (v2) .. controls (2.2,1) and (2.8,1) .. (v3);
	\draw[diagram line] (v3) .. controls (3.4,2.3) and (4.6,2.3) .. (v5);
	\draw[diagram line] (v3) .. controls (3.1,1.1) and (3.6,0.5) .. (v4);
	\draw[diagram line] (v4) .. controls (4.4,0.5) and (4.9,1.1) .. (v5);		
	\draw[diagram line] (l3) -- (v4);
	\draw[diagram line] (v5) -- (r1);
	\draw[diagram line] (v5) -- (r2);
	\draw[diagram line] (v4) -- (r3);
	\draw[->] (0.7,-0.5) -- (3.1,-0.5)
		node[midway,above] {$t$};
	\node at (0,-0.6) {};
	\foreach \v in {v1,v2,v3,v4,v5} {
		\node[diagram vertex] at (\v) {};
	}
	\node[left] at (l1) {$1$};
	\node[left] at (l2) {$2$};
	\node[left] at (l3) {$3$};
	\node[right] at (r1) {$1$};
	\node[right] at (r2) {$2$};
	\node[right] at (r3) {$3$};
\end{tikzpicture}
\caption{Example of a diagram for $n=3$ and $\vecalpha=(12,12,12,23,12)$.}
\label{f.dgm.ex}
\end{minipage}}
\end{figure}

The diagrams can have ultraviolet divergent loops, namely loop contributions
whose amplitudes diverge as the regularization scale $\e$ is sent to zero.
To clarify, since we consider $t\leq T$ for fixed $T$ in this paper, infrared divergence is absent.
The divergent loops are exactly those bubbles caused by repeated $\alpha$s.
For example, the diagram in Figure~\ref{f.dgm.ex} has two bubbles caused by the repeated pair $\alpha_1=\alpha_2=\alpha_3=12$.
To see how those bubbles diverge, observe that the divergence is caused by two particles being close to each other, write the free propagators $\exp(\frac{s}{2}\nabla^2_i)\exp(\frac{s}{2}\nabla^2_j)$ in the center of mass $\yc:=\frac{x_i+x_j}{2}$ and relative coordinates $\yr:=x_i-x_j$ as $\exp(\frac{s}{4}\nabla^2_\mathrm{c})\exp(s\nabla^2_\mathrm{r})$, and compute the contribution from the latter as
\begin{align}
	\label{e.uv.int}
	\int \d s \, \bk{ y \vb e^{s\nabla^2_\mathrm{r}}  \vb y' }\Big|_{|y|,|y'|\asymp \e}
	=
	\int \d s \, \frac{e^{-|y-y'|^2/4s}}{4\pi s}\Big|_{|y|,|y'|\asymp \e}
	=
	\frac{\log\e^{-1}}{2\pi} + O(1)\ .
\end{align}
This form of divergence explains why we tune $\beta^2_\e$ as in \eqref{e.beta}.
The logarithmic factor in $\beta_\e^2$ balances the ultraviolet divergence, and the condition $\beta_0^2<2\pi$ ensures that a string of bubbles would have an exponentially decaying strength in the length of the string.
Any other loop, namely one not caused by repeated $\alpha$s, has at least three propagators and is therefore convergent.
An example of convergent loops is the one in Figure~\ref{f.dgm.ex} that contains the rightmost three vertices.

The same logarithmic divergence has a simple meaning for the
two-particle problem. For any $\beta_\e>0$, the relative-coordinate
operator $-\nabla_\r^2-\beta_\e^2\delta_\e$, which governs a single
bubble chain, has a bound state, with binding energy
$|E_2|\asymp\e^{-2}e^{-4\pi/\beta_\e^2}$. Comparing with
\eqref{e.intro.tx}, the crossover time of the Introduction is the
inverse binding energy of two replicas, $t_\times^{-1}\asymp|E_2|$.
In $d=1$, the bound state of $-\partial_r^2-\beta^2\delta$ has binding
energy $\beta^4/4$, which fixes the proportionality constant of the
Introduction as $t_\times=4/\beta^4=1/D^2$.

\subsection{Cumulants, reduction to tree theory}
\label{s.sub.cumulants}
We begin by introducing the relevant observable and functions.
Throughout, unless stated otherwise, we take $f_\ic$ to be bounded and
nonnegative, and $f_\fc$ to be bounded, integrable, nonnegative, and not
identically zero. In particular, we allow the flat initial condition
$f_\ic\equiv 1$.
Consider
\begin{align}
	Z_{T,\e}(f_\fc|f_\ic) := \int_{\R^4} \d x \d y \, f_\fc(x) Z_\e(T,x|0,y) f_\ic(y)\ ,
\end{align}
where $f_\ic$ is the initial data and $f_\fc$ is the test function at the final time $T$. 

In this section, the asymptotics are understood as
$\e\to0$ under the subcritical scaling \eqref{e.beta}, with
$\beta_0^2<2\pi$ and $T$ fixed. Unless stated otherwise, the arguments
$u$ and $H$ below are also kept fixed. Introduce the limiting scaled cumulant generating function $\psi(u)$
and rate function $\phi(H)$ through
\begin{align}
	\label{e.psi}
	\log \BK{ \exp\Big( - \frac{u}{\beta_\e^{2}} Z_{T,\e}(f_\fc|f_\ic) \Big) }
	&=
	-\frac{1}{\beta_\e^2} \psi(u)
	+ o\Big(\frac{1}{\beta_\e^2}\Big)\ ,
\\
	\label{e.phi}
	\log\Pr\big[ Z_{T,\e}(f_\fc|f_\ic) = e^{H} + o(1) \big]
	&=
	-\frac{1}{\beta_\e^2} \phi(H)
	+ o\Big(\frac{1}{\beta_\e^2}\Big)\ .
\end{align}
The lhs of \eqref{e.phi} is interpreted as
$\log\int_{H-\delta}^{H+\delta}\d H'\,
\Pr[ Z_{T,\e}(f_\fc|f_\ic) = e^{H'} ]$,
with $\e\to0$ first and $\delta\to0$ afterwards.
This notation allows us to avoid writing separately
$\geq e^H$ and $\leq e^H$ for the upper and lower tails.
The functions $\psi(u)$ and $\phi(H)$ also depend on $T$, but we omit
this dependence to simplify notation. They are related via the Legendre transform
\begin{align}
	\label{e.legendre}
	\psi(u)
	=
	\min_H \big\{ u e^H + \phi(H) \big\}\ .
\end{align}

The function $\psi$ is the natural object for the diagrammatic
expansion below, since its Taylor coefficients at $u=0$ are the
cumulants of $Z_{T,\e}(f_\fc|f_\ic)$. For $u\geq0$,
\eqref{e.legendre} determines $\phi$ in the lower tail, $H\leq H_c$,
where $H_c$ is the typical value, and the analytic continuation of
$\psi$ (defined by its cumulant series) to small negative $u$ extends
this beyond $H_c$. As in the one-dimensional weak-noise theory
\cite{ledoussal2016exact,krajenbrink2017exact}, the upper tail is
obtained by continuing $\psi$ further: the stationarity condition in
\eqref{e.legendre} has two solutions $H(u)$ for $u<0$, which merge at
a branch point $u_c<0$, and the upper tail of $\phi$ corresponds to
the second branch, which runs from $u_c$ back towards $u\to0^-$. This
continuation is needed because \eqref{e.legendre}, being a Legendre
transform in the variable $Z=e^H$, does not by itself see the part of
$\phi$ where $Z\mapsto\phi(\log Z)$ is not convex, which here includes
the upper tail (Section~\ref{r.sub.soliton}). Equivalently, the upper
tail can be obtained directly from the variational formula
\eqref{e.phi0.var} below, or from the generating function of $H$
introduced in Section~\ref{r.sub.soliton}; for details see
Appendix~\ref{a.legendre}.

We seek to study the large deviations of $Z_{T,\e}(f_\fc|f_\ic)$ via its cumulants.
To this end, expand \eqref{e.psi} into cumulants as
\begin{align}
	\label{e.cumulant.expansion}
	\log \BK{ \exp\Big( - \frac{u}{\beta_\e^{2}} Z_{T,\e}(f_\fc|f_\ic) \Big) }
	=
	\sum_{n\geq 1} \frac{(-u)^n}{n!} \frac{1}{\beta_\e^{2n}} \Bk{ Z_{T,\e}(f_\fc|f_\ic)^n }_\c\ 
\end{align}
and recall that the $n$th cumulant $\bk{ Z_{T,\e}(f_\fc|f_\ic)^n }_\c$ is given by the sum of all connected diagrams with $2n$ legs, with $n$ entering and $n$ exiting.
For $n=1$, the only such diagram
is the free propagator with no interaction vertex; the nontrivial
interaction diagrams therefore start at $n=2$.
As we will show, to the leading order, the cumulants are given by tree diagrams coming from resumming bubbles. 

Consider the second cumulant first.
When $n=2$, the only connected diagrams are of the form shown in Figure~\ref{f.n=2.bubbles}, which correspond to $\vecalpha=(12,\ldots,12)$ for $|\vecalpha| \geq 1$.
The legs on the left and on the right should be viewed as being integrated against $f_\ic(y_1)f_\ic(y_2)$ and $f_\fc(x_1)f_\fc(x_2)$, respectively.
The bubbles have ultraviolet divergence, so their main contribution comes from small scales.
Consequently, as $\e\to 0$, any finite string of bubbles would collapse to a point, forming a thickened vertex as depicted in Figure~\ref{f.n=2.bubbles.vertex}.
The prelimit diagram has $|\vecalpha|$ vertices and $|\vecalpha|-1$ bubbles, and the former carry a weight of $\beta_\e^{2|\vecalpha|}$ while the latter contribute $(\log\e^{-1}/2\pi)^{|\vecalpha|-1}$ by \eqref{e.uv.int}.
Altogether, the thickened vertex would carry a weight of
\begin{align}
	\beta_\e^{2|\vecalpha|} \Big( \frac{\log\e^{-1}}{2\pi} \Big)^{|\vecalpha|-1}
	=
	\beta_\e^{2} \Big( \frac{\beta_0^2}{2\pi} \Big)^{|\vecalpha|-1}\ .
\end{align}

Summing over all connected diagrams amounts to summing over $|\vecalpha|\geq 1$, which in turn amounts to summing the geometric series\footnote{for bubble-chain resummations in physics literature see, e.g., \cite{nelson1990correlations,wiese1998perturbation}.}
\begin{align}
	\label{e.geo}
	\sum_{|\vecalpha|\geq 1} \beta_\e^{2} \Big( \frac{\beta_0^2}{2\pi} \Big)^{|\vecalpha|-1}
	=
	\frac{\beta_\e^{2}}{1-\beta_0^2/2\pi}\ .
\end{align}
Therefore,
\begin{align}
	\label{e.2nd.cumulant}
	\frac{1}{\beta_\e^{4}} \Bk{ Z_{T,\e}(f_\fc|f_\ic)^2 }_\c
	=
	\frac{1}{\beta_\e^{2}} \frac{1}{1-\beta_0^2/2\pi}
	\big(\text{a vertex connecting $1,2$ to $1,2$}\big)
	+
	O(1)\ .
\end{align}

\begin{figure}[ht]
\fbox{\begin{minipage}{\linewidth}
\centering
\begin{minipage}{.1\linewidth}
\begin{tikzpicture}[baseline=(current bounding box.center)]
	\coordinate (l1) at (0.5,2);
	\coordinate (l2) at (0.5,1);
	\coordinate (v1) at (1,1.5);
	\coordinate (r1) at (1.5,2);
	\coordinate (r2) at (1.5,1);
	\draw[diagram line] (l1) -- (v1);
	\draw[diagram line] (l2) -- (v1);	
	\draw[diagram line] (v1) -- (r1);
	\draw[diagram line] (v1) -- (r2);	
	\node[diagram vertex] at (v1) {};
	\node[left] at (l1) {$1$};
	\node[left] at (l2) {$2$};
	\node[right] at (r1) {$1$};
	\node[right] at (r2) {$2$};
\end{tikzpicture}
\end{minipage}
\hfill
\begin{minipage}{.15\linewidth}
\begin{tikzpicture}[baseline=(current bounding box.center)]
	\coordinate (l1) at (0.5,2);
	\coordinate (l2) at (0.5,1);
	\coordinate (v1) at (1,1.5);
	\coordinate (v2) at (2,1.5);
	\coordinate (r1) at (2.5,2);
	\coordinate (r2) at (2.5,1);
	\draw[diagram line] (l1) -- (v1);
	\draw[diagram line] (l2) -- (v1);	
	\draw[diagram line] (v1) .. controls (1.2,2) and (1.8,2) .. (v2);
	\draw[diagram line] (v1) .. controls (1.2,1) and (1.8,1) .. (v2);	
	\draw[diagram line] (v2) -- (r1);
	\draw[diagram line] (v2) -- (r2);	
	\foreach \v in {v1,v2} {
		\node[diagram vertex] at (\v) {};
	}
	\node[left] at (l1) {$1$};
	\node[left] at (l2) {$2$};
	\node[right] at (r1) {$1$};
	\node[right] at (r2) {$2$};
\end{tikzpicture}
\end{minipage}
\hfill
\begin{minipage}{.2\linewidth}
\begin{tikzpicture}[baseline=(current bounding box.center)]
	\coordinate (l1) at (0.5,2);
	\coordinate (l2) at (0.5,1);
	\coordinate (v1) at (1,1.5);
	\coordinate (v2) at (2,1.5);
	\coordinate (v3) at (3,1.5);
	\coordinate (r1) at (3.5,2);
	\coordinate (r2) at (3.5,1);
	\draw[diagram line] (l1) -- (v1);
	\draw[diagram line] (l2) -- (v1);	
	\draw[diagram line] (v1) .. controls (1.2,2) and (1.8,2) .. (v2);
	\draw[diagram line] (v1) .. controls (1.2,1) and (1.8,1) .. (v2);	
	\draw[diagram line] (v2) .. controls (2.2,2) and (2.8,2) .. (v3);
	\draw[diagram line] (v2) .. controls (2.2,1) and (2.8,1) .. (v3);
	\draw[diagram line] (v3) -- (r1);
	\draw[diagram line] (v3) -- (r2);	
	\foreach \v in {v1,v2,v3} {
		\node[diagram vertex] at (\v) {};
	}
	\node[left] at (l1) {$1$};
	\node[left] at (l2) {$2$};
	\node[right] at (r1) {$1$};
	\node[right] at (r2) {$2$};
\end{tikzpicture}
\end{minipage}
\hfill
\begin{minipage}{.3\linewidth}
\begin{tikzpicture}[baseline=(current bounding box.center)]
	\coordinate (l1) at (0.5,2);
	\coordinate (l2) at (0.5,1);
	\coordinate (v1) at (1,1.5);
	\coordinate (v2) at (2,1.5);
	\coordinate (v3) at (3,1.5);
	\coordinate (v4) at (4,1.5);	
	\coordinate (r1) at (4.5,2);
	\coordinate (r2) at (4.5,1);
	\draw[diagram line] (l1) -- (v1);
	\draw[diagram line] (l2) -- (v1);	
	\draw[diagram line] (v1) .. controls (1.2,2) and (1.8,2) .. (v2);
	\draw[diagram line] (v1) .. controls (1.2,1) and (1.8,1) .. (v2);	
	\draw[diagram line] (v2) .. controls (2.2,2) and (2.8,2) .. (v3);
	\draw[diagram line] (v2) .. controls (2.2,1) and (2.8,1) .. (v3);
	\draw[diagram line] (v3) .. controls (3.2,2) and (3.8,2) .. (v4);
	\draw[diagram line] (v3) .. controls (3.2,1) and (3.8,1) .. (v4);
	\draw[diagram line] (v4) -- (r1);
	\draw[diagram line] (v4) -- (r2);	
	\foreach \v in {v1,v2,v3,v4} {
		\node[diagram vertex] at (\v) {};
	}
	\node[left] at (l1) {$1$};
	\node[left] at (l2) {$2$};
	\node[right] at (r1) {$1$};
	\node[right] at (r2) {$2$};
\end{tikzpicture}
\end{minipage}
\caption{First few connected diagrams for the second cumulant.
From left to right, the diagrams correspond to $|\vecalpha|=1,2,3,4$.}
\label{f.n=2.bubbles}
\end{minipage}}

\bigskip

\fbox{\begin{minipage}{\linewidth}
\centering
\begin{tikzpicture}[baseline=(current bounding box.center)]
	\coordinate (l1) at (0,3);
	\coordinate (l2) at (0,0);
	\coordinate (v1) at (1.5,1.5);
	\coordinate (v2) at (2,1.5);
	\coordinate (v3) at (2.5,1.5);
	\coordinate (v4) at (3,1.5);	
	\coordinate (r1) at (4.5,3);
	\coordinate (r2) at (4.5,0);
	\draw[diagram line] (l1) -- (v1);
	\draw[diagram line] (l2) -- (v1);	
	\draw[diagram line] (v1) .. controls (1.6,1.8) and (1.9,1.8) .. (v2);
	\draw[diagram line] (v1) .. controls (1.6,1.2) and (1.9,1.2) .. (v2);	
	\draw[diagram line] (v2) .. controls (2.1,1.8) and (2.4,1.8) .. (v3);
	\draw[diagram line] (v2) .. controls (2.1,1.2) and (2.4,1.2) .. (v3);
	\draw[diagram line] (v3) .. controls (2.6,1.8) and (2.9,1.8) .. (v4);
	\draw[diagram line] (v3) .. controls (2.6,1.2) and (2.9,1.2) .. (v4);
	\draw[diagram line] (v4) -- (r1);
	\draw[diagram line] (v4) -- (r2);
	\node[below] at (2.4,1.2) {$|\vecalpha|=4$};
	\coordinate (ll1) at (8,3);
	\coordinate (ll2) at (8,0);
	\coordinate (vv) at (9.5,1.5);
	\coordinate (rr1) at (11,3);
	\coordinate (rr2) at (11,0);
	\draw[diagram line] (ll1) -- (vv);
	\draw[diagram line] (ll2) -- (vv);
	\draw[diagram line] (vv) -- (rr1);
	\draw[diagram line] (vv) -- (rr2);	
	\foreach \v in {v1,v2,v3,v4} {
		\node[diagram vertex] at (\v) {};
	}
	\node[diagram vertex, scale=2] at (vv) {}; 
	\node[left] at (l1) {$1$};
	\node[left] at (l2) {$2$};
	\node[right] at (r1) {$1$};
	\node[right] at (r2) {$2$};	
	\node[left] at (ll1) {$1$};
	\node[left] at (ll2) {$2$};
	\node[right] at (rr1) {$1$};
	\node[right] at (rr2) {$2$};
	\node[right] at (vv) {$\quad\beta_\e^{2|\vecalpha|} ( \frac{\log\e^{-1}}{2\pi})^{|\vecalpha|-1}$};
\end{tikzpicture}
\caption{As $\e\to 0$, any finite string of bubbles collapses to a limiting vertex.}
\label{f.n=2.bubbles.vertex}
\end{minipage}}
\end{figure}

For higher order cumulants, the same resumming procedure applies.
Indeed, we can sum the bubbles to obtain resummed diagrams the same way as \eqref{e.2nd.cumulant}.
See Figures~\ref{f.resum.ex1}--\ref{f.resum.ex2} for two examples for $n=3$.
By \eqref{e.geo}, each resummed vertex carries a weight of
\begin{align}
	\frac{\beta_\e^{2}}{1-\beta_0^2/2\pi}\asymp \frac{1}{\log\e^{-1}}\ ,
\end{align}
where $\asymp$ means being of the same order as $\e\to 0$.
Hence, to extract the leading order cumulant, we need only to consider the resummed diagrams with the fewest resummed vertices.
Recall the combinatorial identities $L = P - V + 1$ and $qV = N + 2P$ for diagrams, where $L$ denotes the number of loops, $P$ the number of propagators, $V$ the number of vertices, $q$ the degree of the vertices, and $N$ the number of legs.
Applying these identities to the resummed diagrams with $q=4$ and $N=2n$ gives
\begin{align}
	V = L + n -1 \geq n -1\ .
\end{align}
This tells us that we need only to consider the resummed diagrams with $L=0$, namely \emph{tree} diagrams.
Among the resummed diagrams, tree ones carry a weight of $(\beta_\e^{2}/(1-\beta_0^2/2\pi))^{n-1}\asymp 1/(\log\e^{-1})^{n-1}$ while others carry a weight of order $1/(\log\e^{-1})^{n}$ or smaller.
Therefore,
\begin{align}
\label{e.cumulant}
\begin{split}
	&\frac{1}{\beta_\e^{2n}} \Bk{ Z_{T,\e}(f_\fc|f_\ic)^n }_\c
\\
	&=
	\frac{1}{\beta_\e^{2}} \Big( \frac{1}{1-\beta_0^2/2\pi} \Big)^{n-1}
	\sum \text{ connected tree diagrams with $2n$ legs }
	+
	O(1)\ .
\end{split}
\end{align}

\begin{figure}[ht]
\centering
\fbox{\begin{minipage}{\linewidth}
\begin{tikzpicture}[baseline=(current bounding box.center)]
	\node at (-1.5,2) {$\displaystyle\sum_{|\vecalpha|,|\vecalpha'|\geq 1}$};
	\coordinate (l1) at (0,3);
	\coordinate (l2) at (0,2);
	\coordinate (l3) at (0,1);
	\coordinate (v1) at (1,2.5);
	\coordinate (v2) at (1.5,2.5);
	\node at (1.8,2.5) {$\scriptstyle\cdots$};
	\node at (1.8,1.8) {$|\vecalpha|$ vertices};	
	\coordinate (v3) at (2,2.5);
	\coordinate (v4) at (2.5,2.5);	
	\coordinate (w1) at (4,1.5);
	\coordinate (w2) at (4.5,1.5);
	\node at (4.8,1.5) {$\scriptstyle\cdots$};
	\node at (4.8,0.8) {$|\vecalpha'|$};	
	\coordinate (w3) at (5,1.5);
	\coordinate (w4) at (5.5,1.5);	
	\coordinate (r1) at (7,3);
	\coordinate (r2) at (7,2);
	\coordinate (r3) at (7,1);
	\draw[diagram line] (l1) -- (v1);
	\draw[diagram line] (l2) -- (v1);
	\draw[diagram line] (v1) .. controls (1.1,2.8) and (1.4,2.8) .. (v2);
	\draw[diagram line] (v1) .. controls (1.1,2.2) and (1.4,2.2) .. (v2);
	\draw[diagram line] (v3) .. controls (2.1,2.8) and (2.4,2.8) .. (v4);
	\draw[diagram line] (v3) .. controls (2.1,2.2) and (2.4,2.2) .. (v4);
	\draw[diagram line] (v4) -- (r1);
	\draw[diagram line] (v4) -- (w1);
	\draw[diagram line] (l3) -- (w1);
	\draw[diagram line] (w1) .. controls (4.1,1.8) and (4.4,1.8) .. (w2);
	\draw[diagram line] (w1) .. controls (4.1,1.2) and (4.4,1.2) .. (w2);
	\draw[diagram line] (w3) .. controls (5.1,1.8) and (5.4,1.8) .. (w4);
	\draw[diagram line] (w3) .. controls (5.1,1.2) and (5.4,1.2) .. (w4);
	\draw[diagram line] (w4) -- (r2);
	\draw[diagram line] (w4) -- (r3);
	\foreach \v in {v1,v2,v3,v4,w1,w2,w3,w4} {
		\node[diagram vertex] at (\v) {};
	}
	\coordinate (ll1) at (9,3);
	\coordinate (ll2) at (9,2);
	\coordinate (ll3) at (9,1);
	\coordinate (vv1) at (10.5,2.5);
	\coordinate (vv2) at (12,1.5);
	\coordinate (rr1) at (13.5,3);
	\coordinate (rr2) at (13.5,2);
	\coordinate (rr3) at (13.5,1);
	\draw[diagram line] (ll1) -- (vv1);
	\draw[diagram line] (ll2) -- (vv1);
	\draw[diagram line] (vv1) -- (rr1);
	\draw[diagram line] (vv1) -- (vv2);
	\draw[diagram line] (ll3) -- (vv2);
	\draw[diagram line] (vv2) -- (rr2);
	\draw[diagram line] (vv2) -- (rr3);
	\node[diagram vertex,scale=2] at (vv1) {};
	\node[diagram vertex,scale=2] at (vv2) {};
	\node[left] at (l1) {$1$};
	\node[left] at (l2) {$2$};
	\node[left] at (l3) {$3$};
	\node[right] at (r1) {$1$};
	\node[right] at (r2) {$2$};
	\node[right] at (r3) {$3$};
	\node[left] at (ll1) {$1$};
	\node[left] at (ll2) {$2$};
	\node[left] at (ll3) {$3$};
	\node[right] at (rr1) {$1$};
	\node[right] at (rr2) {$2$};
	\node[right] at (rr3) {$3$};
\end{tikzpicture}
\caption{For $\beta_0^2<2\pi$, summing strings of bubbles approximately gives thickened vertices, where the thickened vertices each carry the weight \eqref{e.geo}.}
\label{f.resum.ex1}
\end{minipage}}

\bigskip

\fbox{\begin{minipage}{\linewidth}
\begin{tikzpicture}[baseline=(current bounding box.center)]
	\node at (-1.5,2) {$\displaystyle\sum_{|\vecalpha|,|\vecalpha'|,|\vecalpha''|\geq 1}$};
	\coordinate (l1) at (0,3);
	\coordinate (l2) at (0,2);
	\coordinate (l3) at (0,1);
	\coordinate (v1) at (0.5,2.5);
	\coordinate (v2) at (1,2.5);
	\node at (1.3,2.5) {$\scriptstyle\cdots$};
	\node at (1.3,1.8) {$|\vecalpha|$ vertices};
	\coordinate (v3) at (1.5,2.5);
	\coordinate (v4) at (2,2.5);
	\coordinate (w1) at (2.5,1.5);
	\coordinate (w2) at (3,1.5);
	\node at (3.3,1.5) {$\scriptstyle\cdots$};
	\node at (3.3,0.8) {$|\vecalpha'|$};
	\coordinate (w3) at (3.5,1.5);
	\coordinate (w4) at (4,1.5);
	\coordinate (u1) at (4.5,2.5);
	\coordinate (u2) at (5,2.5);
	\node at (5.3,2.5) {$\scriptstyle\cdots$};
	\node at (5.3,1.8) {$|\vecalpha''|$};
	\coordinate (u3) at (5.5,2.5);
	\coordinate (u4) at (6,2.5);
	\coordinate (r1) at (6.5,3);
	\coordinate (r2) at (6.5,2);
	\coordinate (r3) at (6.5,1);
	\draw[diagram line] (l1) -- (v1);
	\draw[diagram line] (l2) -- (v1);
	\draw[diagram line] (v1) .. controls (0.6,2.8) and (0.9,2.8) .. (v2);
	\draw[diagram line] (v1) .. controls (0.6,2.2) and (0.9,2.2) .. (v2);
	\draw[diagram line] (v3) .. controls (1.6,2.8) and (1.9,2.8) .. (v4);
	\draw[diagram line] (v3) .. controls (1.6,2.2) and (1.9,2.2) .. (v4);
	\draw[diagram line] (v4) -- (u1);
	\draw[diagram line] (v4) -- (w1);
	\draw[diagram line] (l3) -- (w1);
	\draw[diagram line] (w1) .. controls (2.6,1.8) and (2.9,1.8) .. (w2);
	\draw[diagram line] (w1) .. controls (2.6,1.2) and (2.9,1.2) .. (w2);
	\draw[diagram line] (w3) .. controls (3.6,1.8) and (3.9,1.8) .. (w4);
	\draw[diagram line] (w3) .. controls (3.6,1.2) and (3.9,1.2) .. (w4);
	\draw[diagram line] (w4) -- (u1);
	\draw[diagram line] (w4) -- (r3);
	\draw[diagram line] (u1) .. controls (4.6,2.8) and (4.9,2.8) .. (u2);
	\draw[diagram line] (u1) .. controls (4.6,2.2) and (4.9,2.2) .. (u2);
	\draw[diagram line] (u3) .. controls (5.6,2.8) and (5.9,2.8) .. (u4);
	\draw[diagram line] (u3) .. controls (5.6,2.2) and (5.9,2.2) .. (u4);
	\draw[diagram line] (u4) -- (r1);
	\draw[diagram line] (u4) -- (r2);
	\foreach \v in {v1,v2,v3,v4,w1,w2,w3,w4,u1,u2,u3,u4} {
		\node[diagram vertex] at (\v) {};
	}
	\coordinate (ll1) at (8.5,3);
	\coordinate (ll2) at (8.5,2);
	\coordinate (ll3) at (8.5,1);
	\coordinate (vv1) at (10,2.5);
	\coordinate (vv2) at (11,1.5);
	\coordinate (vv3) at (12,2.5);
	\coordinate (rr1) at (13.5,3);
	\coordinate (rr2) at (13.5,2);
	\coordinate (rr3) at (13.5,1);
	\draw[diagram line] (ll1) -- (vv1);
	\draw[diagram line] (ll2) -- (vv1);
	\draw[diagram line] (vv1) -- (vv2);
	\draw[diagram line] (ll3) -- (vv2);
	\draw[diagram line] (vv1) -- (vv3);
	\draw[diagram line] (vv2) -- (vv3);
	\draw[diagram line] (vv3) -- (rr1);
	\draw[diagram line] (vv3) -- (rr2);
	\draw[diagram line] (vv2) -- (rr3);
	\node[diagram vertex,scale=2] at (vv1) {};
	\node[diagram vertex,scale=2] at (vv2) {};
	\node[diagram vertex,scale=2] at (vv3) {};
	\node[left] at (l1) {$1$};
	\node[left] at (l2) {$2$};
	\node[left] at (l3) {$3$};
	\node[right] at (r1) {$1$};
	\node[right] at (r2) {$2$};
	\node[right] at (r3) {$3$};
	\node[left] at (ll1) {$1$};
	\node[left] at (ll2) {$2$};
	\node[left] at (ll3) {$3$};
	\node[right] at (rr1) {$1$};
	\node[right] at (rr2) {$2$};
	\node[right] at (rr3) {$3$};
\end{tikzpicture}
\caption{Another example of the phenomenon demonstrated in Figure~\ref{f.resum.ex1}.}
\label{f.resum.ex2}
\end{minipage}}
\end{figure}

The result \eqref{e.cumulant} shows that $\psi(u)$ and $\phi(H)$ are determined by their tree counterparts through a simple rescaling.
More precisely, defining 
\begin{align}
	\label{e.psi0}
	\psi_{0}(u)
	&:=
	- \sum_{n \geq 1} \frac{(-u)^n}{n!} \sum \text{ connected tree diagrams with $2n$ legs }\ ,
\\
    \label{e.phi0}
 \phi_0(H)
& := \sup_u \left\{
\psi_0(u)-u e^H
\right\}. 
\end{align} 

we have from \eqref{e.legendre}--\eqref{e.cumulant.expansion} and
\eqref{e.cumulant} that 
\begin{align}
	\label{e.psi.psi0}
	\psi(u)
	&=
	\left(1-\frac{\beta_0^2}{2\pi}\right)
	\psi_0\left(
	\frac{u}{1-\beta_0^2/2\pi}
	\right),
\\
	\label{e.phi.phi0}
	\phi(H)
	&=
	\left(1-\frac{\beta_0^2}{2\pi}\right)
	\phi_0(H).
\end{align}
These relations allow us to consider just the tree theory.
 In general, we take the variational formula \eqref{e.phi0.var}
below as the definition of $\phi_0$; \eqref{e.phi0} then holds in the
sense of the analytic continuation described after \eqref{e.legendre},
and so does \eqref{e.phi.phi0}, which follows from \eqref{e.psi.psi0}
on every branch; we assume this continuation, as in $d=1$. For details
see Appendix~\ref{a.legendre}.

In the next section, we will recall how the tree theory can be described by NLS.

\subsection{Tree theory via NLS}
\label{s.sub.nls}
Let us recall how the tree theory can be described by NLS.
To begin, consider the dynamical action and its scaled form
\begin{align}
	S[\tilsfZ,\sfZ]
	&:=
	\int \d t \d x \, \tilsfZ \Big( \partial_t - \frac{1}{2} \nabla^2 \Big) \sfZ 
	- \frac{\beta^2}{2} \tilsfZ^2 \, \sfZ^2\ ,
\\
	\label{e.action}
	s[\hatsfZ,\sfZ]
	:=
	\beta^2 S[\tilsfZ,\sfZ]
	&=
	\int \d t \d x \, \hatsfZ \Big( \partial_t - \frac{1}{2} \nabla^2 \Big) \sfZ - \frac{1}{2} \hatsfZ^2 \, \sfZ^2\ ,
	 \qquad
	 \hatsfZ := 
    \beta^2\widetilde Z  .
\end{align}
Here we treat $\beta^2$ as a bookkeeping constant and do not scale it as \eqref{e.beta}. Strictly speaking, since ultraviolet divergences are present, the vertex
$\tilsfZ^2\sfZ^2$ (or $\hatsfZ^2\sfZ^2$) should be regularized as in
\eqref{e.xi.e}, namely it should read
$\int \d x\,\d x'\,\delta_\e(x-x')\,
\tilsfZ(t,x)\sfZ(t,x)\tilsfZ(t,x')\sfZ(t,x')$
(and similarly with $\tilsfZ$ replaced by $\hatsfZ$).
However, since we will only consider the leading order contribution, namely those from the tree diagrams, regularization is not needed for our discussion.
Put $\sfZ_{T}(f_\fc|f_\ic):=\int \d x \d y\, f_{\fc}(x)\sfZ(T,x|0,y) f_{\ic}(y) $ and write
\begin{align}
	\label{e.pathint}
	\log \BK{ \exp\Big( -\frac{u}{\beta^2} \sfZ_{T}(f_\fc|f_\ic) \Big) }
	=
	\log 
	\int \D\hatsfZ \, \D\sfZ \, 
	\exp\Big( - \frac{1}{\beta^2} \sigma(\hatsfZ,\sfZ) \Big)\ ,
\end{align}
where $\D\hatsfZ\,\D\sfZ$ is normalized so that $\bk{1}=1$, 
\begin{align}
	\sigma(\hatsfZ,\sfZ)
	:=
	u \sfZ_{T}(f_\fc|f_\ic) + s[\hatsfZ,\sfZ]\ ,
\end{align}
and we have omitted the dependence of $\sigma$ on $u$.
One can expand the rhs of \eqref{e.pathint} into diagrams and order the result by increasing number of loops.
The leading order contribution, namely those from tree diagrams, gives the saddle point value of $-\frac{1}{\beta^2}\sigma$.
By definition, the contribution from tree diagrams is $-\frac{1}{\beta^2}\psi_0(u)$, see \eqref{e.psi0}, so writing $(P,Q)$ for the saddle point in $(\hatsfZ,\sfZ)$ we have
\begin{align}
\label{e.psi0.nls.}
	\psi_0(u)
	=
	\sigma(P,Q)
	=
	u Q_{T}(f_\fc|f_\ic) 
	+ 
	\int \d t \d x \, 
	P \Big( \partial_t - \frac{1}{2} \nabla^2 \Big) Q - \frac{1}{2} P^2Q^2\ .
\end{align}
Evaluating $\delta\sigma/\delta\hatsfZ\,|_{P,Q} = 0$ and
$\delta\sigma/\delta\sfZ\,|_{P,Q} = 0$ shows that $(P,Q)$ solves the
system of NLS equations in imaginary time
\begin{subequations}
\label{e.nls}
\begin{align}
	\label{e.nls.q}
	\partial_t Q &= \frac{1}{2} \nabla^2 Q + PQ^2\ ,
\\
	\label{e.nls.p}
	-\partial_t P &= \frac{1}{2} \nabla^2 P + QP^2\ ,	
\end{align}
\end{subequations}
with the initial and final data
\begin{align}
	Q(0,\cdott)=f_\ic\ ,
	\qquad
	P(T,\cdott)=-u f_\fc\ .
\end{align}

The functions $\psi_0(u)$ and $\phi_0(H)$ can be expressed in terms of
solutions of NLS, as already seen in \eqref{e.psi0.nls.}. Let us write
the expressions more cleanly. First, using \eqref{e.nls.q} to write the
first integrand in \eqref{e.psi0.nls.} as $P^2Q^2$ gives
\begin{align}
\label{e.psi0.nls}
	\psi_0(u)
	=
	u Q_{T}(f_\fc|f_\ic) 
	+ 
	\frac{1}{2} \int \d t \d x \, P^2Q^2\ .
\end{align}
Write $H=H_u$ for the argmin in the tree analog of \eqref{e.legendre},
use \eqref{e.phi0} to write $\phi_0(H)=\phi_0(H_u)=-ue^{H_u}+\psi_0(u)$,
and use the tree analog of \eqref{e.phi} to write
$Q_T(f_\fc|f_\ic)=e^{H}$. Doing so gives
\begin{align}
\label{e.phi0.nls}
	\phi_0(H)
	=
	\frac{1}{2} \int \d t \d x \, P^2Q^2\ .
\end{align}

The NLS formalism has an equivalent variational form.
Instead of working with the action in the response function form $(\hatsfZ,\sfZ)$ as \eqref{e.action}, let us consider the Lagrangian form
\begin{align}
	\label{e.action.lag}
	s_\lag[\sfZ,\partial_t\sfZ,\nabla^2\sfZ] 
	&:=
	\int \d t \d x\, \frac{1}{2\sfZ^2}\Big( \partial_t \sfZ - \frac{1}{2} \nabla^2 \sfZ \Big)^2 \ ,
\\
	\label{e.pathint.lag}
	\log \BK{\exp\Big( -\frac{u}{\beta^2} \sfZ_T(f_\fc|f_\ic) \Big)} 
	&= 
	\log \int \D\sfZ\, e^{- \frac{1}{\beta^2} (s_\lag[\sfZ,\partial_t\sfZ,\nabla^2\sfZ]+u\sfZ_T(f_\fc|f_\ic) ) } 	\ ,
\end{align}
where $\D\sfZ$ is normalized so that $\bk{1}=1$.
Equating the contribution from tree diagrams to the saddle point value gives
\begin{align}
	\psi_0(u)
	=
	\min_{\sfZ} \big\{ u\sfZ_T(f_\fc|f_\ic) + s_\lag[\sfZ,\partial_t\sfZ,\nabla^2\sfZ] \big\}\ .
\end{align}
Let us write this variational problem in a slightly different form.
Given a function $\rho(t,x)$, consider the heat equation driven by $\rho$ with initial data $f_\ic$
\begin{align}
	\label{e.he}
	\partial_t \sfZ = \frac{1}{2} \nabla^2 \sfZ + \rho \sfZ\ ,
	\qquad
	\sfZ(0,\cdott) = f_\ic\ 
\end{align}
and write the solution as
\begin{align}
	\sfZ[f_\ic,\rho] = \sfZ[f_\ic,\rho](\cdott,\cdott)
\end{align}
to highlight the $f_\ic,\rho$ dependence.
This way, the action in \eqref{e.action.lag} is equal to $\frac{1}{2} \int \d t \d x\,\rho^2$ for $\sfZ=\sfZ[f_\ic,\rho]$ and therefore
\begin{align}
	\label{e.psi0.var}
	\psi_0(u)
	=
	\min_{\rho} \Big\{ u\sfZ[f_\ic,\rho](T,f_\fc) + \frac{1}{2} \int \d t \d x\,\rho^2 \Big\}\ ,
\end{align}
where $\sfZ[f_\ic,\rho](T,f_\fc) := \int \d y \, \sfZ[f_\ic,\rho](T,y)f_\fc(y)$, and similarly to \eqref{e.phi0.nls} we have
\begin{align}
	\label{e.phi0.var}
	\phi_0(H)
	=
	\min_\rho \Big\{ 
		\frac{1}{2} \int \d t \d x\,\rho^2 
	\VB
		\sfZ[f_\ic,\rho](T,f_\fc) = e^{H}
	\Big\}\ .
\end{align}
Write $\rho_u$ for the argmin in \eqref{e.psi0.var}.
The variational expressions \eqref{e.psi0.var}--\eqref{e.phi0.var} are seen to match the NLS expressions \eqref{e.psi0.nls}--\eqref{e.phi0.nls} by identifying $Q=\sfZ[f_\ic,\rho_u]$ and $PQ=\rho_u$.
Note that \eqref{e.he} matches \eqref{e.nls.q} upon this identification.
Here and below, minima over $\rho$ are understood as infima over
$\rho\in L^2([0,T]\times\R^2)$, the fields with finite action, and
\eqref{e.psi0.var} holds for $u\geq0$. Since such $\rho$ need not be
bounded, $\sfZ[f_\ic,\rho]$ is then defined by approximation, using an
a priori bound which involves only the critical norm
$\|\rho\|_{L^2}$; see Appendix~\ref{a.var}. For $u<0$ the infimum in
\eqref{e.psi0.var} is $-\infty$, and $\psi_0(u)$ denotes the value at
the local minimizer obtained by continuation from $u=0$. We do not
address the existence of minimizers.

Equivalently, and without using the Legendre transform,
\eqref{e.phi0.nls} follows directly from the constrained variational
formula \eqref{e.phi0.var}: its Euler--Lagrange equations are
\eqref{e.nls}, with the optimal control $\rho=PQ$ as above and final
condition $P(T,\cdot)=-uf_\fc$, where $u$ now appears as the Lagrange
multiplier of the constraint, $u=-\phi_0'(H)e^{-H}$. In this form
\eqref{e.phi0.nls} holds for every critical point of
\eqref{e.phi0.var}, including those with $u<0$, which govern the upper
tail (see Appendix~\ref{a.legendre}).

\subsection{Symmetries and conservation laws of the tree theory}
\label{s.sub.sym}

In $d=2$ the tree theory has exact symmetries and conservation
laws, which we collect here. They concern the NLS system \eqref{e.nls}
and the variational problems \eqref{e.psi0.var}--\eqref{e.phi0.var};
derivations are given in Appendix~\ref{a.structure}, and numerical
checks in Appendix~\ref{a.numerics}. They hold formally for all
solutions with sufficient decay at infinity, for every $H$, in both
tails. Apart from dilations, these identities are the imaginary-time
counterparts of classical properties of the two-dimensional cubic NLS,
its pseudo-conformal invariance \cite{talanov1970focusing} and its
virial identity \cite{vlasov1971averaged,glassey1977blowing}, see
\cite{sulem1999nonlinear} for a review, and of the Appell
transformation of the heat equation \cite{appell1892equation}. To our
knowledge, they have not been used before for weak-noise large
deviations, and their consequences derived here are new: the reduction
\eqref{e.sym.reduction} of Gaussian data to the single invariant \eqref{e.sym.I}, the
Hamilton--Jacobi relation \eqref{e.sym.hj}, the exact focusing time
\eqref{e.struct.tf}, and the structure of the optimal upper-tail
history (Section~\ref{r.sub.soliton} and Appendix~\ref{a.structure}).

\paragraph{\it Dilations.}
The tree theory inherits the marginality of the problem. If
$\sfZ=\sfZ[f_\ic,\rho]$ solves \eqref{e.he}, then for any $a>0$ the
rescaled field $\tilde\sfZ(t,x):=\sfZ(a^2t,ax)$ solves \eqref{e.he}
with control $\tilde\rho(t,x):=a^2\rho(a^2t,ax)$ and initial data
$f_\ic(a\,\cdot)$, while the cost $\frac12\int\d t\d x\,\rho^2$ is
unchanged, since $d=2$. This is the $L^2$-criticality of the cubic NLS
\eqref{e.nls} in two dimensions. Consequently, $\phi_0$ is invariant
under $(T,f_\ic,f_\fc)\mapsto(T/a^2,f_\ic(a\,\cdot),a^2f_\fc(a\,\cdot))$,
which preserves $\int\d x\,f_\fc$. For $f_\ic=1$ and $f_\fc=\hk_\delta$
(defined in Section~\ref{s.sub.rate.typ} below), $\phi_0$ therefore
depends on $T$ and $\delta$ only through $T/\delta$, as illustrated by
\eqref{e.typ.A2.heat} below, and large $T$ at fixed $\delta$ is equivalent to
small $\delta$ at fixed $T$. The consequences for the logarithmic
corrections of the upper tail are given after
\eqref{e.phi0.upper.refined}.

\paragraph{\it Appell transformation.} Besides dilations, the problem is
invariant under a transformation which reparametrizes time as
$s=t/(1+ct)$, with $c\in\R$ and $1+ct>0$, and rescales space as $y=x/(1+ct)$:
\begin{align}
	\label{e.sym.appell}
	\tilde\sfZ(t,x)=\frac{e^{-c|x|^2/(2(1+ct))}}{1+ct}\,\sfZ(s,y),
	\qquad
	\tilde\rho(t,x)=\frac{\rho(s,y)}{(1+ct)^2}.
\end{align}
As shown in Appendix~\ref{a.structure}, it maps a solution of \eqref{e.he} on $[0,T]$, with initial data
$f_\ic$, onto a solution on $[0,\tilde T]$, $\tilde T=T/(1-cT)$ (for $cT<1$), with
initial data $e^{-c|x|^2/2}f_\ic$. The cost is invariant,
$\int_0^{\tilde T}\d t\int\d x\,\tilde\rho(t,x)^2
=\int_0^{T}\d s\int\d y\,\rho(s,y)^2$, and so is the
quantity constrained in \eqref{e.phi0.var},
$\int\d x\,\tilde f_\fc\,\tilde\sfZ(\tilde T,x)
=\int\d x\,f_\fc\,\sfZ(T,x)$, where the test function $\tilde f_\fc$
is $f_\fc$ rescaled and multiplied by a Gaussian factor, see
\eqref{e.sym.appell.obs}. Hence $\phi_0$ and $\psi_0$ are the same for
the data $(f_\ic,f_\fc,T)$ and $(e^{-c|x|^2/2}f_\ic,\tilde f_\fc,\tilde T)$. Together with the corresponding transformation of $P$, it is
a symmetry of the NLS system \eqref{e.nls}, but only in $d=2$, see Appendix~\ref{a.structure} for details. 
Since it maps Gaussians to Gaussians, it implies a reduction of
parameters for Gaussian data $f_\ic=e^{-a|x|^2/2}$ and
$f_\fc=Ke^{-b|x|^2/2}$. With the invariant
\begin{align}
\label{e.sym.I}
I=(1+aT)(1+bT)-1
\end{align}
and the typical value
$H_c=\log\int\d x\,f_\fc\,e^{\frac T2\nabla^2}f_\ic
=\log[2\pi K/(a+b+abT)]$, both preserved by the transformation and by
dilations, the rate function takes the form
\begin{align}
\label{e.sym.reduction}
\phi_0(H)=\Phi_I(H-H_c),
\end{align}
with a single function $\Phi_I$ for each value of $I$. For $f_\ic=1$ and
$f_\fc=\hk_\delta$, $I=T/\delta$ and $H_c=0$, which recovers the
dilation invariance as a special case.

\paragraph{\it Conservation laws.} Let $\rho=PQ$ and
$J=P\nabla Q-Q\nabla P$. Along any solution of \eqref{e.nls},
$\partial_t\rho=\frac12(P\nabla^2Q-Q\nabla^2P)=\frac12\nabla\cdot J$,
so that the mass $\int\d x\,\rho$ is independent of $t$. At $t=T$ it
equals $-u\int\d x\,f_\fc Q(T,x)=-ue^{H}$, which is $\phi_0'(H)$ by the
relation $u=-\phi_0'(H)e^{-H}$ of Section~\ref{s.sub.nls}; hence the
optimal control satisfies
\begin{align}
	\label{e.mass.slope}
	\int\d x\,\rho(t,x)=\phi_0'(H)\qquad\text{for all }t\in[0,T].
\end{align}
Likewise, the momentum $\int\d x\,J$ and the energy
\begin{align}
	\label{e.sym.E}
	E=\int\d x\,\Big(\frac12\nabla P\cdot\nabla Q-\frac12P^2Q^2\Big)
\end{align}
are independent of $t$ (Appendix~\ref{a.structure}).

\paragraph{\it Virial identity.} 
For any solution of \eqref{e.nls}, in particular for the optimal
control, the second moment $M(t)=\int\d x\,|x|^2\rho(t,x)$
satisfies, in $d=2$ only,
\begin{align}
	\label{e.sym.virial}
	M''(t)=-4E,
	\qquad\text{i.e.}\qquad
	M(t)=M(0)+M'(0)\,t-2E\,t^2 ,
\end{align}
which is the counterpart of the virial identity of the $L^2$-critical
NLS.

\paragraph{\it Hamilton--Jacobi relation.} The energy is the derivative
of the rate function with respect to the final time,
\begin{align}
	\label{e.sym.hj}
	\frac{\partial\phi_0}{\partial T}\Big|_{H,f_\ic,f_\fc}=E ,
\end{align}
so that, by \eqref{e.sym.I}, $E=(\partial I/\partial T)\,\partial_I\phi_0$
for Gaussian data, e.g.\ $E=\delta^{-1}\partial_I\phi_0$ for $f_\ic=1$
and $f_\fc=\hk_\delta$. It follows from the standard relation between the optimal cost of a control problem and its Hamiltonian, which here equals $E$ (Appendix~\ref{a.structure}); we have also checked it numerically (Appendix~\ref{a.numerics}).
For flat initial data, $E\le0$: delaying an admissible control on
$[0,T]$ by $\tau$, with $\rho=0$ on $[0,\tau]$, where $\sfZ$ stays equal
to $1$, gives an admissible control on $[0,T+\tau]$ with the same cost,
so that $\phi_0$ is non-increasing in $T$ and $E\le0$ by
\eqref{e.sym.hj}.

These identities constrain the optimal histories in both tails. In
the upper tail they determine the structure of the optimal history and
lead to the conjecture \eqref{e.phi0.upper.conj}
(Section~\ref{r.sub.soliton}); their implications for the lower tail
are discussed in Section~\ref{r.sub.lower}.

\subsection{Process level large deviations}
\label{r.sub.proc}
Our discussion on large deviations can be extended to the \emph{process level}.
So far we have been focusing on the large deviations of one observable $Z_{T,\e}(f_\fc|f_\ic)$, but one can also consider the large deviation of the process $Z_\e(t,x)$ for fixed initial data $Z_\e(t,\cdott)=f_\ic$ and time interval $[0,T]$.
Generalizing \eqref{e.phi.phi0} and \eqref{e.phi0.var}, we expect the following to hold
\begin{align}
	\label{e.proc.ldp}
	\log \Pr\big[ Z_\e = \sfY + o(1) \big]
	=
	- \frac{1}{\beta_\e^2}\Big( 1-\frac{\beta_0^2}{2\pi} \Big) \Phi_0[\sfY] + o\Big(\frac{1}{\beta_\e^2}\Big)\ ,
\end{align}
where $\sfY=\sfY(t,x)$,
\begin{align}
	\label{e.Phi0}
	\Phi_0[\sfY] 
	:=
	\min_\rho \Big\{ 
		\frac{1}{2} \int \d t \d x\,\rho^2 
	\VB
		\sfZ[f_\ic,\rho] = \sfY
	\Big\}\ ,
\end{align}
and the equality within $\Pr$ needs to be interpreted in the weak sense, by integrating against continuous test functions, because $Z_\e$ is rough at small scales.
The 1d analog of \eqref{e.proc.ldp} is rigorously proven in \cite{lin2021short}; note that the scaling by $\beta_0$ is absent in 1d.
It is an interesting mathematical question to rigorously prove \eqref{e.proc.ldp}, more precisely its mathematical version as a large deviation principle.

\subsection{Properties of the tree rate function}
\label{s.sub.rate}

We now extract some information on the shape of the tree-level rate
function $\phi_0$. By \eqref{e.phi.phi0}, these results immediately
determine the corresponding subcritical rate function $\phi$; as we
will see in Section~\ref{s.shf.ld}, the same tree rate function also
governs the weak-disorder SHF regime. We first study $\phi_0$ in a
neighborhood of its minimum and translate the result into the typical
fluctuations of the subcritical observable. We then study its two
tails. For large positive $H$, the optimal fluctuation is controlled
by the Townes soliton, while for large negative $H$ we consider the
corresponding inviscid regime.
\medskip

\begin{figure}[!htbp]
\centering
\includegraphics[width=\linewidth]{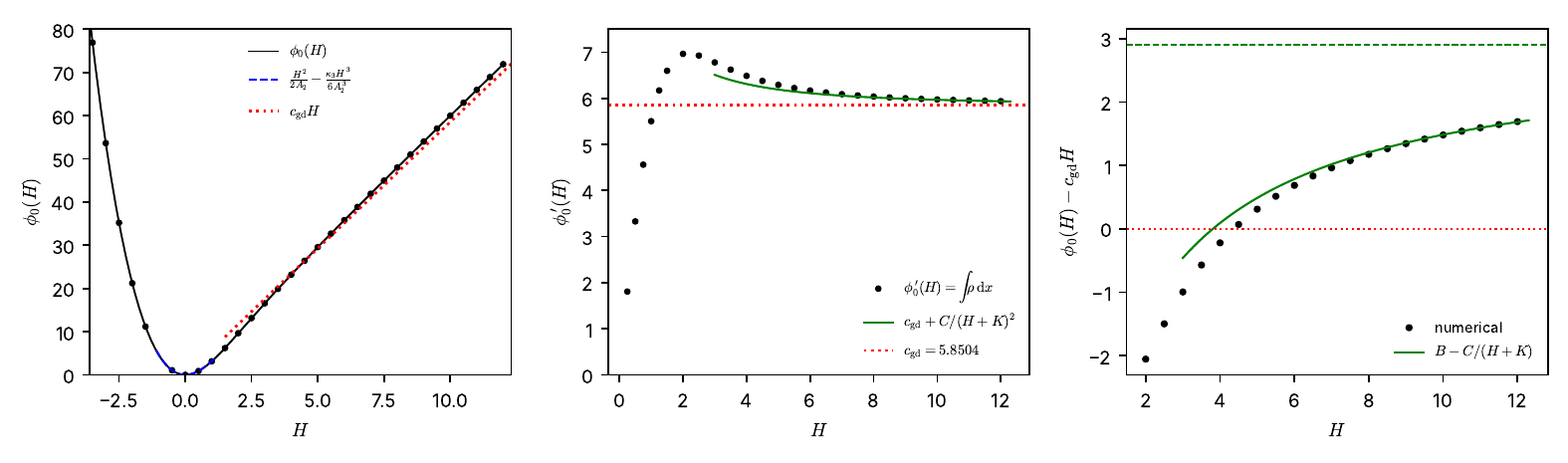}
\caption{Numerical tree rate function for $f_\ic=1$,
$f_\fc=\hk_\delta$, $T=1$, $\delta=1/4$. Left: $\phi_0(H)$; dots are
computed values, and the line is a cubic interpolation using both
$\phi_0$ and $\phi_0'$, the latter being obtained directly from the
optimal control through \eqref{e.mass.slope}. The dashed line is the
expansion to third order around the typical value,
$H^2/(2A_2)-\kappa_3H^3/(6A_2^3)$, with $A_2=\log(1+T/\delta)/4\pi$ and
$\kappa_3$ the coefficient of $g_{\rm R}^2$ in \eqref{e.typ.k3}; the dotted line is $c_\gd H$. For
$H\ge2$ the values are extrapolated from two resolutions, computed in
the time-symmetric frame of Appendix~\ref{a.structure}
(Appendix~\ref{a.numerics}). Middle: the slope $\phi_0'(H)$, which
equals the conserved mass $\int\d x\,\rho$ of the optimal control; it
approaches $c_\gd$ from above, and the solid line is the
parameter-free prediction $c_\gd+C/(H+K)^2$ of \eqref{e.struct.slope},
with $C\simeq17.14$ and $K\simeq2.10$. Right: $\phi_0(H)-c_\gd H$. The
proven bounds \eqref{e.phi0.upper.refined} allow it to grow as $\log H$;
instead, it saturates, following $B-C/(H+K)$ (solid line) with the
single fitted constant $B\simeq2.90$ (dashed line), in agreement with
the conjecture \eqref{e.phi0.upper.conj}. It is negative at moderate
$H$, so that the curve crosses the line $c_\gd H$ near $H\simeq4.5$ in
the left panel.}
\label{f.num.phi0}
\end{figure}

The function $\phi_0$, computed numerically for the heat-kernel
   test function, is shown in Figure~\ref{f.num.phi0}; the method and
   further results are described in Appendix~\ref{a.numerics}.

\subsubsection{Typical value and quadratic fluctuations}
\label{s.sub.rate.typ}

Let
\begin{align}
	\label{e.typ.z0}
	H_\e
	&:=
	\log Z_{T,\e}(f_\fc|f_\ic),
	&
	z_0
	&:=
	\sfZ[f_\ic,0](T,f_\fc)
	=
	\int \d x\,
	f_\fc(x)
	\left(
	e^{\frac{T}{2}\nabla^2}f_\ic
	\right)(x),
	&
	H_c
	&:=
	\log z_0 .
\end{align}
The free solution $\rho=0$ corresponds to $H=H_c$ and gives the
minimum of the tree rate function $\phi_0$. Since
\eqref{e.phi.phi0} relates $\phi$ and $\phi_0$ by a positive
multiplicative constant, they have the same minimizer. Hence $H_c$ is
also the typical value of the subcritical random variable $H_\e$, and
$\BK{H_\e}\to H_c$ as $\e\to0$.
We now determine the behavior of $\phi_0$ near this minimum.

To this end, define the forward and backward free solutions
\begin{align}
	\label{e.typ.qp}
	q_0(t,x)
	&:=
	\left(
	e^{\frac{t}{2}\nabla^2}f_\ic
	\right)(x),
	&
	p_0(t,x)
	&:=
	\left(
	e^{\frac{T-t}{2}\nabla^2}f_\fc
	\right)(x),
\end{align}
and
\begin{align}
	\label{e.typ.A2}
	A_2
	:=
	\int_0^T \d t\int \d x\,
	q_0(t,x)^2 p_0(t,x)^2 .
\end{align}
Expanding the solution of \eqref{e.he} around $\rho=0$ gives
\begin{align}
	\label{e.typ.Zexp}
	\sfZ[f_\ic,\rho](T,f_\fc)
	=
	z_0
	+
	\int_0^T \d t\int \d x\,
	q_0(t,x)p_0(t,x)\rho(t,x)
	+
	O(\rho^2).
\end{align}
Inserting this expansion into the variational formula
\eqref{e.psi0.var}, we see that, for small $u$, the minimizing field is $
	\rho_u(t,x)
	=
	-u\,q_0(t,x)p_0(t,x)
	+
	O(u^2)$,
and hence
\begin{align}
	\label{e.typ.psi}
	\psi_0(u)
	=
	z_0 u
	-
	\frac{A_2}{2}u^2
	+
	O(u^3).
\end{align}

Using the Legendre relation \eqref{e.phi0}, with
$H=H_c+\delta H$, gives
\begin{align}
	\label{e.typ.phi}
	\phi_0(H)
	=
	\frac{z_0^2}{2A_2}
	(H-H_c)^2
	+
	O\big((H-H_c)^3\big).
\end{align}
In particular,
\begin{align}
	\label{e.typ.curvature}
	\phi_0(H_c)=\phi_0'(H_c)=0,
	\qquad
	\phi_0''(H_c)
	=
	\frac{z_0^2}{A_2}.
\end{align}

Combining \eqref{e.typ.phi} with \eqref{e.phi.phi0}, the subcritical
rate function therefore behaves as
\begin{align}
	\label{e.typ.phi.sub}
	\phi(H)
	=
	\left(1-\frac{\beta_0^2}{2\pi}\right)
	\frac{z_0^2}{2A_2}
	(H-H_c)^2
	+
	o\big((H-H_c)^2\big).
\end{align}

Equivalently, at the level of the quadratic approximation, the leading
variance of $H_\e$ is
\begin{align}
	\label{e.typ.var}
	\Bk{H_\e^2}_\c
	=
	\frac{\beta_\e^2}{1-\beta_0^2/2\pi}
	\frac{A_2}{z_0^2}
	+
	o(\beta_\e^2).
\end{align}
For the flat initial condition $f_\ic=1$ and a normalized final test
function $\int \d x\,f_\fc(x)=1$, one has $z_0=1$ and hence $H_c=0$.
In particular, for the heat-kernel test function
$f_\fc(x)=\hk_\delta(x):=(2\pi\delta)^{-1}
\exp(-|x|^2/(2\delta))$, one finds
\begin{align}
	\label{e.typ.A2.heat}
	A_2
	=
	\frac{1}{4\pi}
	\log\left(1+\frac{T}{\delta}\right).
\end{align}

Pushing the small-$u$ expansion of \eqref{e.psi0.var} to third
order (Appendix~\ref{a.var}) gives the leading skewness. For
$f_\ic=1$ and $f_\fc=\hk_\delta$, writing
$g_{\rm R}=\beta_\e^2/(1-\beta_0^2/2\pi)$ for the resummed vertex
weight \eqref{e.geo}, as in the Introduction, and $L_\delta:=\log(1+T/\delta)$,
\begin{align}
	\label{e.typ.k3}
	\Bk{H_\e^3}_\c
	=
	\frac{3g_{\rm R}^2}{8\pi^2}
	\Big[
	L_\delta\log\frac43
	-\mathrm{Li}_2\big(\tfrac14\big)
	+\mathrm{Li}_2\Big(\frac{\delta}{4(T+\delta)}\Big)
	\Big]
	+o(\beta_\e^4),
\end{align}
where $\mathrm{Li}_2$ is the dilogarithm. The terms of order
$L_\delta^2$ cancel, and the result is positive: $H_\e$ is skewed
towards its heavier, linear upper tail (Section~\ref{r.sub.soliton}).
Both the variance \eqref{e.typ.var} and the third cumulant
\eqref{e.typ.k3} are confirmed by the numerical solution of the tree
theory, see Appendix~\ref{a.numerics}. The analogous result for the
linearly smeared KPZ height is given in Section~\ref{s.sub.kpz}, see
\eqref{e.typ.k3.height} below. For the weak-disorder SHF, $g_{\rm R}$
is replaced by $4\pi/|\theta|$, see Section~\ref{s.shf.ld}.

\paragraph{\it Remark on higher cumulants.}
Higher weak-noise cumulants of $H_\e$ can similarly be obtained from
the prelimit scaled cumulant generating function
$\chi_\e(p):=\beta_\e^2
\log\BK{\exp(pH_\e/\beta_\e^2)}$.
Formally, $\chi_\e(p)\to\chi(p)$, where
$\chi(p)=\sup_H\{pH-\phi(H)\}$. Combining this with
\eqref{e.legendre} gives parametrically
$\chi'(p)=\log\psi'(u)$ and $p=-u\psi'(u)$.
Thus, provided the convergence is sufficiently regular near the
origin, the leading higher cumulants of $H_\e$ are determined by the
derivatives of $\psi$ at $u=0$, and hence, through
\eqref{e.psi.psi0}, by the tree function $\psi_0$.
Note that $\chi$ is a Legendre transform in $H$ rather than in
$Z=e^H$; its tree counterpart $\chi_0$, introduced in
\eqref{e.chi0} below, captures the upper tail.

\subsubsection{Upper tail and Townes soliton}
\label{r.sub.soliton}

We now turn to the upper tail asymptotics of the tree rate function
$\phi_0(H)$ as $H\to+\infty$, for fixed $T$.
For the flat initial condition $f_\ic=1$, and assuming in addition that
$f_\fc$ is continuous and positive at some point, which by translation
invariance we may take to be the origin, $f_\fc(0)>0$, we will show
that the leading asymptotics is exactly controlled by the ground-state
solution of the stationary NLS equation, namely the Townes soliton.

To describe the stationary solitons, consider
\begin{align}
	\label{e.nls.stat}
	R = \frac{1}{2} \nabla^2 R + R^3\ ,	
	\qquad
	R = R(x)\ .
\end{align}
In 2d, this equation has infinitely many radially symmetric, localized
solutions, which can be labeled by their number of nodes
\cite{grillakis1990existence}; non-radial solutions also exist
\cite{carr2006vortices}.
Each of them gives rise to a one-parameter family of soliton
solutions of \eqref{e.nls} via
\begin{subequations}
\label{e.soliton}
\begin{align}
	\label{e.soliton.Q}
	Q(t,x) &= e^{\lambda t} \sqrt{\lambda} R(\sqrt{\lambda} x)\ ,
\\
	\label{e.soliton.P}
	P(t,x) &= e^{-\lambda t} \sqrt{\lambda} R(\sqrt{\lambda} x)\ .
\end{align}
\end{subequations}
Here $\lambda>0$ is, at this stage, an arbitrary parameter: the family
is generated by the scale invariance discussed at the beginning of
Section~\ref{s.sub.rate}, and $\lambda$ fixes both the exponential
growth rate and the spatial scale $\lambda^{-1/2}$; it will be selected
below.

Referring to \eqref{e.phi0.nls}, the action associated with the
soliton solution \eqref{e.soliton} is
\[
\frac{1}{2}\int_0^T \d t \int \d x\,P^2Q^2
=
\frac{\lambda T}{2}\int \d x\,R^4 .
\]
The Pohozaev identity further yields
$\int \d x\,R^4=2\int \d x\,R^2$\ \cite{weinstein1983nonlinear}, so among the localized solutions
of \eqref{e.nls.stat} we select the one with the smallest square
integral. This solution, which we write as $R_\gd$, is known as the
ground state or Townes soliton \cite{chiao1964self}; it is
nodeless, and is the unique positive solution up to translations
\cite{kwong1989uniqueness}. It obeys \cite{carr2006vortices}
\begin{align}
	\int \d x\,R_\gd(x)^2 := c_\gd = 5.850448\ldots
\end{align}

For the flat initial condition $f_\ic=1$ and the class of final test
functions specified above, we will prove the exact leading upper-tail
asymptotics
\begin{align}
	\label{e.phi0.upper}
	\phi_0(H)
	=
	c_\gd H+O(\log H)\ ,
	\qquad
	T\text{ fixed},\quad H\to+\infty .
\end{align}
In particular,
$\phi_0(H)=c_\gd H+o(H)$.
Although our main result is stated for fixed $T$, we will keep track
of the $T$-dependence of the subleading terms in the proof. This will
allow us to identify below the regime in which the linear tail persists
when $T$ is also large.

We first prove the upper bound from the variational form of $\phi_0$
in \eqref{e.phi0.var} (this proof is an adaptation of the methods developed in 
\cite{gaudreaulamarre2023kpz})
\begin{align}
	\label{e.pf.1}
	\phi_0(H)
	=
	\min_\rho \Big\{ 
		\frac{1}{2} \int \d t \d x\,\rho^2 
	\VB
		\sfZ[f_\ic,\rho](T,f_\fc) = e^{H}
	\Big\}
	\leq 
	c_\gd H + o(H)\ ,
	\qquad
	f_\ic(x) = 1\ ,
\end{align}
again for $T$ fixed and $H\gg 1$.
The first step is a functional comparison.
Consider the solution
\begin{subequations}
\label{e.soliton.gd}
\begin{align}
	\label{e.soliton.gd.Q}
	Q_\gd(t,x) &= e^{\lambda t} \sqrt{\lambda}\,
	R_\gd(\sqrt{\lambda} x)\ ,
\\
	\label{e.soliton.gd.P}
	P_\gd(t,x) &= e^{-\lambda t} \sqrt{\lambda}\,
	R_\gd(\sqrt{\lambda} x)\ .
\end{align}
\end{subequations}
given by $R_\gd$, with $\lambda>0$ kept free for the moment.

Let $\rho_\gd := P_\gd Q_\gd$.
Note that $Q_\gd$ solves \eqref{e.he} for $\rho=\rho_\gd$, so
\begin{align}
	Q_\gd = \sfZ\big[ Q_\gd(0,\cdott), \rho_\gd \big]\ ,
	\qquad
	Q_\gd(0,x) = \sqrt{\lambda}\,
	R_\gd(\sqrt{\lambda} x)\ .
\end{align}

The function $R_\gd(x)$ decreases in $|x|$ by
\cite[Theorem~2]{gidas1981symmetry}. Since $f_\ic(x)=1$, it follows that
\[
Q_\gd(0,x)
=
\sqrt{\lambda}\,R_\gd(\sqrt{\lambda}\,x)
\leq
\sqrt{\lambda}\,R_\gd(0)\,f_\ic(x).
\]

Further, $\sfZ[f,\rho]$ is linear in $f$ and, by the Feynman--Kac representation
of \eqref{e.he}, is increasing in $f$.
Hence we obtain the following
functional comparison:
\begin{align}
	\sfZ[f_\ic,\rho_\gd](t,x)
	\geq
	\frac{1}{\sqrt{\lambda}R_\gd(0)}Q_\gd(t,x)\ ,
	\qquad
	t\in[0,T]\ , \ x\in\R^2\ .
\end{align}

Setting $t=T$, inserting \eqref{e.soliton.gd.Q} into the rhs,
and integrating both sides against $f_\fc$ gives
\begin{align}
	\label{e.pf.2}
	\sfZ[f_\ic,\rho_\gd](T,f_\fc)
	&\geq
	\frac{e^{\lambda T}}{R_\gd(0)}
	\int_{\R^2} \d x\,
	R_\gd\big(\sqrt{\lambda}\,x\big) f_\fc(x)
	\nonumber\\
	&=
	e^{\lambda T}
	\frac{1}{\lambda R_\gd(0)}
	\int_{\R^2} \d x\,
	R_\gd(x) f_\fc\big(x/\sqrt{\lambda}\big)
	=: e^{H_\lambda}\ .
\end{align}
Write
\begin{align}
	\label{e.B.lambda}
	H_\lambda
	&=
	\lambda T+B_\fc(\lambda),
\\
	B_\fc(\lambda)
	&:=
	\log\left[
	\frac{1}{R_\gd(0)}
	\int_{\R^2}\d x\,
	R_\gd(\sqrt{\lambda}\,x)f_\fc(x)
	\right].
\end{align}
Since $f_\fc$ is integrable and nonnegative,
$B_\fc(\lambda)\to\log\|f_\fc\|_1$ as $\lambda\downarrow0$.
On the other hand, since $f_\fc$ is continuous at the origin with
$f_\fc(0)>0$, while $R_\gd$ is positive and exponentially localized
\cite{weinstein1983nonlinear},
\begin{align}
	\label{e.B.lambda.large}
	B_\fc(\lambda)
	=
	-\log\lambda+\kappa_\fc+o(1),
	\qquad
	\lambda\to\infty,
\end{align}
where
\[
\kappa_\fc
:=
\log\left[
\frac{f_\fc(0)}{R_\gd(0)}
\int_{\R^2}\d x\,R_\gd(x)
\right].
\]
Thus, with $\log^+ a:=\max\{\log a,0\}$,
\begin{align}
	\label{e.B.lambda.uniform}
	B_\fc(\lambda)
	=
	-\log^+\lambda+O(1).
\end{align}
Consequently, for the value of $\lambda$ corresponding to a height
$H=H_\lambda$, this relation can be inverted, whenever
$H\to\infty$ with $\log T=o(H)$, as
\begin{align}
	\label{e.lambda.H}
	\lambda T
	=
	H+\log^+\!\left(\frac{H}{T}\right)+O(1).
\end{align}

Next, by the Feynman--Kac representation for \eqref{e.he},
$\sfZ[f_\ic,\rho]$ is increasing in $\rho$. Moreover, replacing
$\rho$ by $|\rho|$ leaves the cost $\frac12\int \d t\,\d x\,\rho^2$
unchanged and can only increase $\sfZ[f_\ic,\rho](T,f_\fc)$.
Hence, in the variational problem with the constraint
$\sfZ[f_\ic,\rho](T,f_\fc)\geq e^H$, we may restrict to $\rho\geq0$.

Recall that $e^{H_c}=\sfZ[f_\ic,0](T,f_\fc)$.
For any $\rho\geq0$ such that
$\sfZ[f_\ic,\rho](T,f_\fc)\geq e^H$, with $H\geq H_c$, the map
$a\mapsto\sfZ[f_\ic,a\rho](T,f_\fc)$ is continuous and increasing
for $a\in[0,1]$, with value $e^{H_c}$ at $a=0$. Therefore there
exists $a_*\in[0,1]$ such that
$\sfZ[f_\ic,a_*\rho](T,f_\fc)=e^H$, while
$\frac12\int \d t\,\d x\,(a_*\rho)^2\leq
\frac12\int \d t\,\d x\,\rho^2$.
Thus the equality constraint in \eqref{e.pf.1} can equivalently be
replaced by the inequality constraint $\geq e^H$ for $H\geq H_c$,
namely
\begin{align}
	\label{e.pf.3}
	\phi_0(H)
	=
	\min_\rho \Big\{ 
		\frac{1}{2} \int \d t \d x\,\rho^2 
	\VB
		\sfZ[f_\ic,\rho](T,f_\fc) \geq e^{H}
	\Big\}\ ,
	\quad
	H \geq H_c\ .
\end{align}
Combining \eqref{e.pf.2}--\eqref{e.pf.3} gives
\[
\phi_0(H_\lambda)
\leq
\frac{T}{2}\int \d x\,\rho_\gd^2
=
\frac{\lambda T}{2}\int \d x\,R_\gd^4
=
c_\gd\lambda T .
\]
Using \eqref{e.lambda.H} and renaming $H_\lambda\mapsto H$ therefore
gives the more precise upper bound
\begin{align}
	\label{e.pf.upper}
	\phi_0(H)
	\leq
	c_\gd H
	+
	c_\gd\log^+\!\left(\frac{H}{T}\right)
	+
	O(1),
	\qquad
	H\to+\infty,\quad \log T=o(H).
\end{align}
In particular, for fixed $T$ this proves \eqref{e.pf.1}.

We now prove the matching lower bound. The key ingredient is the sharp
form of the two-dimensional Gagliardo--Nirenberg interpolation inequality
\cite{gagliardo1958proprieta,nirenberg1959elliptic}.
In the normalization \eqref{e.nls.stat} and in two dimensions, it reads,
for every $v\in H^1(\R^2)$,
\begin{align}
	\label{e.gn.townes}
	\int_{\R^2}\d x\,|v|^4
	\leq
	\frac{1}{c_\gd}
	\left(\int_{\R^2}\d x\,|v|^2\right)
	\left(\int_{\R^2}\d x\,|\nabla v|^2\right).
\end{align}
The constant $1/c_\gd$ is optimal, and equality is attained for
$v=R_\gd$ (more generally, up to the natural symmetries of the
inequality), as shown by Weinstein
\cite[Eq.~(1.2) and Corollary~2.1]{weinstein1983nonlinear}.
Here and below, we denote
$\|f\|_p:=(\int_{\R^2}\d x\,|f(x)|^p)^{1/p}$.
Consequently, for any real $\rho\in L^2(\R^2)$,
\begin{align}
	\label{e.gn.form}
	\left\langle
	v,\left(\frac12\nabla^2+\rho\right)v
	\right\rangle
	&\leq
	-\frac12\|\nabla v\|_2^2
	+
	\|\rho\|_2\|v\|_4^2
	\nonumber\\
	&\leq
	-\frac12\|\nabla v\|_2^2
	+
	\frac{\|\rho\|_2}{\sqrt{c_\gd}}
	\|v\|_2\|\nabla v\|_2
	\nonumber\\
	&\leq
	\frac{\|\rho\|_2^2}{2c_\gd}\|v\|_2^2 .
\end{align}
where in the last step we completed the square, using
$-\frac12 a^2+ab=-\frac12(a-b)^2+\frac12 b^2\leq\frac12 b^2$,
with $a=\|\nabla v\|_2$ and
$b=\|\rho\|_2\|v\|_2/\sqrt{c_\gd}$.
The important point is that \eqref{e.gn.form} applies at each time to
an arbitrary space--time control $\rho(t,x)$; no stationary-soliton
ansatz is made in the lower bound.

For the flat initial condition, set
\begin{align}
	w(t,x)
	:=
	\sfZ[1,\rho](t,x)-1.
\end{align}
Then $w(0,x)=0$ and \eqref{e.he} gives
\begin{align}
	\partial_t w
	=
	\frac12\nabla^2 w+\rho w+\rho .
\end{align}
Using \eqref{e.gn.form} and Cauchy--Schwarz,
\begin{align}
	\frac12\frac{\d}{\d t}\|w(t)\|_2^2
	&=
	\left\langle
	w,\left(\frac12\nabla^2+\rho\right)w
	\right\rangle
	+
	\int \d x\,\rho w
	\nonumber\\
	&\leq
	\frac{\|\rho(t)\|_2^2}{2c_\gd}\|w(t)\|_2^2
	+
	\|\rho(t)\|_2\|w(t)\|_2 .
\end{align}
Writing $r(t):=\|w(t)\|_2$, we obtain
\begin{align}
	r'(t)
	\leq
	\frac{\|\rho(t)\|_2^2}{2c_\gd}r(t)
	+
	\|\rho(t)\|_2 .
\end{align}
Since $r(0)=0$, we use the inhomogeneous Gronwall inequality: if
$r'(t)\leq a(t)r(t)+b(t)$ with $a,b\geq0$, then
$r(T)\leq\int_0^T \d s\,b(s)
\exp(\int_s^T \d t\,a(t))$.
Here
$a(t)=\|\rho(t)\|_2^2/(2c_\gd)$ and
$b(t)=\|\rho(t)\|_2$. Introducing
$S_\rho:=\frac12\int_0^T\d t\,\|\rho(t)\|_2^2$, we have
$\int_s^T \d t\,a(t)\leq S_\rho/c_\gd$, and therefore
$r(T)\leq e^{S_\rho/c_\gd}\int_0^T\d t\,\|\rho(t)\|_2$.
Finally, Cauchy--Schwarz in time gives
$\int_0^T\d t\,\|\rho(t)\|_2\leq
\sqrt{T\int_0^T\d t\,\|\rho(t)\|_2^2}
=\sqrt{2TS_\rho}$. Hence
\begin{align}
	\label{e.pf.gronwall}
	\|w(T)\|_2
	\leq
	\sqrt{2T S_\rho}\,
	e^{S_\rho/c_\gd},
	\qquad
	S_\rho
	:=
	\frac12\int_0^T\d t\int \d x\,\rho(t,x)^2 .
\end{align}
Since $f_\fc$ is bounded and integrable, $f_\fc\in L^1(\R^2)\cap
L^2(\R^2)$. Therefore,
\begin{align}
	\label{e.pf.final.bound}
	\sfZ[1,\rho](T,f_\fc)
	&=
	\int \d x\,f_\fc(x)\big(1+w(T,x)\big)
	\nonumber\\
	&\leq
	\|f_\fc\|_1
	+
	\|f_\fc\|_2
	\sqrt{2T S_\rho}\,
	e^{S_\rho/c_\gd}.
\end{align}
For any $\rho$ satisfying the constraint in \eqref{e.pf.3},
we thus have
\begin{align}
	e^H
	\leq
	\|f_\fc\|_1
	+
	\|f_\fc\|_2
	\sqrt{2T S_\rho}\,
	e^{S_\rho/c_\gd}.
\end{align}

As $H\to+\infty$ with $\log T=o(H)$, this forces
$S_\rho\to+\infty$, and hence
\begin{align}
	H
	\leq
	\frac{S_\rho}{c_\gd}
	+
	\frac12\log S_\rho
	+
	\frac12\log T
	+
	O(1).
\end{align}
It follows that
\begin{align}
	\label{e.pf.lower}
	S_\rho
	\geq
	c_\gd H
	-
	\frac{c_\gd}{2}\log H
	-
	\frac{c_\gd}{2}\log T
	-
	O(1).
\end{align}

Since this holds for every admissible $\rho$ in \eqref{e.pf.1},
\begin{align}
	\phi_0(H)
	\geq
	c_\gd H
	-
	\frac{c_\gd}{2}\log H
	-
	\frac{c_\gd}{2}\log T
	-
	O(1).
\end{align}
Combining this lower bound with \eqref{e.pf.upper}, we obtain 

\begin{align}
	\label{e.phi0.upper.refined}
	c_\gd H
	-\frac{c_\gd}{2}\log(HT)
	-O(1)
	&\leq
	\phi_0(H)
	\nonumber\\
	&\leq
	c_\gd H
	+c_\gd\log^+\!\left(\frac{H}{T}\right)
	+O(1),
	\qquad
	H\to+\infty,
	\quad
	\log T=o(H).
\end{align}
For fixed $T$, \eqref{e.phi0.upper.refined} proves the announced
upper-tail asymptotics \eqref{e.phi0.upper}. Thus the coefficient $c_\gd$ of the linear upper tail is not merely
obtained from a stationary soliton ansatz: the sharp
Gagliardo--Nirenberg inequality shows that no arbitrary time-dependent
control can achieve a smaller leading action.

By the scale invariance discussed at the beginning of
Section~\ref{s.sub.rate}, for $f_\fc=\hk_\delta$ the bounds
\eqref{e.phi0.upper.refined} hold with $T$ replaced by $T/\delta$,
i.e.\ with $-\frac{c_\gd}{2}\log(HT/\delta)$ and
$c_\gd\log^+(H\delta/T)$, and with $O(1)$ terms independent of $T$ and
$\delta$; for a general $f_\fc$, $\delta$ is replaced by the square of
its spatial scale.

The estimate \eqref{e.phi0.upper.refined} is obtained in the
renormalized tree theory, after taking $\e\to0$. More generally, we
expect this linear upper-tail regime to persist in joint limits
involving finite $\e$ and large $T$, as long as
\begin{align}
\label{e.upper.tail.domain}
\log T \ll H \ll \frac{T}{\e^2}.
\end{align}
The lower inequality is precisely the condition under which the
logarithmic $T$-dependence in \eqref{e.phi0.upper.refined} remains
subleading, while the upper one ensures, using \eqref{e.lambda.H},
that the width $\lambda^{-1/2}\sim\sqrt{T/H}$ of the stationary trial
soliton remains large compared with the microscopic scale $\e$. Along
the optimal history, discussed below, the scale parameter reaches
larger values, of order $H^2/T$, so that the upper boundary of the
regime may be lower, of order $T^{1/2}/\e$. In the order of limits used
here, $\e\to0$ first at fixed $T$, these conditions reduce simply to
$H\to\infty$.

\paragraph{\it Trial and optimal histories.}
The upper bound in \eqref{e.phi0.upper.refined} is obtained with the
stationary soliton \eqref{e.soliton}, of constant scale parameter
$\lambda\simeq H/T$. Since its narrow core overlaps little with the
data, it must grow slightly more than $H$, $\lambda T=H+\log^+(H/T)+O(1)$
by \eqref{e.lambda.H}, which produces the logarithmic term
$c_\gd\log(H/T)$ of the upper bound; we call it the boundary cost. 
For this stationary soliton $E=0$, by the Pohozaev identities
(Appendix~\ref{a.structure}), so that its second moment $M(t)$ is
constant, in agreement with \eqref{e.sym.virial}. The
optimal history is different. Consider a Townes profile
$\rho(t,x)\simeq\lambda(t)R_\gd(\sqrt{\lambda(t)}\,x)^2$ with a
time-dependent scale parameter; recall that $\lambda$ is an inverse
squared length, the core having width $\lambda^{-1/2}$. Such a profile
costs $c_\gd\lambda(t)$ per unit time, as computed above for the
stationary soliton with the Pohozaev identity; the additional term due
to the time dependence of $\lambda$ does not contribute at leading
order, since dilations are a zero mode of the $L^2$-critical problem
(Appendix~\ref{a.structure}). 
Since $\log\sfZ$ grows at rate $\lambda$ in the core, the growth
$\int\lambda\,\d t$, dominated by the region where $\lambda$ is large,
must equal $H$ at leading order, as in \eqref{e.lambda.H},
and the cost is $c_\gd\int_0^T\lambda\,\d t\simeq c_\gd H$ whatever the
function $\lambda(t)$, which is therefore selected at subleading order:
the optimizer uses this freedom to reduce the boundary cost, keeping
the profile spread over the length scales of the data at both ends,
and narrow only in between.

At large $H$ the optimal history consists of two kinds of regions
(Appendix~\ref{a.structure}). In an inner region around a focusing time
$t_f$, the core is very narrow and the Townes description applies.
There the second moment $M(t)$ of \eqref{e.sym.virial} is dominated by
the core, $M\simeq c_\gd\langle y^2\rangle/\lambda$, where
$\langle y^2\rangle=\int\d y\,|y|^2R_\gd^2/\int\d y\,R_\gd^2\simeq0.594$
is the normalized second moment of the Townes profile; since $M(t)$ is
an exact parabola in $t$ by \eqref{e.sym.virial}, the squared width of
the core obeys
\begin{align}
\label{e.upper.inner}
\frac{1}{\lambda(t)}\simeq\alpha+\beta\,(t-t_f)^2 .
\end{align}
In two outer regions, near $t=0$ and $t=T$, the solution is no longer a
Townes profile and $\lambda$ loses its meaning; its spatial extent, $(M/\!\int\!\rho\,\d x)^{1/2}$, which reduces to
$(\langle y^2\rangle/\lambda)^{1/2}$ in the core,
is then set by the diffusion length
$\sqrt T$ and the width $\sqrt\delta$ of the test function. The outer solutions connect the narrow
core to the initial data and to the test function. The three constants in
\eqref{e.upper.inner} are fixed as follows. The focusing time is given exactly, for $f_\ic=1$ and
$f_\fc=\hk_\delta$, by $t_f=T\sqrt{1+I}/(1+\sqrt{1+I})$ with
$I=T/\delta$, see \eqref{e.struct.tf}; it follows from the Appell and
time-reversal symmetries (Appendix~\ref{a.structure}).
Since $M(t)\simeq c_\gd\langle y^2\rangle/\lambda(t)$ gives
$M''(t)\simeq2c_\gd\langle y^2\rangle\beta$ in the inner region,
comparison with $M''(t)=-4E$ relates the curvature to the conserved
energy, $\beta=-2E/(c_\gd\langle y^2\rangle)$, which is nonnegative since
$E\le0$ for flat initial data (Section~\ref{s.sub.sym}), and of order
$1/T$; it is fixed by matching the inner region to the outer ones, a
problem which we have not solved analytically, so that we determine
$\beta$ numerically. Finally, the growth
$\int\lambda\,\d t\simeq\pi/\sqrt{\alpha\beta}$, which comes from the
inner region and carries the whole leading cost, must equal $H$: hence
$\alpha\simeq\pi^2/(\beta H^2)$ is small, of order $T/H^2$, i.e.\ the
minimal width $\lambda(t_f)^{-1/2}=\sqrt\alpha$ is of order
$\sqrt T/H$. The resulting modulation analysis, supported by the
numerical solution (Appendix~\ref{a.numerics}, Figures~\ref{f.num.upper}
and~\ref{f.num.spacetime}), leads us to conjecture
\begin{align}
\label{e.phi0.upper.conj}
\phi_0(H)=c_\gd H+B+O(1/H),
\qquad
H\to+\infty,
\end{align}
where $B$ depends only on $T/\delta$: the logarithmic terms allowed by
\eqref{e.phi0.upper.refined} would be absent. In the computed range,
up to $H=12$, $\phi_0'(H)$ approaches $c_\gd$ from above, as predicted
(Figure~\ref{f.num.phi0} and Appendix~\ref{a.numerics}), consistently
with this conjecture.

\paragraph{\it Moment form of the upper tail.}
The bounds \eqref{e.phi0.upper.refined} can be restated in terms of the
tree counterpart of the generating function $\chi$ of
Section~\ref{s.sub.rate.typ},
\begin{align}
	\label{e.chi0}
	\chi_0(s)
	:=
	\sup_H\big\{sH-\phi_0(H)\big\}
	=
	\sup_{\rho}\Big\{ s\log\sfZ[1,\rho](T,f_\fc)
	-\frac12\int\d t\d x\,\rho^2\Big\}.
\end{align}
By \eqref{e.pf.final.bound},
$s\log\sfZ[1,\rho](T,f_\fc)-S_\rho\leq(s/c_\gd-1)S_\rho+O(\log S_\rho)$
for large $S_\rho$, so that $\chi_0(s)<\infty$ for $s<c_\gd$, while
the soliton family \eqref{e.pf.2}--\eqref{e.B.lambda} gives
$\chi_0(s)=+\infty$ for $s>c_\gd$. Thus the slope of the linear upper
tail is exactly the boundary of the domain of $\chi_0$; the borderline
value $s=c_\gd$ is not decided by \eqref{e.phi0.upper.refined}. Since
$\chi_0$ is a Legendre transform in $H$, it captures the upper tail,
unlike $\psi_0$; see Appendix~\ref{a.legendre}. The interpretation of
\eqref{e.chi0} in terms of moments is discussed in
Section~\ref{r.sub.bosons}.

\paragraph{\it More general initial data.}
The lower bound \eqref{e.pf.lower} extends to any bounded nonnegative
$f_\ic$. Indeed, by the argument leading to \eqref{e.pf.3} we may
restrict to $\rho\geq0$, for which
$\sfZ[f_\ic,\rho]\leq\|f_\ic\|_\infty\sfZ[1,\rho]$. The upper bound
extends to initial data bounded below by a positive constant in a
neighborhood of a point $x_0$ at which $f_\fc$ is continuous and
positive, by centering the soliton at $x_0$ and truncating its initial
profile; the truncation error is exponentially small in
$\sqrt{\lambda}$ (Appendix~\ref{a.var}). Hence \eqref{e.phi0.upper}
holds for such $f_\ic$ as well.

\subsubsection{Power-law tail and comparison with other dimensions}
\label{r.sub.powerlaw}

For the same flat initial condition and class of final test functions,
the proven rate-function asymptotics \eqref{e.phi0.upper} implies a
corresponding power-law upper tail for $Z_\e$, at logarithmic accuracy.
Indeed, combining \eqref{e.phi}, \eqref{e.phi.phi0}, and
\eqref{e.phi0.upper}, we obtain, in the iterated limit
$\e\to0$ followed by $H\to+\infty$,
\begin{align}
	\lim_{H\to+\infty}
	\frac{1}{H}
	\lim_{\e\to0}
	\beta_\e^2
	\log
	\Pr\!\left[
		Z_{T,\e}(f_\fc|f_\ic)\geq e^H
	\right]
	=
	-\left(1-\frac{\beta_0^2}{2\pi}\right)c_\gd .
	\label{e.power.tail.log}
\end{align}
Equivalently, writing $Z=e^H$, the upper tail has the power-law form
\begin{align}
	\Pr\!\left[
		Z_{T,\e}(f_\fc|f_\ic)\geq Z
	\right]
	=
	Z^{-\mu_\e+o(\beta_\e^{-2})},
	\qquad
	\mu_\e
	:=
	\frac{1-\beta_0^2/2\pi}{\beta_\e^2}\,c_\gd ,
	\label{e.power.tail}
\end{align}
where the last relation is understood at logarithmic accuracy, with
$\e\to0$ taken before $Z\to+\infty$.

Thus power-law upper tails also arise in the marginal dimension $d=2$.
Unlike the $d>2$ result \eqref{e.intro.meerson.power}, which concerns
the large-time stationary distribution, the present result holds at
fixed macroscopic time $T$, after taking the weak-noise limit
$\e\to0$. To our knowledge, this provides the first derivation of such
a power-law upper tail for the subcritical two-dimensional SHE.
For the corresponding rigorous power-law results for directed polymers
in $d\geq3$, see \cite[Theorem~2.1]{junk2024tail} and
\cite[Theorem~B]{lacoin2025localization}.

It is instructive to compare this mechanism with the $d>2$ weak-noise
problem of \cite{meerson2018nonequilibrium}, whose stationary
large-deviation regime was recalled in the Introduction. Their slow
tail is controlled, for most of the optimal history, by a stationary
localized $\rho$-pulse together with a height profile
$h_{\rm M}(x_{\rm M},t_{\rm M})=\mathcal H(x_{\rm M})-c\,t_{\rm M}$
\cite[Eq.~(47)]{meerson2018nonequilibrium}. Here $c$ is the vertical
propagation rate of the height profile, not a velocity in the spatial
direction. In our normalization, their dimensionless variables are
$x_{\rm M}=x/\e$, $t_{\rm M}=t/(2\e^2)$ and, after the sign flip
needed to match their convention $\lambda_{\rm KPZ}<0$,
$h_{\rm M}=-2h$. On the other hand, writing $h=\log Q$, our Townes
solution \eqref{e.soliton.gd.Q} gives
$h(t,x)=\lambda t+\frac12\log\lambda+
\log R_\gd(\sqrt{\lambda}x)$. Thus their parameter $c$ and our
soliton parameter $\lambda$ are related by
\begin{align}
	\label{e.c.lambda.dictionary}
	c
	=
	4\e^2\lambda
	=
	\frac{4\e^2}{T}
	\left[
	H+\log^+\!\left(\frac{H}{T}\right)+O(1)
	\right]
	\sim
	\frac{4\e^2}{T}H,
\end{align}
where in the second equality we used \eqref{e.lambda.H}. In the $d>2$ problem the soliton family has two asymptotic regimes:
for $c\ll1$ the soliton is broad compared with the noise correlation
length $\e$, whereas for $c\gg1$ it is narrow
\cite[Secs.~4.2--4.3]{meerson2018nonequilibrium}. The action
minimization selects instead an intermediate value $c=O(1)$
\cite[Sec.~4.4]{meerson2018nonequilibrium} (for example,
$c\simeq2.68$ for the Gaussian correlator in $d=3$). Consequently
$\lambda=O(\e^{-2})$, and the selected optimal-noise pulse has a
physical width of the order of the regularization scale $\e$
\cite[Sec.~4.4]{meerson2018nonequilibrium}. Thus their selected soliton is a microscopic, cutoff-scale object.
Once this optimal $c$ is selected, large $|H|$ is produced by
maintaining essentially the same soliton for a duration
$\tau\simeq |H|/c$
\cite[Eqs.~(57) and (78)]{meerson2018nonequilibrium}.

By contrast, after taking $\e\to0$ in the present $d=2$ problem, no
microscopic length remains in the renormalized tree theory: the width of
the Townes core is set by $H$ and $T$ alone. For the stationary trial
soliton, \eqref{e.lambda.H} gives
\begin{align}
\lambda^{-1/2}\sim\sqrt{\frac{T}{H}},
\end{align}
and along the optimal history the core is even narrower at its focus,
of width of order $\sqrt T/H$ (Section~\ref{r.sub.soliton}). Either way,
the width shrinks
with $H$ but does not depend on $\e$; at finite $\e$ it reaches the
microscopic scale only at large $H$, which sets the upper boundary of the
regime \eqref{e.upper.tail.domain}. Large $H$ is thus produced, at fixed
observation time, by increasing the amplitude of the Townes core and
shrinking its width, rather than by maintaining an essentially fixed
microscopic soliton for a longer time. In short, the $d>2$ theory
selects the optimal soliton at the microscopic correlation scale,
whereas in the renormalized $d=2$ theory the width is fixed by the large
deviation itself, and the leading action is determined universally by
the Townes constant $c_\gd$.

The phenomenon that solitons control the upper tail asymptotics, in the weak noise large deviations of the SHE, has been firmly established in 1d.
This was shown in \cite{kolokolov2009explicit,meerson2016large} using the weak noise or optimal fluctuation theory to obtain the $3/2$ power law.
Later the precise rate function was obtained in \cite{krajenbrink2021inverse} by the integrability of 1d NLS.
See also \cite{gaudreaulamarre2023kpz,tsai2023integrability} for mathematically rigorous treatments.

\subsubsection{Moments and two-dimensional boson droplets}
\label{r.sub.bosons}

The power-law tail of Section~\ref{r.sub.powerlaw} has an equivalent
formulation in terms of moments, which connects it with the delta Bose
gas of Section~\ref{s.sub.diagram}. By \eqref{e.phi.phi0} and
\eqref{e.chi0}, moments of order $n=s/\beta_\e^2$ behave, at
logarithmic accuracy, as
\begin{align}
	\label{e.moments.ld}
	\log\Bk{Z_{T,\e}(f_\fc|f_\ic)^{s/\beta_\e^2}}
	=
	\frac{1}{\beta_\e^2}\Big(1-\frac{\beta_0^2}{2\pi}\Big)
	\chi_0\Big(\frac{s}{1-\beta_0^2/2\pi}\Big)
	+o(\beta_\e^{-2}),
\end{align}
which is finite for $s<s_c:=(1-\beta_0^2/2\pi)c_\gd$, while for
$s>s_c$ the left-hand side grows faster than $\beta_\e^{-2}$
as
$\e\to0$. As for
\eqref{e.intro.meerson.power}, this concerns moments of order
$n=O(\log\e^{-1})$; moments of fixed order are not constrained.

On the replica side, by \eqref{e.deltabose}, the $n$-th moment is the
imaginary-time propagator of $n$ bosons with attractive pair
interaction. In fact, the tree (NLS) theory of
Section~\ref{s.sub.nls} is precisely the classical, or mean-field,
limit of this many-body problem: \eqref{e.action} is the imaginary-time
coherent-state action of the bosonic field theory, with $\sfZ$ and
$\tilsfZ$ playing the roles of the field and of its conjugate.
After resummation of the bubble chains, each pair interacts with the
effective coupling $g_{\rm R}=\beta_\e^2/(1-\beta_0^2/2\pi)$ of
\eqref{e.geo}, and the threshold $s=s_c$ reads $ng_{\rm R}=c_\gd$. This is
the condition under which the mean-field (Hartree) energy of $n$
bosons with pair coupling $g_{\rm R}$ (see, e.g., \cite{rougerie2020scaling}
for a mathematical review and \cite{dalfovo1999theory} for a physics
review),
\begin{align}
	\label{e.hartree}
	\mathcal{E}_n[\varphi]
	=
	n\Big[\frac12\int\d x\,|\nabla\varphi|^2
	-\frac{(n-1)g_{\rm R}}{2}\int\d x\,|\varphi|^4\Big],
	\qquad
	\int\d x\,|\varphi|^2=1,
\end{align}
ceases to be bounded below: by the sharp Gagliardo--Nirenberg
inequality \eqref{e.gn.townes}, $\mathcal{E}_n\geq0$ if
$(n-1)g_{\rm R}\leq c_\gd$, whereas otherwise $\mathcal{E}_n$ is unbounded
below, by concentration of the Townes profile. 
The same Gagliardo--Nirenberg threshold, given by the Townes mass,
underlies the known collapse of two-dimensional Bose--Einstein
condensates with attractive interactions: the Gross--Pitaevskii
ground state exists only below it, and concentrates on the Townes
profile at the threshold \cite{guo2014mass}, a description derived from
the many-body problem in \cite{lewin2016mean}.

The Hartree energy \eqref{e.hartree}, at fixed coupling, only locates
the threshold. The large-$n$ bound states themselves were studied by
Rajeev \cite{rajeev1999bound,rajeev1999condensation}, through a
mean-field variational principle for the renormalized (``principal'')
operator, and by Hammer and Son \cite{hammer2004universal}, through a
mean-field calculation with the running coupling evaluated at the
droplet size.
In both approaches the large-$n$ ground state is described by a
mean-field variational problem, whose optimizer, as we point out here,
is precisely the Townes profile, by \eqref{e.gn.townes}. Hammer and
Son find that the ratio of successive binding energies tends to
$|E_{n+1}|/|E_n|\to8.567$; this number is $e^{4\pi/c_\gd}$, i.e.\
$|E_n|\simeq t_\times^{-1}e^{(4\pi/c_\gd)n}$ up to subexponential
factors, where $t_\times^{-1}\asymp|E_2|$ is the two-body binding energy
and $t_\times$ the crossover time \eqref{e.intro.tx}, see
Section~\ref{s.sub.diagram}. 
Rajeev's variational principle gives the same law once his variational
constant is correctly evaluated. In Appendix~\ref{a.bosons} we show
this, and that the growth law reproduces exactly the threshold $s_c$,
both in the subcritical regime and in the weak-disorder SHF regime of
Section~\ref{s.shf.ld}. This provides an independent, replica-side
derivation of the slope $c_\gd$, which in the present work is
established by the variational bounds \eqref{e.phi0.upper.refined}.
The growth law of $|E_n|$ has recently been proved rigorously
\cite{frank2026large}; see also \cite{li2026near}.

The agreement has a simple RG interpretation, in terms of the
running coupling $g_{\rm R}(t)$ of Remark~\ref{r.shf.rg} and
Appendix~\ref{a.rg}, which satisfies
$g_{\rm R}(T)\simeq4\pi/\log(t_\times/T)$: the time scale $|E_n|^{-1}$
of the $n$-body bound state equals the observation time $T$ exactly
when $n\,g_{\rm R}(T)=c_\gd$, i.e.\ at $s=s_c$, so that moments of
order $n$ become large precisely when the $n$-replica droplet fits
within the observation window.

\subsubsection{Lower tail and collapsing solution}
\label{r.sub.lower}

We finally consider the lower tail $H\to-\infty$, again for the flat
initial condition $f_\ic=1$. In contrast with the upper tail, the lower
tail is sensitive to the spatial decay of the final test function. We
restrict here to compactly supported $f_\fc$; the case of test functions
with unbounded support may lead to a different asymptotic regime.

It is useful to rewrite the NLS equations in hydrodynamic variables.
Set
\begin{align}
	\label{e.lower.hq}
	h=\log Q,
	\qquad
	q=-PQ .
\end{align}
For the lower tail $q\geq0$, and \eqref{e.nls} becomes
\begin{subequations}
\label{e.lower.hydro}
\begin{align}
	\partial_t h
	&=
	\frac12\nabla^2 h
	+\frac12|\nabla h|^2-q,
\\
	\partial_t q
	&=
	\nabla\cdot(q\nabla h)
	-\frac12\nabla^2q .
\end{align}
\end{subequations}
Writing $V=-\nabla h$ and neglecting the diffusive terms gives the
inviscid system
\begin{subequations}
\label{e.lower.inviscid}
\begin{align}
	\partial_tq+\nabla\cdot(qV)&=0,
\\
	\partial_tV+(V\cdot\nabla)V&=\nabla q .
\end{align}
\end{subequations}
This is the inviscid optimal-fluctuation problem that appears in the
directed-polymer and KPZ literature
\cite{kolokolov2007optimal,kolokolov2008universal,
kolokolov2009explicit,meerson2018nonequilibrium}.

In $d=2$ it admits a radially symmetric collapsing solution. Writing
$\tau=T-t$, its bulk form is
\begin{align}
	\label{e.lower.collapse}
	q(t,r)
	\simeq
	\frac{1}{8\tau}
	\left(
		b^2-\frac{r^2}{\tau}
	\right)
	\mathbf 1_{\{r<b\sqrt{\tau}\}},
	\qquad
	V(t,r)\simeq-\frac{r}{2\tau}\,\hat r ,
\end{align}
where $b\gg1$ parametrizes the depth of the fluctuation. The collapse
is marginal in two dimensions: both the height and the action acquire
a logarithmic contribution.

More precisely, the exact trial
construction given in Appendix~\ref{a.lower.tail} produces an
admissible control $\rho_b$, for flat initial data, such that
$H_b:=\log\sfZ[1,\rho_b](T,f_\fc)$, the value of $H$ it produces,
and its cost satisfy
\begin{align}
	\label{e.lower.scaling}
	H_b
	&=
	-\frac{b^2}{8}L_b+O(b^2),
	&
	\frac12\int_0^T\d t\int\d x\,\rho_b^2
	&=
	\frac{\pi b^6}{384}L_b
	+o(b^6L_b),
\end{align}
with
\begin{align}
	\label{e.lower.Lb}
	L_b
	=
	\log b^2+O(1)
	=
	\log|H_b|-\log\log|H_b|+O(1).
\end{align}
Since $\rho_b$ is admissible in the variational formula
\eqref{e.phi0.var} for $H=H_b$, $\phi_0(H_b)$ is bounded by its cost.
Inverting the first relation in \eqref{e.lower.scaling},
$b^2=(8|H_b|/L_b)[1+O(1/L_b)]$, and inserting it in the second gives
$\phi_0(H_b)\leq(\frac{4\pi}{3}+o(1))|H_b|^3/L_b^2$. Since
$b\mapsto H_b$ is continuous with $H_b\to-\infty$
(Appendix~\ref{a.lower.tail}), every sufficiently negative $H$ is of
the form $H_b$, and \eqref{e.lower.Lb} gives $L_b\sim\log|H|$. Hence
\begin{align}
	\label{e.phi0.lower.upperbound}
	\limsup_{H\to-\infty}
	\frac{(\log|H|)^2}{|H|^3}\,
	\phi_0(H)
	\leq
	\frac{4\pi}{3}.
\end{align}
The proof of \eqref{e.lower.scaling}--\eqref{e.phi0.lower.upperbound},
including the initial and terminal matching layers and the
regularization of the collapsing profile, is given in
Appendix~\ref{a.lower.tail}.

We expect the bound \eqref{e.phi0.lower.upperbound} to be saturated,
and hence we conjecture
\begin{align}
	\label{e.phi0.lower.conj}
	\phi_0(H)
	\sim
	\frac{4\pi}{3}
	\frac{|H|^3}{(\log|H|)^2},
	\qquad
	H\to-\infty .
\end{align}
A matching variational lower bound remains an open problem.

This logarithmic correction is specific to the marginal dimension
$d=2$. For $d<2$, the corresponding inviscid optimal-fluctuation
problem was analyzed by Kolokolov and Korshunov
\cite{kolokolov2007optimal,kolokolov2008universal,
kolokolov2009explicit}; in particular,
\cite{kolokolov2008universal} already identified $d=2$ as the
dimension where the algebraic divergences are replaced by logarithmic
ones. For $d>2$, the weak-noise problem with a finite microscopic
correlation length has instead a cubic fast tail, whose collapsing
solution is cut off at the microscopic scale
\cite{meerson2018nonequilibrium}. The conjecture
\eqref{e.phi0.lower.conj} is the marginal $d=2$ counterpart: the cubic
dependence survives, but is reduced by the factor $(\log|H|)^{-2}$.

Numerically (Appendix~\ref{a.numerics}, Figures~\ref{f.num.phi0}
and~\ref{f.num.lower}), the optimal control in the lower tail is
negative and grows towards $t=T$, depleting $\sfZ$ on the support of
$f_\fc$, and $\phi_0$ grows faster than quadratically, with a local
exponent $\d\log\phi_0/\d\log|H|$ increasing from $2.1$ at $H=-1$ to
$2.5$ at $H\simeq-7$; testing the logarithmic denominator in
\eqref{e.phi0.lower.conj} would require much larger values of $|H|$.
The identities of Section~\ref{s.sub.sym} hold in the lower tail as
well: the second moment $M(t)$ of the (negative) optimal control is an
exact parabola in $t$, and $E=\partial_T\phi_0$ relates its curvature
to the dependence of $\phi_0$ on $T/\delta$. They may help to establish
the matching lower bound.

\subsection{Relation to the subcritical 2d KPZ height}
\label{s.sub.kpz}

Let
\begin{align}
	\label{e.kpz.field}
	Z_{\e,f_\ic}(t,x)
	&:=
	\int \d y\,
	Z_\e(t,x|0,y)f_\ic(y),
	&
	h_{\e,f_\ic}(t,x)
	&:=
	\log Z_{\e,f_\ic}(t,x).
\end{align}
Thus $h_{\e,f_\ic}$ is the Cole--Hopf solution of the regularized
two-dimensional KPZ equation. In terms of this field, the random
variable $H_\e$ introduced in Section~\ref{s.sub.rate.typ} reads
\begin{align}
	\label{e.kpz.He}
	H_\e
	=
	\log\int \d x\,
	f_\fc(x)e^{h_{\e,f_\ic}(T,x)} .
\end{align}
It can therefore be viewed as a spatially coarse-grained KPZ free
energy. It should, however, be distinguished from a linearly smeared
KPZ height $\int \d x\,g(x)h_{\e,f_\ic}(T,x)$, since the logarithm
and the spatial integration do not commute.

We first recall the rigorous results on the height itself, for
the flat initial condition $f_\ic=1$. At a fixed space-time point,
the subcritical Cole--Hopf height has order-one fluctuations as
$\e\to0$. More precisely,
\cite[Theorem~2.15 and Remark~2.16]{caravenna2017universality}
gives
\begin{align}
	\label{e.kpz.pointwise}
	h_{\e,1}(T,x)
	\Longrightarrow
	\sigma_{\beta_0}G-\frac12\sigma_{\beta_0}^2,
	\qquad
	\sigma_{\beta_0}^2
	=
	\log\frac{1}{1-\beta_0^2/2\pi},
\end{align}
where $G$ is a standard Gaussian random variable.

On the other hand, after centering and testing the height on a fixed
macroscopic spatial scale, the fluctuations are of order $\beta_\e$.
More precisely, \cite[Theorem~1.1]{caravenna2020two} proves
Edwards--Wilkinson fluctuations throughout the subcritical regime:
$\beta_\e^{-1}(h_{\e,1}-\BK{h_{\e,1}})$ converges, as a random
distribution, to the solution of the additive stochastic heat equation
with effective noise strength
\begin{align}
	\label{e.kpz.effective.noise}
	c_{\beta_0}
	=
	\frac{1}{\sqrt{1-\beta_0^2/2\pi}}.
\end{align}
See also \cite{gu2020gaussian,nakajima2023fluctuations}, the latter
including general initial conditions. The two results are
consistent: the pointwise variance collects contributions of order
$\beta_\e^2$ from each of the $O(\log\e^{-1})$ logarithmic scales
between $\e$ and the macroscopic scale, while testing on a fixed
macroscopic scale retains only $O(1)$ of them, with the renormalized
weight $\beta_\e^2/(1-\beta_0^2/2\pi)$; see
\cite[Remark~2.9]{caravenna2017universality} and
Appendix~\ref{a.rg}.

Although $H_\e$ in \eqref{e.kpz.He} is not a linearly smeared height,
its variance coincides with that of the smeared height at leading
order in $\beta_\e$. Indeed, for $f_\ic=1$ and a normalized final test
function, $\int\d x\,f_\fc(x)=1$, \eqref{e.typ.var} reads
$\Bk{H_\e^2}_\c=\beta_\e^2c_{\beta_0}^2\int_0^T\d t\int\d x\,
p_0(t,x)^2+o(\beta_\e^2)$, with $p_0(t)=e^{\frac{T-t}{2}\nabla^2}f_\fc$,
which is exactly the variance of
$\int\d x\,f_\fc(x)\,h_{\e,1}(T,x)$ given by the Edwards--Wilkinson
limit of \cite{caravenna2020two}. Thus the quadratic expansion of the
tree rate function is consistent with the rigorous Edwards--Wilkinson
fluctuation theory.

For the heat-kernel test function of \eqref{e.typ.A2.heat}, this gives
\begin{align}
	\label{e.kpz.heat.var}
	\Bk{H_\e^2}_{\c}
	=
	\frac{\beta_\e^2}
	{4\pi(1-\beta_0^2/2\pi)}
	\log\left(1+\frac{T}{\delta}\right)
	+
	o(\beta_\e^2),
\end{align}
which vanishes as $\e\to0$ at every fixed $\delta>0$. One cannot recover the order-one pointwise fluctuations
\eqref{e.kpz.pointwise} by sending $\delta\to0$ in
\eqref{e.kpz.heat.var}: as $\delta$ shrinks with $\e$, the
fluctuations of $Z_{T,\e}(\hk_\delta|1)$ become of order one, so that
$H_\e$ is no longer close to $Z_{T,\e}-1$ and the quadratic expansion
\eqref{e.typ.phi} ceases to apply. This can be checked
explicitly. At leading order, the right-hand side of
\eqref{e.kpz.heat.var} is also the variance of $Z_{T,\e}(\hk_\delta|1)$;
evaluated at $\delta=\e^2$, it gives $x/(1-x)$, with
$x=\beta_0^2/2\pi$, which is the exact pointwise variance of $Z$
\cite[Theorems~2.8 and~2.15]{caravenna2017universality}. The pointwise
height, however, has variance
$\sigma_{\beta_0}^2=-\log(1-x)=\log(1+x/(1-x))$: by
\eqref{e.kpz.pointwise}, $Z=e^h$ is log-normal, so that the variance of
$\log Z$ is the logarithm of $1$ plus that of $Z$, and the two
coincide only for small $x$.

Beyond the variance, $H_\e$ and a linearly smeared height differ, and
the first difference appears in the third cumulant. For $f_\ic=1$ and
$f_\fc=\hk_\delta$, the third cumulant of $H_\e$ is given by
\eqref{e.typ.k3}. For the linearly smeared height
$X_\e:=\int\d x\,\hk_\delta(x)\,h_{\e,1}(T,x)$, with $h_{\e,1}$ as in
\eqref{e.kpz.field}, the same computation gives, to leading order as
$\beta_0\to0$ (Appendix~\ref{a.var}),
\begin{align}
	\label{e.typ.k3.height}
	\Bk{X_\e^3}_\c
	\simeq
	\frac{3\beta_\e^4}{8\pi^2}
	\Big[
	L_\delta\log\frac43
	-\frac32\,\mathrm{Li}_2\big(\tfrac14\big)
	+2\,\mathrm{Li}_2\Big(\frac{\delta}{4(T+\delta)}\Big)
	-\frac12\,\mathrm{Li}_2\Big(\frac{\delta^2}{4(T+\delta)^2}\Big)
	\Big],
\end{align}
with $L_\delta=\log(1+T/\delta)$. The coefficient of $L_\delta$ is the
same as in \eqref{e.typ.k3}, and the difference between the two
brackets tends to $\frac12\mathrm{Li}_2(\frac14)$ as
$T/\delta\to\infty$; in both cases the skewness is positive, i.e.\
directed towards the heavier upper tail. Since the variances
coincide at leading order, the large-deviation rate functions of
$H_\e$ and $X_\e$, which both reduce to the same quadratic form near
their common minimum, are thus expected to differ already at cubic
order, by terms which are subleading for $T/\delta\gg1$. At finite
$\beta_0$ we expect the prefactor $\beta_\e^4$ in
\eqref{e.typ.k3.height} to be replaced by $g_{\rm R}^2$, as in
\eqref{e.typ.k3}, since the KPZ nonlinearity is protected by Galilean
invariance while the noise strength is renormalized as
$\beta_\e^2\to g_{\rm R}$, consistently with
\eqref{e.kpz.effective.noise}; see Appendix~\ref{a.rg}.

At fixed $\delta$, the large-deviation results of
Section~\ref{s.sub.rate} also describe fluctuations of $H_\e$ far
beyond the typical Gaussian fluctuations of order $\beta_\e$ given by
\eqref{e.kpz.heat.var}. By \eqref{e.phi.phi0}, order-one deviations of
this coarse-grained KPZ free energy, whose probabilities are
exponentially small in $\beta_\e^{-2}$, are governed by the rate
function $\phi=(1-\beta_0^2/2\pi)\phi_0$. Consequently, the results of
Section~\ref{s.sub.rate} have a direct KPZ interpretation: the
Townes-soliton upper tail describes the positive large deviations of
this coarse-grained free energy, while, for compactly supported
$f_\fc$, the results of Section~\ref{r.sub.lower} give the
corresponding lower-tail bound and conjectured asymptotics. These
statements concern a fixed macroscopic final test function and should
not be interpreted as a large deviation principle for the pointwise
KPZ height.

For the linearly smeared height $X_\e$, the third cumulant
\eqref{e.typ.k3.height} shows that its large deviation rate function differs from that
of $H_\e$ at fixed $T/\delta$. Their leading behaviors should
nevertheless be identical, in two regimes: near their common minimum
for $T/\delta\gg1$, where the third cumulants share the same leading
logarithmic term, and in the tails $|H|\to\infty$. Indeed, for a
normalized $f_\fc$, Jensen's inequality gives $X_\e\leq H_\e$, while
the optimal histories make the height nearly constant on the support
of $f_\fc$. Along the numerically computed optimal histories of the upper tail (Appendix~\ref{a.numerics}), $X_\e$ indeed stays close to $H_\e$: $H-X\simeq0.2$, $0.5$, $0.8$ at $H=2$, $4$, $7.5$, a slowly growing difference, consistent with $X_\e\simeq H_\e$ at leading order; similarly, on the support of $f_\fc$ the collapsing history of Appendix~\ref{a.lower.tail} varies only by $O(b^2)$, compared with $b^2L_b$. A more precise analysis of
the large deviations of $X_\e$ is left for future work.

\section{Weak-disorder regime of the SHF}
\label{s.shf}
The SHF can be understood as the $\e\to 0$ limit of $Z_\e$ around the critical value $\beta_0^2=2\pi$, namely
\begin{align}
	\label{e.beta.critical}
	\beta_\e^2 = \frac{2\pi}{\log\e^{-1}} + \frac{\pi\theta + c_\model }{(\log\e^{-1})^2}\ ,
	\qquad
	\theta\in\R\ ,
\end{align}
where $\theta$ is the coupling constant, and $c_\model$ is a model dependent, cosmetic constant.
More explicitly, writing $\gamma=0.577 \ldots$ for the Euler–Mascheroni constant and recalling $\Molli$ from \eqref{e.xi.e}, we have $c_\model = 2\pi (-\log 2 + \gamma + \int \d x \d x'\, \Molli(x) \log|x-x'| \Molli(x'))$.
Under this tuning, $Z_\e = Z^{\theta}_{\e}$, which now depends on $\theta$, converges to a limit 
\begin{align}
	Z^{\theta}_{\e} \longrightarrow \calZ^{\theta}\ ,
	\qquad
	\text{as }\e\to 0\ .
\end{align}
More precisely, the limit $\calZ^{\theta}=\calZ^{\theta}_{t,s}(\d x, \d y)$ is a process in $t\geq s$ that is measure valued in $x,y$, and accordingly the convergence holds in the weak sense as
\begin{align}
	\int \d x \d y\, f(x) Z^{\theta}_{\e}(t,x|s,y) g(y) 
	\longrightarrow 
	\int f(x) \calZ^{\theta}_{t,s}(\d x, \d y) g(y)\ .
\end{align}
For discrete directed polymers in $2+1$d, the analogous convergence was established in \cite{caravenna2023critical} without an explicit characterization of the limit.
More recently, it was shown in \cite{tsai2024stochastic} that $\calZ^{\theta}$ itself can be uniquely characterized by a set of axioms, and the above convergence was obtained there based on the axiomatic characterization.

\subsection{Diagrammatics of the SHF}
\label{s.shf.diagram}
Let us recall the diagrammatics of the SHF $\calZ^{\theta}$, starting with the second cumulant.
The second cumulant of $\calZ^{\theta}$ was first obtained in \cite{bertini1998two} based on \cite{albeverio1988solvable}, which uses functional analysis techniques.
Here, we present a derivation through the Laplace transform.
Write $\calZ^{\theta}_T(f_\fc|f_\ic):=\int \d x \d y\, f_\fc(x) \calZ^{\theta}_{T,0}(\d x, \d y) f_\ic(y)$ and 
\begin{align}
	\Bk{ \calZ^{\theta}_T(f_\fc|f_\ic)^n }_\c
	=
	\lim_{\e\to 0} \Bk{ Z^{\theta}_{T,\e}(f_\fc|f_\ic)^n }_\c\ ,
\end{align}
where the rhs is defined the same way as in Section~\ref{s.sub.diagram} but under the critical tuning \eqref{e.beta.critical}.
Recall from Section~\ref{s.sub.diagram} that the second cumulant of $Z^{\theta}_{T,\e}(f_\fc|f_\ic)$ is obtained by summing bubbles.
In the critical regime, each bubble still shrinks to a point as $\e\to 0$, but the number of bubbles that contribute grows as $\e\to 0$, which can be seen by noting that the geometric series in \eqref{e.geo} diverges for $\beta_0^2 = 2 \pi$.
As a result, the sum of the bubbles yields a renormalized propagator, as depicted in Figure~\ref{f.shf.n=2} and shown below.

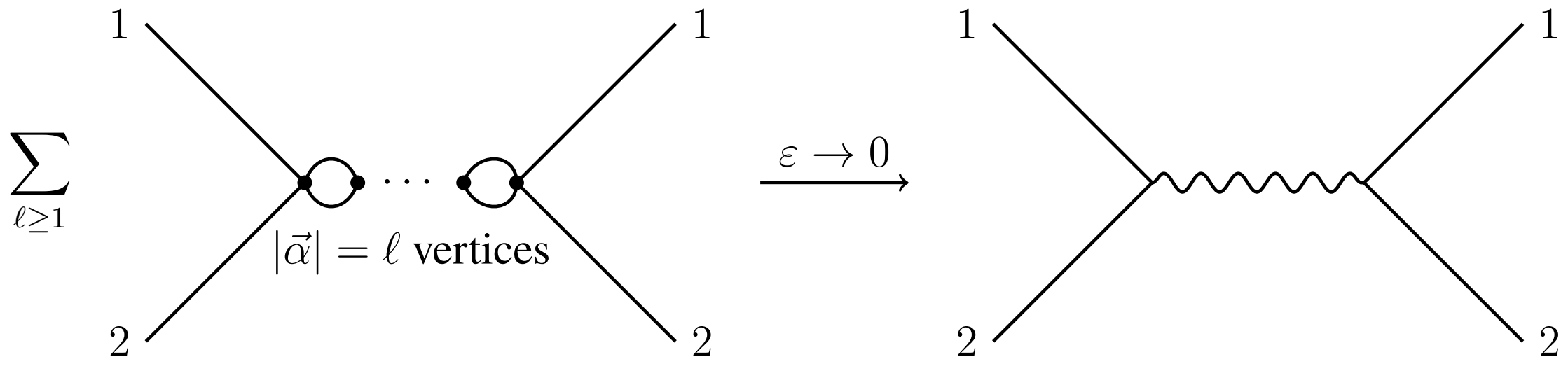
\begin{figure}[th]
\fbox{\begin{minipage}{\linewidth}
\centering
\begin{tikzpicture}[baseline=(current bounding box.center)]
	\node at (-1,1.5) {$\displaystyle \sum_{\ell \geq 1}$};
	\coordinate (l1) at (0,3);
	\coordinate (l2) at (0,0);
	\coordinate (v1) at (1.5,1.5);
	\coordinate (v2) at (2,1.5);
	\coordinate (v3) at (3,1.5);
	\coordinate (v4) at (3.5,1.5);	
	\coordinate (r1) at (5,3);
	\coordinate (r2) at (5,0);
	\draw[diagram line] (l1) -- (v1);
	\draw[diagram line] (l2) -- (v1);	
	\draw[diagram line] (v1) .. controls (1.6,1.8) and (1.9,1.8) .. (v2);
	\draw[diagram line] (v1) .. controls (1.6,1.2) and (1.9,1.2) .. (v2);	
	\node at (2.5,1.5) {$\cdots$};
	\node[below] at (2.5,1.2) {$|\vecalpha|=\ell$ vertices};
	\draw[diagram line] (v3) .. controls (3.1,1.8) and (3.5,1.8) .. (v4);
	\draw[diagram line] (v3) .. controls (3.1,1.2) and (3.5,1.2) .. (v4);
	\draw[diagram line] (v4) -- (r1);
	\draw[diagram line] (v4) -- (r2);
	\draw[->, thick] (5.8,1.5) -- (7.2,1.5)
    	node[midway, above] {$\e \to 0$};
	\coordinate (ll1) at (8,3);
	\coordinate (ll2) at (8,0);
	\coordinate (vv1) at (9.5,1.5);
	\coordinate (vv2) at (11.5,1.5);	
	\coordinate (rr1) at (13,3);
	\coordinate (rr2) at (13,0);
	\draw[diagram line] (ll1) -- (vv1);
	\draw[diagram line] (ll2) -- (vv1);
	\draw[diagram line, decorate, decoration={snake}]  (vv1) -- (vv2);
	\draw[diagram line] (vv2) -- (rr1);
	\draw[diagram line] (vv2) -- (rr2);	
	\foreach \v in {v1,v2,v3,v4} {
		\node[diagram vertex] at (\v) {};
	}
	\node[left] at (l1) {$1$};
	\node[left] at (l2) {$2$};
	\node[right] at (r1) {$1$};
	\node[right] at (r2) {$2$};	
	\node[left] at (ll1) {$1$};
	\node[left] at (ll2) {$2$};
	\node[right] at (rr1) {$1$};
	\node[right] at (rr2) {$2$};
\end{tikzpicture}
\caption{In the critical regime, as $\e\to 0$, the sum of bubbles gives a renormalized propagator.}
\label{f.shf.n=2}
\end{minipage}}
\end{figure}

Let us evaluate the renormalized propagator.
To this end, instead of working with the regularization scheme by mollification, we change the scheme to adding $\e^2$ to the time variable in each loop.
This has the same effect as an ultraviolet cutoff at spatial scale $\e$.
It changes the model dependence constant $c_\model$ but not the form of the renormalized propagator.
Under this new scheme, perform the change of coordinates $y_\c:=(x_1+x_2)/2$ and $y_\r := x_1-x_2$ and note that the delta potential acts only on $y_\r$ so that the $y_\c$ coordinate propagates freely by $e^{(t/4)\nabla^2_\c}$.
Hence,
\begin{align}
	\text{renormalized propagator}
	=
	e^{(t/4)\nabla_\c^2}  \, 4\pi\, \jfn^{\theta}(t)\ ,
	\qquad
	\jfn^{\theta}(t) =
	\lim_{\e\to 0} \, \jfn^{\theta}_{\e}(t)\ ,
\end{align}
where $4\pi$ is a cosmetic constant,
\begin{align}
\label{e.jfn.e}
\begin{split}
	\jfn^{\theta}_{\e}(t)
	&:=	
	\frac{1}{4\pi}
	\sum_{\ell \geq 1} \beta_\e^{2\ell}\, 
	\int_{s_1+\cdots+s_{\ell-1}=t} \d \vecs\, 
	\Bk{ \delta_0 \Vb e^{(s_{\ell-1}+\e^2) \nabla_\r^2 } \, \delta_0\, \cdots \,\delta_0 \, e^{(s_1+\e^2) \nabla_\r^2 } \Vb \delta_0 }
\\
	&=	
	\frac{1}{4\pi}
	\sum_{\ell \geq 1} \beta_\e^{2\ell}\, 
	\int_{s_1+\cdots+s_{\ell-1}=t} \d \vecs\, \prod_{i=1}^{\ell-1} \frac{1}{4\pi(s_i+\e^2)}\ ,
\end{split}
\end{align}
and the $\ell=1$ integral, which corresponds to having exactly one vertex, is interpreted as $\delta_0(t)$.
\footnote{Thus the renormalized propagator is a space-time kernel: the center
of mass of the bound pair diffuses freely, while the relative coordinate
contributes the time-dependent weight $4\pi\jfn^\theta(t)$. The
constraint $s_1+\cdots+s_{\ell-1}=t$ fixes the total duration of the
bubble chain to $t$; accordingly,
$J_\theta(t)=\int_0^t\d s\,\jfn^\theta(s)$ is the weight of chains of
total duration at most $t$, which defines the running coupling of
Appendix~\ref{a.rg}.}

Take the Laplace transform on both sides and sum the resulting geometric series on the rhs to get 
\begin{align}
	\hat \jfn^{\theta}_{\e}(z) := \int_0^\infty \d t\, e^{-z t}\, \jfn^{\theta}_{\e}(t)
	=
	\frac{\beta_\e^2/4\pi}{1-\beta_\e^2 \int_0^\infty \frac{ \d s\, e^{-z s} }{4\pi(s+\e^2)}}\ .
\end{align}
From here, integration by parts in $s$ and straightforward calculations give
$
	\hat \jfn^{\theta}(z)
	=
	\lim_{\e\to 0}  \hat \jfn^{\theta}_{\e}(z)
	=
	1/(\log z - \theta - c_\model/\pi + \gamma )
$,
where $\gamma$ denotes the Euler–Mascheroni constant.
In this scheme, the value of $c_\model$ which corresponds to the
parametrization of $\theta$ used throughout is $c_\model=\pi\gamma$:\footnote{With the respective values of $c_\model$, the
regularization by mollification and the regularization by a time shift
$\e^2$ used above lead to the same limit $\calZ^\theta$.}
the last two terms in the denominator then cancel, which yields
\begin{align}
	\label{e.jfn.laplace}
	\hat \jfn^{\theta}(z) = \frac{1}{\log z-\theta}\ .
\end{align}

For the regularization scheme by mollification, one needs to choose $c_\model$ as written after \eqref{e.beta.critical} to get \eqref{e.jfn.laplace}. Finally, we identify the inverse Laplace transform of
\eqref{e.jfn.laplace} as
\begin{align}
	\label{e.jfn}
	\jfn^{\theta}(t) = \int_0^\infty \d u\, \frac{ t^{u-1}e^{\theta u}}{\Gamma(u)}\ .
\end{align}

Indeed, for $z>e^\theta$, by Fubini's theorem and the Gamma integral,
\begin{align}
	\int_0^\infty \d t\,e^{-zt}
	\int_0^\infty \d u\,\frac{t^{u-1}e^{\theta u}}{\Gamma(u)}
	&=
	\int_0^\infty \d u\,e^{\theta u}z^{-u}
	=
	\frac{1}{\log z-\theta}\ ,
\end{align}
which agrees with \eqref{e.jfn.laplace}. By uniqueness of the Laplace transform, this proves \eqref{e.jfn}.
\footnote{Equivalently, for $\mathrm{Re}\,z>e^\theta$ one has $\mathrm{Re}\log z>\theta$, so that $1/(\log z-\theta)=\int_0^\infty\d u\,e^{\theta u}z^{-u}$. Inserting this into the Bromwich inversion integral and evaluating $\int\frac{\d z}{2\pi\img}e^{zt}z^{-u}=t^{u-1}/\Gamma(u)$ by deforming the contour around $(-\infty,0]$, the branch cut of $z^{-u}$ (Hankel's formula), formally gives \eqref{e.jfn}.} Note that $\jfn^\theta(t)$ grows as $e^{e^\theta t}$ for $t\to\infty$, reflecting the pole of \eqref{e.jfn.laplace} at $z=e^\theta$: $-e^\theta$ is the energy of the two-body bound state of the renormalized delta Bose gas (see Appendix~\ref{a.bosons}).

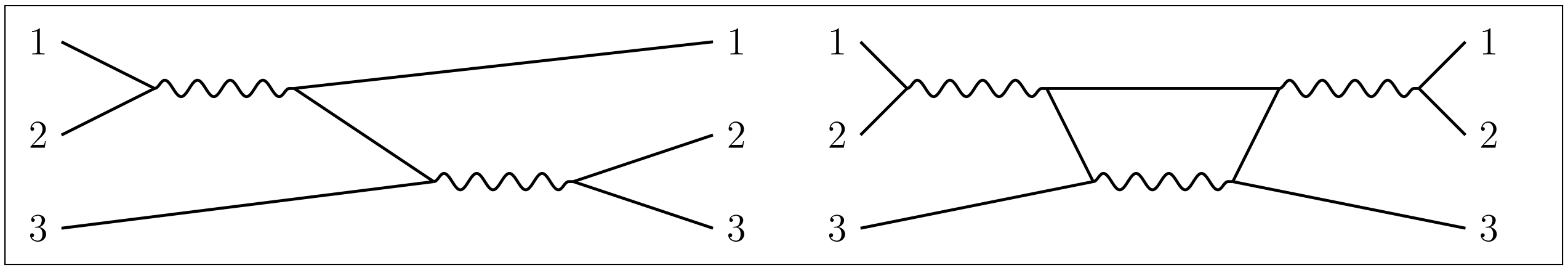
\begin{figure}[ht]
\centering
\fbox{\begin{minipage}{\linewidth}
\begin{minipage}{.48\linewidth}
\begin{tikzpicture}[baseline=(current bounding box.center)]
	\coordinate (l1) at (0,3);
	\coordinate (l2) at (0,2);
	\coordinate (l3) at (0,1);
	\coordinate (v1) at (1,2.5);
	\coordinate (v2) at (2.5,2.5);	
	\coordinate (w1) at (4,1.5);
	\coordinate (w2) at (5.5,1.5);	
	\coordinate (r1) at (7,3);
	\coordinate (r2) at (7,2);
	\coordinate (r3) at (7,1);
	\draw[diagram line] (l1) -- (v1);
	\draw[diagram line] (l2) -- (v1);
	\draw[diagram line, decorate, decoration={snake}]  (v1) -- (v2);
	\draw[diagram line] (v2) -- (r1);
	\draw[diagram line] (v2) -- (w1);
	\draw[diagram line] (l3) -- (w1);
	\draw[diagram line, decorate, decoration={snake}]  (w1) -- (w2);
	\draw[diagram line] (w2) -- (r2);
	\draw[diagram line] (w2) -- (r3);
	\node[left] at (l1) {$1$};
	\node[left] at (l2) {$2$};
	\node[left] at (l3) {$3$};
	\node[right] at (r1) {$1$};
	\node[right] at (r2) {$2$};
	\node[right] at (r3) {$3$};
\end{tikzpicture}
\end{minipage}
\hfill
\begin{minipage}{.48\linewidth}
\begin{tikzpicture}[baseline=(current bounding box.center)]
	\coordinate (l1) at (0,3);
	\coordinate (l2) at (0,2);
	\coordinate (l3) at (0,1);
	\coordinate (v1) at (0.5,2.5);
	\coordinate (v2) at (2,2.5);
	\coordinate (w1) at (2.5,1.5);
	\coordinate (w2) at (4,1.5);
	\coordinate (u1) at (4.5,2.5);
	\coordinate (u2) at (6,2.5);
	\coordinate (r1) at (6.5,3);
	\coordinate (r2) at (6.5,2);
	\coordinate (r3) at (6.5,1);
	\draw[diagram line] (l1) -- (v1);
	\draw[diagram line] (l2) -- (v1);		
	\draw[diagram line] (v2) -- (u1);
	\draw[diagram line] (v2) -- (w1);
	\draw[diagram line] (l3) -- (w1);
	\draw[diagram line] (w2) -- (u1);
	\draw[diagram line] (w2) -- (r3);
	\draw[diagram line] (u2) -- (r1);
	\draw[diagram line] (u2) -- (r2);
	\draw[diagram line, decorate, decoration={snake}]  (v1) -- (v2);
	\draw[diagram line, decorate, decoration={snake}]  (w1) -- (w2);
	\draw[diagram line, decorate, decoration={snake}]  (u1) -- (u2);
	\node[left] at (l1) {$1$};
	\node[left] at (l2) {$2$};
	\node[left] at (l3) {$3$};
	\node[right] at (r1) {$1$};
	\node[right] at (r2) {$2$};
	\node[right] at (r3) {$3$};
\end{tikzpicture}
\end{minipage}
\end{minipage}}
\caption{Examples of diagrams of $\calZ^\theta$ for $n=3$.}
\label{f.shf.ex}
\end{figure}

The $n>2$ diagrams generalize straightforwardly.
As mentioned after \eqref{e.uv.int}, loops other than bubbles are not divergent and do not need renormalization.
Hence, 
\begin{align}
	\label{e.shf.cumulant.}
	\Bk{ \calZ^{\theta}_T(f_\fc|f_\ic)^n }_\c
	=
	\sum\ 
	\begin{aligned}
		&\text{connected diagrams where}\\
		&\text{bubbles are replaced by }
		e^{(t/4)\nabla^2_\c}\,4\pi \jfn^\theta(t)
	\end{aligned}
	\ .
\end{align}
See Figure~\ref{f.shf.ex} for two examples of such diagrams for $n=3$.
The general $n$ formula~\eqref{e.shf.cumulant.} was obtained in \cite{gu2021moments} based on \cite{rajeev1999condensation,dimock2004multi}.
The latter two papers obtained a succinct formula for the resolvent of the delta Bose gas under the critical scaling \eqref{e.beta.critical}, and the former paper arrived at \eqref{e.shf.cumulant.} by inverting the Laplace transform from the resolvent.
We point to \cite[Equations~(6)]{rajeev1999condensation}, \cite[Theorem~3]{dimock2004multi}, and also \cite[Proposition~1.4(b)]{gu2021moments} for the resolvent formula for potential interest to the reader. 
For the special case of $n=3$ and $f_\ic(x)=1$, the formula \eqref{e.shf.cumulant.} was obtained earlier from discrete polymers in \cite{caravenna2019moments}.
See also \cite{chen2024delta} for probabilistic treatments of the 2d delta Bose gas.

\subsection{Weak disorder large deviations of the SHF}
\label{s.shf.ld}
The analysis that led to the large deviations of $Z_\e$ in Section~\ref{s.sub} applies also to $\calZ^\theta$ in the weak disorder regime $\theta\to-\infty$.
From \eqref{e.jfn}, one can check that
\begin{align}
	4\pi\,\jfn^{\theta}(t) \approx \frac{4\pi}{|\theta|} \delta_{0}(t)\ ,
	\qquad
	\theta \to -\infty\ .
\end{align}
Hence, as $\theta\to-\infty$, the renormalized propagator shrinks to a point and carries a weight of $4\pi/|\theta|$.
Namely, diagrams like those in Figure~\ref{f.shf.ex} degenerate to counterparts like those in Figures~\ref{f.resum.ex1}--\ref{f.resum.ex2}, and the thickened vertices each carry a weight of $4\pi/|\theta|$.

Given this, the same argument that led to \eqref{e.cumulant} now gives
\begin{align}
\label{e.shf.cumulant}
	\Big( \frac{|\theta|}{4\pi} \Big)^n \Bk{ \calZ^{\theta}_{T}(f_\fc|f_\ic)^n }_\c
	=
	\frac{|\theta|}{4\pi}
	\sum \text{ connected tree diagrams with $2n$ legs }
	+
	O(1)\ .
\end{align}
Defining the SHF cumulant generating function and rate function
\begin{align}
	\label{e.shf.psi}
	\log \BK{ \exp\Big( - \frac{u|\theta|}{4\pi} \calZ^{\theta}_{T}(f_\fc|f_\ic) \Big) }
	&=
	-\frac{|\theta|}{4\pi} \psi_\shf(u) + o(|\theta|)\ ,
\\
	\label{e.shf.phi}
	\log\Pr\big[ \calZ^{\theta}_{T}(f_\fc|f_\ic) = e^{H} + o(1) \big]
	&=
	-\frac{|\theta|}{4\pi}\phi_\shf(H) + o(|\theta|)\ ,
\end{align}
we have from \eqref{e.psi0}--\eqref{e.phi0} and \eqref{e.shf.cumulant} that
\begin{align} \label{psipsi0}
	\psi_\shf(u) = \psi_0(u)\ ,
	\qquad
	\phi_\shf(H) = \phi_0(H)\ .
\end{align}

Hence, the weak disorder large deviations of $\calZ^{\theta}$, as $\theta\to-\infty$, are described by the tree theory or NLS.
In particular, all the results of Section~\ref{s.sub.rate} for the
tree rate function carry over directly to the weak-disorder SHF.
This includes the quadratic behavior near the typical value, the
Townes-soliton upper tail and its power-law consequence, and, for
compactly supported $f_\fc$, the lower-tail bound and conjecture
described in Section~\ref{r.sub.lower}. It also includes the moment form \eqref{e.chi0} of the upper
tail: moments of order $n=s|\theta|/4\pi$ have a finite rate at speed
$|\theta|/4\pi$ for $s<c_\gd$, while for $s>c_\gd$ their logarithm
grows faster than $|\theta|$ (Section~\ref{r.sub.bosons}). On the
replica side, this threshold has a simple interpretation: the two-body
bound state of energy $-e^\theta$ identified after \eqref{e.jfn} sets
the scale of the $n$-body bound states, whose energies grow as
$e^\theta e^{(4\pi/c_\gd)n}$, and these become of order one precisely
when $n\simeq c_\gd|\theta|/4\pi$. See Appendix~\ref{a.bosons}, where
we also discuss moments at fixed $\theta$ in relation to
\cite{ganguly2025sharp}.

Similar to \eqref{e.proc.ldp}, we expect the process-level large deviations to be also described by NLS, namely
\begin{align}
	\label{e.shf.proc.ldp}
	\log \Pr\big[ \calZ^{\theta} = \sfY + o(1) \big]
	=
	-\frac{|\theta|}{4\pi} \Phi_0[\sfY] + o(|\theta|)\ ,
\end{align}
where $\sfY=\sfY(t,x)$, $\Phi_0[\sfY]$ was defined \eqref{e.Phi0}, and the equality within $\Pr$ needs to be interpreted in the weak sense because $\calZ^\theta$ is measure valued.

As a consistency check at the level of typical fluctuations, we note that
the weak disorder fluctuations of $\calZ^\theta$ were obtained rigorously
in \cite{caravenna2025quasi}. In the current notation,
\cite[Theorem~1.2]{caravenna2025quasi} gives that
$(|\theta|/4\pi)^{1/2}
(\calZ^\theta_T(f|1)-\int \d x\,f)$ converges, as $\theta\to-\infty$,
to a Gaussian with mean zero and variance
$
	\int_0^T \d t\, \bk{%
		f,f \vb
		e^{t(\nabla^2_1+\nabla^2_2)/2}
		\delta_{1,2}
		e^{(T-t)(\nabla^2_1+\nabla^2_2)/2}
		\vb 1,1
	}
$,
where $\delta_{1,2}=\delta_0(x_1-x_2)$.
This concerns the typical fluctuations, of order $|\theta|^{-1/2}$,
and is consistent with \eqref{e.shf.cumulant} for $n=2$.
By contrast, here we consider order-one deviations of $\calZ^\theta$,
whose probabilities are exponentially small at speed $|\theta|/4\pi$.
At this scale all tree cumulants contribute, leading to the nonlinear
large deviation functions \eqref{e.shf.psi}--\eqref{e.shf.phi}.
As shown above in \eqref{psipsi0}, these coincide with $\psi_0$ and $\phi_0$, and are
therefore described by the tree theory or NLS.

\begin{remark}[Matching with the subcritical regime]
 It is useful to note that this weak disorder regime matches the subcritical regime as criticality is approached from below.
Indeed, under the tuning \eqref{e.beta.critical}, identifying
$\beta_0^2=\beta_\e^2\log\e^{-1}$ as in Section~\ref{s.sub}, we have
\begin{align}
	\frac{\beta_\e^2}{1-\beta_0^2/2\pi}
	&\longrightarrow
	-\frac{4\pi}{\theta+c_\model/\pi}
	\sim \frac{4\pi}{|\theta|}\ ,
	\\
	\frac{1}{\beta_\e^2}
	\Big(1-\frac{\beta_0^2}{2\pi}\Big)
	&\longrightarrow
	-\frac{\theta+c_\model/\pi}{4\pi}
	\sim \frac{|\theta|}{4\pi}\ ,
	\qquad \theta\to-\infty .
\end{align}
The first relation matches the resummed vertex weight \eqref{e.geo} with the weak disorder propagator above, while the second matches the large deviation prefactors in the two regimes.
\end{remark}

\begin{remark}[Renormalization-group interpretation]
\label{r.shf.rg}
The matching above has a simple RG interpretation, detailed in
Appendix~\ref{a.rg}. In a bubble chain, each bubble has a duration,
the time between two successive interactions of the same pair. Let
$g_{\rm R}(t)$ denote the resummed vertex weight of the chains of total
duration at most $t$; here $t$ is a time scale, distinct from the
observation time $T$. It is given by \eqref{e.rg.gR.sub} in the
subcritical regime and by \eqref{e.rg.gR.shf} for the SHF, and it grows
with $t$, following the one-loop flow of a marginally relevant
coupling, until it becomes of order one at the crossover time
$t_\times$ of \eqref{e.intro.tx}, with $t_\times=e^{-\theta}$ for the
SHF and $t_\times=\e^2e^{4\pi/\beta_\e^2}$ in the subcritical regime. As
discussed in Section~\ref{s.sub.diagram}, $t_\times^{-1}$ is the
binding energy of two replicas; for the SHF it is the pole of
\eqref{e.jfn.laplace}.

For an observation at a macroscopic time $T$, the bubble chains have
durations up to $T$, and the relevant weight is $g_{\rm R}(T)$. By
\eqref{e.rg.gR.sub} and \eqref{e.rg.gR.shf},
\begin{align}
\label{e.rg.speed}
\frac{1}{g_{\rm R}(t)}
=
\frac{1}{4\pi}\log\frac{t_\times}{t}+O(1),
\end{align}
in both regimes. For the leading-logarithmic coupling
$\tilde g_{\rm R}$ of the subcritical regime, the $O(1)$ term vanishes.
For macroscopic
$T$, the dependence of $1/g_{\rm R}(T)$ on $T$ is of order one, whereas
$\log t_\times\to\infty$: at the accuracy of our large deviations,
$g_{\rm R}(T)$ can be replaced by its value at any fixed macroscopic
time, e.g.\ $T=1$, which gives $(1-\beta_0^2/2\pi)/\beta_\e^2$ and
$|\theta|/4\pi$, the inverses of the resummed vertex weights of
\eqref{e.geo} and \eqref{e.shf.cumulant}. The speed of the large
deviations is thus the logarithmic distance from the macroscopic scale
to the crossover time; the dependence of \eqref{e.rg.speed} on the
observation time only enters the first corrections, see
Appendix~\ref{a.largetheta}. For instance, the third cumulant
\eqref{e.lt.k3}, computed there to order $|\theta|^{-3}$, is reproduced
to about $1\%$ already at $|\theta|=20$ by its leading term evaluated
with the running coupling at the observation time,
$g_{\rm R}(T)\simeq4\pi/(|\theta|-\log T-\gamma)$, see
\eqref{e.rg.gR.shf}. Accordingly, the weak-disorder limit
$\theta\to-\infty$ corresponds to macroscopic times far below
$t_\times$, while the SHF at fixed $\theta$ describes the crossover.
The relation between this picture and the mathematical scalings, and
the absence of $\log\log$ corrections in the identification of
$\theta$, are discussed in Appendix~\ref{a.rg}.
\end{remark}

\subsection{Relation to the Critical 2d KPZ Process}
\label{s.shf.kpz}

There is a parallel interpretation of the weak-disorder SHF results in
terms of the Critical 2d KPZ Process. Since $\calZ^\theta$ is measure
valued, it does not admit a pointwise logarithm. Instead, for
$\delta>0$ and $x\in\R^2$, let
\begin{align}
	\label{e.shf.kpz.kernel}
	\hk_\delta^{(x)}(y)
	:=
	\frac{1}{2\pi\delta}
	\exp\left(-\frac{|y-x|^2}{2\delta}\right)
\end{align}
and consider the mollified logarithmic observable
\begin{align}
	\label{e.shf.kpz.height}
	H_{\theta,\delta}(x)
	:=
	\log\calZ_T^\theta(\hk_\delta^{(x)}|f_\ic).
\end{align}
For every fixed $\delta>0$, this is exactly an observable of the type
studied in Section~\ref{s.shf.ld}.

Recently, \cite[Theorem~1.2]{berger2026critical} constructed the
Critical 2d KPZ Process from suitably centered logarithms of spatially
mollified SHF observables of this form, with the mollification
subsequently removed. 
The limiting field is distribution valued and is shown to be
non-Gaussian in \cite[Theorem~1.6]{berger2026critical}.

Our results concern a different limit. Keeping $\delta>0$ fixed and
sending $\theta\to-\infty$, \eqref{e.shf.phi} and \eqref{psipsi0}
give
\begin{align}
	\label{e.shf.kpz.ld}
	\log\Pr\big[
		H_{\theta,\delta}(x)=H+o(1)
	\big]
	=
	-\frac{|\theta|}{4\pi}
	\phi_0^{(\delta,x)}(H)
	+
	o(|\theta|),
\end{align}
where $\phi_0^{(\delta,x)}$ denotes the tree rate function with final
test function $f_\fc=\hk_\delta^{(x)}$. A deterministic centering of
$H_{\theta,\delta}$ simply translates the argument of this rate
function.

At the level of typical fluctuations, take $f_\ic=1$. Since
$\hk_\delta^{(x)}$ is normalized, the quadratic expansion of $\phi_0$
and the heat-kernel value of $A_2$ give
\begin{align}
	\label{e.shf.kpz.var}
	\Bk{H_{\theta,\delta}(x)^2}_\c
	=
	\frac{1}{|\theta|}
	\log\left(1+\frac{T}{\delta}\right)
	+
	o(|\theta|^{-1}),
	\qquad
	\theta\to-\infty,
\end{align}
for every fixed $\delta>0$. Thus the weak-disorder SHF reproduces,
at fixed smoothing scale, the same tree-level Gaussian fluctuations
as in the subcritical theory under the matching discussed above.
The exact variance, for all $\theta$, is given in
\eqref{e.lt.var}, and the leading skewness is \eqref{e.typ.k3} with
$g_{\rm R}$ replaced by $4\pi/|\theta|$.

Equation \eqref{e.shf.kpz.ld} also transfers the nonlinear large
deviation results of Section~\ref{s.sub.rate} to these fixed-scale
mollified KPZ observables. In particular, after translating $x$ to
the origin, $\hk_\delta^{(x)}$ satisfies the assumptions of the
Townes-soliton upper-tail analysis. The lower-tail result of
Section~\ref{r.sub.lower}, on the other hand, assumes compact support
of $f_\fc$ and therefore does not directly apply to the Gaussian
mollifier $\hk_\delta^{(x)}$. We nevertheless expect the leading lower-tail asymptotics to be
unaffected by the Gaussian tails of the mollifier.

It is important that the two limiting procedures are different:
here $\theta\to-\infty$ is taken at fixed $\delta$, whereas the
Critical 2d KPZ Process is obtained by removing the mollification at
fixed $\theta$. The latter limit is singular; related logarithmic
fluctuations of the SHF on shrinking spatial scales were studied in
\cite{gu2026log}. We therefore do not obtain a large deviation
principle for the limiting Critical 2d KPZ Process itself.
For the variance, the RG picture of Appendix~\ref{a.rg}
provides, at a physical level, a formula which interpolates between the
two limits, \eqref{e.rg.var.a}: at fixed $\delta$ it reduces to
\eqref{e.shf.kpz.var} as $\theta\to-\infty$, while at fixed $\theta$ it
grows as $\log\log(1/\delta)$ as $\delta\to0$, with coefficient one, in
agreement with \cite[Theorem~1.4]{berger2026critical}. Understanding
the large deviations in the joint limit $\theta\to-\infty$,
$\delta\to0$ remains an interesting open problem.

\section{Discussion and outlook}
\label{s.outlook}

We have shown that, in the marginal dimension $d=2$, weak-noise large
deviations of the SHE are described, after the resummation of the
ultraviolet bubble chains, by a universal tree theory, equivalently by
the two-dimensional imaginary-time NLS system \eqref{e.nls} or by the
optimal-control problem \eqref{e.phi0.var}. This holds both in the
subcritical regime, where all the dependence on $\beta_0$ is contained
in the factor $1-\beta_0^2/2\pi$, and in the weak-disorder limit of the
Critical 2d SHF. The tree rate function has a linear upper tail with
the universal Townes slope $c_\gd$, established by variational bounds
based on the sharp Gagliardo--Nirenberg inequality; the same constant
controls the large-$n$ bound states of the two-dimensional delta Bose
gas. The lower tail is governed by a marginal collapse, for which we
have obtained the bound \eqref{e.phi0.lower.upperbound}.

Several questions remain open. On the mathematical side, the
reduction to tree diagrams and the process-level large deviations
\eqref{e.proc.ldp} and \eqref{e.shf.proc.ldp} call for a rigorous
derivation; the one-dimensional analogue was obtained in
\cite{lin2021short}. Within the tree theory, a matching lower bound
for the lower tail, which would prove \eqref{e.phi0.lower.conj}, and
the subleading logarithmic correction to the upper tail, currently
bracketed by \eqref{e.phi0.upper.refined}, and conjectured to be absent, see \eqref{e.phi0.upper.conj}, remain to be determined.
For the heat-kernel test function, the numerical solution of Appendix~\ref{a.numerics} locates the branch point of $\psi_0$, $u_c\simeq-2.16$, and confirms the two-branch structure in the computed range. The exact symmetries and conservation laws of Section~\ref{s.sub.sym}, specific to $d=2$, give a modulation picture of the optimal upper-tail history and support the conjecture \eqref{e.phi0.upper.conj}; a proof, and a test at larger $H$, which requires a dynamically rescaled numerical scheme, remain to be done, as does the logarithmic denominator of the lower tail. 
In particular, the outer problem of Appendix~\ref{a.structure},
which fixes the collapse amplitude $\beta$ and hence the constant $B$ in
\eqref{e.phi0.upper.conj}, calls for an analytical solution, possibly
via an analogue of the classification of minimal-mass blow-up solutions
of the critical NLS.
These identities also constrain the optimal histories for general, non-radial test functions, e.g.\ two-peaked or ring-shaped ones, for which dynamical phase transitions, absent for test functions peaked at a single point, are expected.

Since the tree theory is formulated at the process level,
\eqref{e.proc.ldp} and \eqref{e.shf.proc.ldp}, it applies beyond the
one-point observables studied here. Joint large deviations of several
observables $Z_{T_k,\e}(f^{(k)}|f_\ic)$, with different test functions
and possibly different times $T_k$, are governed by the same
variational problem with several constraints, i.e.\ by the NLS system
\eqref{e.nls} in which $P$ has additional jumps, proportional to
$f^{(k)}$, at the intermediate times $T_k$. For instance, we expect the
upper tails of two observables with well-separated test functions to
be produced by two independent Townes solitons, with additive leading
cost. Moreover, the optimal history provides the most likely
space-time profile, or limit shape, of the SHE and of the KPZ height
$\log Z$ conditioned on the deviation. In the upper tail, our
construction and the equality case of the sharp Gagliardo--Nirenberg
inequality, whose optimizers are Townes profiles up to symmetries
\cite{weinstein1983nonlinear,kwong1989uniqueness}, suggest that this limit shape is built on a Townes profile, located where $f_\fc$ is largest; numerically, it is a Townes profile whose scale parameter varies in time and is maximal, i.e.\ the core narrowest, at an intermediate time, while the profile is spread over the scales of the data near $t=0$ and $t=T$ (Figure~\ref{f.num.spacetime}).
In $d=1$, limit shapes and multi-point upper-tail large
deviations of the KPZ equation have been obtained rigorously
\cite{gaudreaulamarre2023kpz,lin2023spacetime,tsai2025high}, the
latter through high moments of the SHE, in which the replicas form
clusters concentrated along noise corridors. The boson droplets of
Section~\ref{r.sub.bosons} are the two-dimensional counterpart of these
clusters, which suggests that a similar moment-based approach could
apply in $d=2$.

On the physical side, two natural extensions concern regimes
outside those considered here. The first is the SHF at fixed $\theta$,
rather than in the weak-disorder limit $\theta\to-\infty$. There the
moments grow doubly exponentially, consistently with the boson-droplet
picture of Appendix~\ref{a.bosons} and with the lower bound of
\cite{ganguly2025sharp};
the recent near-optimal upper bounds of
Li and Wang \cite{li2026near} provide further
support for this picture.
This suggests an upper tail of the SHF,
Eq.~\eqref{e.shf.tail.fixed},
which is faster than any power law but slower than log-normal, and
which crosses over to the power law of Section~\ref{r.sub.powerlaw} as
$\theta\to-\infty$. The second concerns the spatial scale of the
observable. All our results are for test functions $f_\fc$ of fixed
macroscopic size, independent of $\e$ (or of $\theta$). Test functions
whose size shrinks with $\e$ interpolate between these large
deviations and the order-one pointwise fluctuations
\eqref{e.kpz.pointwise}, and are related to the construction of the
Critical 2d KPZ Process \cite{berger2026critical}, which removes the
smoothing at fixed $\theta$.

The running coupling $g_{\rm R}(t)$ of
Remark~\ref{r.shf.rg} and Appendix~\ref{a.rg} also organizes the
typical, multi-scale fluctuations of the height. In Appendix~\ref{a.rg} we show that the
renormalization-group-improved Edwards--Wilkinson theory, obtained
from the Callan--Symanzik equation with the one-loop flow, reproduces
the pointwise variance $\log(1-\beta_0^2/2\pi)^{-1}$ of
\eqref{e.kpz.pointwise} together with its multi-scale representation
\cite{caravenna2017universality}, the effective noise strength
\eqref{e.kpz.effective.noise}, and the $\log\log$ divergence, with
coefficient one, of the variance of the Critical 2d KPZ Process
\cite{berger2026critical,gu2026log}. It also predicts the dependence of
the covariance kernel of the latter on $\theta$ and $T$ near the
diagonal, and that the cumulants of order $\geq3$ of the mollified
observable $H_{\theta,\delta}$, see \eqref{e.shf.kpz.height}, remain
bounded as $\delta\to0$; these
predictions could be tested against rigorous results. In
Appendix~\ref{a.largetheta} we initiate the systematic large-$|\theta|$
expansion of the weak-disorder SHF: the variance is computed exactly,
and the first correction $\phi_1$ to the rate function splits into an
explicit contribution of the running coupling and a renormalized
fluctuation determinant around the NLS saddle, whose evaluation is left
for future work.

Finally, the present results bear on physical realizations of
the marginal problem. In two-dimensional driven-dissipative
exciton-polariton condensates, the phase $\varphi$ of the condensate
field $\psi\propto e^{i\varphi}$ obeys the KPZ equation
\eqref{e.intro.kpz.general} with $h$ replaced by $\varphi$, with
effective coefficients $\nu,\lambda,D$ set by the microscopic
parameters \cite{altman2015two,fontaine2026crossing}. In our
normalization,
\begin{align}
\label{e.out.dict}
h=\frac{\lambda}{2\nu}\,\varphi,
\qquad
t\to2\nu t,
\qquad
\beta_\e^2=\frac{g_{\rm KPZ}}{4},
\qquad
Z=e^{h}=e^{\lambda\varphi/(2\nu)},
\end{align}
so that the measured field is an imaginary exponential of the height,
while $Z$ is a real one; here the microscopic scale $\e$ is
$\Lambda^{-1}$, with $\Lambda^{-1}$ of the order of the healing length.
The experiments of \cite{fontaine2026crossing} measure the first-order
coherence of the condensate in its non-equilibrium steady state,
$g^{(1)}(\Delta r,\Delta t)\simeq e^{-C_{\varphi\varphi}(\Delta r,\Delta t)/2}$,
where $C_{\varphi\varphi}(\Delta r,\Delta t)$ is the variance of the
phase increment $\varphi(x+\Delta r,t+\Delta t)-\varphi(x,t)$; this
relation is exact for Gaussian phase increments, with corrections from
their higher cumulants and from density fluctuations. 
When the scales observed are below the crossover length $\ell_\times$
given below, i.e.\ on the Edwards--Wilkinson side of the crossover,
which can be reached by tuning $g_{\rm KPZ}$ as explained below,
$g^{(1)}$ decays algebraically, with a measured spatial exponent
$a_s=D/(2\pi\nu)$, so that
\begin{align}
\label{e.out.lx}
\frac{\lambda^2}{\nu^2}=\frac{g_{\rm KPZ}}{2\pi a_s},
\qquad
\ell_\times\simeq\Lambda^{-1}e^{8\pi/g_{\rm KPZ}}
=\Lambda^{-1}\exp\Big(\frac{4\nu^2}{a_s\lambda^2}\Big),
\qquad
t_\times\simeq\frac{\ell_\times^2}{2\nu},
\end{align}
where $t_\times$ is the crossover time $t^*$ of
\cite{fontaine2026crossing}. The regime is selected by varying the detuning between the cavity
photon and the exciton, and the pump, which changes $g_{\rm KPZ}$ and
hence $\ell_\times$, relative to the range of scales accessible in the
experiment; this range is limited by the size of the condensate and,
in time, by the Schawlow--Townes decay, the exponential decay of
$g^{(1)}(0,\Delta t)$ due to the diffusion of the global phase of the
finite condensate; the exponential sensitivity of $\ell_\times$ to
$g_{\rm KPZ}$ explains why a moderate change of the microscopic
parameters switches the observed behavior between the
Edwards--Wilkinson and KPZ classes. The same exponentially slow
crossover, which has repeatedly been mistaken for a roughening
transition in $d=2$, is observed in simulations of lattice growth
models \cite{tang1990multicritical,tang1992kinetic,daryaei2020universality},
of the noisy Kuramoto--Sivashinsky equation \cite{nicoli2010kpz}, and
of polariton condensates
\cite{mei2021spatiotemporal,deligiannis2022kpz,helluin2025phase}; in
particular, the exponential growth of the crossover scale with the
control parameter reported in \cite{daryaei2020universality} is the
behavior predicted by \eqref{e.intro.tx}.

On the Edwards--Wilkinson side, the RG-improved theory of
Appendix~\ref{a.rg} gives a quantitative prediction for the measured
coherence: the algebraic decay is modified by the running of the
coupling, and the local spatial exponent drifts as
\begin{align}
\label{e.out.as}
a_s^{\rm eff}(\Delta r)
:=
-\frac{\d\log g^{(1)}}{\d\log\Delta r}
=
\frac{a_s}{1-\log(\Delta r\Lambda)/\log(\ell_\times\Lambda)},
\end{align}
see \eqref{e.rg.g1} for the full form of $g^{(1)}$, in space and time.
Our large deviations, on the other hand, are not directly accessible
in these systems. Order-one values of $H$ correspond to phase
excursions of order $2\nu/\lambda=2(2\pi a_s/g_{\rm KPZ})^{1/2}\gg2\pi$,
while vortex--antivortex pairs nucleate as soon as phase differences of
order $\pi$ build up over a few healing lengths, which for $a_s$ of
order $0.3$ is a fluctuation of only a few standard deviations of the
Gaussian part of the distribution. The non-Gaussian corrections are
more accessible, and provide a sharper test of the theory. On the
Edwards--Wilkinson side the phase fluctuations are Gaussian at leading
order, so the skewness is the first direct signature of the KPZ
nonlinearity before the crossover. Its sign is that of $\lambda$, which
can have either sign in polariton condensates, and its magnitude, a
small correction to the bulk of the distribution of relative order
$g_{\rm KPZ}^{1/2}$, is predicted without free parameters once
$g_{\rm KPZ}$ is known; we have computed it here in the transient
setting, in \eqref{e.typ.k3} and \eqref{e.typ.k3.height}. In the steady
state, it vanishes for spatial increments, by symmetry, but not for
temporal ones, and it enters the phase of $g^{(1)}$ rather than its
modulus, so that its measurement would require access to the phase of
the coherence, or a single-shot reconstruction of the phase field.
Finally, a direct comparison requires some care: the experiments probe
a stationary state in finite volume, whereas our results, as well as
the SHF and the Critical 2d KPZ Process, concern the evolution from a
given initial condition in infinite volume. The SHF describes the
universal crossover at scales of order $\ell_\times$ in this transient
setting; stationary, finite-volume counterparts of the present large
deviations, of the skewness, and of the critical objects would be
needed, and are natural directions for future work, for which the
present analysis is a first step.

For a single vortex line \cite{blatter1994vortices,ledoussal2010novel},
$Z$ is the partition function of a line segment in the random pinning
potential, so that the power-law upper tail of $Z$ translates into an
exponential tail of strong-pinning free energies
$F=-k_BT_{\rm temp}\log Z$,
$\Pr[F<-f]\approx e^{-c_\gd f/(g_{\rm R}k_BT_{\rm temp})}$ at
temperature $T_{\rm temp}$, with a universal coefficient, produced by
an optimal disorder configuration of Townes shape. This is relevant to
the single-vortex pinning regime, for segments shorter than the
pinning length $\ell_\times$, where interactions between vortices can
be neglected.

\appendix

\section{Trial construction for the lower tail}
\label{a.lower.tail}

In this appendix we construct an admissible control proving
\eqref{e.phi0.lower.upperbound}. We take $f_\ic=1$ and assume that
$f_\fc$ is nonnegative, not identically zero, and compactly supported.
Fix $A>0$ such that
\begin{align}
	\label{e.lower.support}
	\operatorname{supp}f_\fc
	\subset B_{A/2},
\end{align}
and fix $0<\tau_0<T$. For a parameter $b\gg1$, set
\begin{align}
	\label{e.lower.parameters}
	\tau=T-t,
	\qquad
	\tau_1=\frac{A^2}{b^2},
	\qquad
	L_b
	=
	\log\frac{\tau_0}{\tau_1}
	=
	\log\frac{\tau_0b^2}{A^2}.
\end{align}
The collapsing part of the trial history will occupy
$\tau_1\leq\tau\leq\tau_0$.

\paragraph{Inner collapsing profile.}
Inside the moving disk $r<b\sqrt{\tau}$, define
\begin{align}
	\label{e.lower.hin}
	h_{\rm in}(t,r)
	=
	-\frac{b^2}{4}
	+\frac{b^2}{8}\log\frac{\tau}{\tau_0}
	+\frac{r^2}{4\tau}.
\end{align}
If $Q_{\rm in}=e^{h_{\rm in}}$, the exact control associated with this
profile through \eqref{e.he} is
\begin{align}
	\label{e.lower.rhoin}
	\rho_{\rm in}
	&=
	\partial_t h_{\rm in}
	-\frac12\nabla^2 h_{\rm in}
	-\frac12|\nabla h_{\rm in}|^2
	\nonumber\\
	&=
	-\frac{1}{8\tau}
	\left(
		b^2+4-\frac{r^2}{\tau}
	\right).
\end{align}
Thus $-\rho_{\rm in}$ agrees, to relative error $O(b^{-2})$, with the
inviscid density in \eqref{e.lower.collapse}. Its action can be
computed explicitly:
\begin{align}
	\label{e.lower.Sin}
	S_{\rm in}
	&:=
	\frac12
	\int_{T-\tau_0}^{T-\tau_1}\d t
	\int_{r<b\sqrt{\tau}}\d x\,\rho_{\rm in}^2
	\nonumber\\
	&=
	\frac{\pi}{64}
	\left(
		\frac{b^6}{6}
		+2b^4
		+8b^2
	\right)L_b
	\nonumber\\
	&=
	\frac{\pi b^6}{384}L_b
	+O(b^4L_b).
\end{align}

\paragraph{Outer Hamilton--Jacobi continuation and regularization.}
Introduce the similarity coordinate
\begin{align}
	\label{e.lower.z}
	z:=\frac{r}{b\sqrt{\tau}}.
\end{align}
The inner profile can be written as
\begin{align}
	h_{\rm in}
	=
	b^2
	\left[
	\frac18\log\frac{\tau}{\tau_0}
	+G_{\rm in}(z)
	\right],
	\qquad
	G_{\rm in}(z):=\frac{z^2-1}{4}.
\end{align}
For $z\geq1$, define
\begin{align}
	\label{e.lower.Gout}
	G_{\rm out}(z)
	:=
	\frac14
	\left[
		z^2-z\sqrt{z^2-1}
		+\log\!\left(z+\sqrt{z^2-1}\right)
		-1
	\right].
\end{align}
Then
\begin{align}
	\label{e.lower.pminus}
	p_-(z)
	:=
	G_{\rm out}'(z)
	=
	\frac12
	\left(
		z-\sqrt{z^2-1}
	\right),
\end{align}
and
\begin{align}
	\label{e.lower.HJ.identity}
	p_-(z)^2-zp_-(z)+\frac14=0.
\end{align}
Consequently,
\begin{align}
	\label{e.lower.hout}
	h_{\rm out}(t,r)
	:=
	b^2
	\left[
	\frac18\log\frac{\tau}{\tau_0}
	+G_{\rm out}\!\left(\frac{r}{b\sqrt{\tau}}\right)
	\right]
\end{align}
satisfies
\begin{align}
	\label{e.lower.HJ}
	\partial_t h_{\rm out}
	-\frac12|\nabla h_{\rm out}|^2
	=0.
\end{align}
Moreover $G_{\rm out}(1)=G_{\rm in}(1)=0$ and
$G_{\rm out}'(1)=G_{\rm in}'(1)=1/2$. Thus the inner and outer
profiles agree to first order at $z=1$. Their second derivatives do
not agree, and $G_{\rm out}''$ has a square-root singularity there.
We now regularize this matching explicitly.

Choose once and for all a smooth function
$\chi\in C^\infty(\mathbb R)$ such that
\begin{align}
	0\leq\chi\leq1,
	\qquad
	\chi(s)=0\quad\text{for }s\leq\frac14,
	\qquad
	\chi(s)=1\quad\text{for }s\geq\frac34,
\end{align}
and set
\begin{align}
	\delta_b:=b^{-2}.
\end{align}
Write $p_+(z):=z/2=G_{\rm in}'(z)$ and, for
$1\leq z\leq1+\delta_b$, define
\begin{align}
	\label{e.lower.pb}
	p_b(z)
	:=
	p_+(z)
	+
	\chi\!\left(\frac{z-1}{\delta_b}\right)
	\big(p_-(z)-p_+(z)\big).
\end{align}
Finally set
\begin{align}
	c_b
	&:=
	\int_1^{1+\delta_b}p_b(s)\,\d s
	-G_{\rm out}(1+\delta_b),
\\
	G_b(z)
	&:=
	\begin{cases}
		G_{\rm in}(z),
		&0\leq z\leq1,
		\\[1mm]
		\displaystyle
		\int_1^z p_b(s)\,\d s,
		&1\leq z\leq1+\delta_b,
		\\[3mm]
		G_{\rm out}(z)+c_b,
		&z\geq1+\delta_b .
	\end{cases}
	\label{e.lower.Gb}
\end{align}
Because $\chi$ is constant near the two endpoints, $G_b$ is smooth
across both matching points. Furthermore,
\begin{align}
	\label{e.lower.cb}
	c_b=O(\delta_b^{3/2})=O(b^{-3}).
\end{align}

Define on $\tau_1\leq\tau\leq\tau_0$
\begin{align}
	\label{e.lower.hsharp}
	h_b^\sharp(t,r)
	:=
	b^2
	\left[
	\frac18\log\frac{\tau}{\tau_0}
	+G_b\!\left(\frac{r}{b\sqrt{\tau}}\right)
	\right].
\end{align}
Writing $p=G_b'$, a direct calculation gives the exact control
\begin{align}
	\label{e.lower.rhosharp}
	\rho_b^\sharp
	&=
	\partial_t h_b^\sharp
	-\frac12\nabla^2h_b^\sharp
	-\frac12|\nabla h_b^\sharp|^2
	\nonumber\\
	&=
	\frac{b^2}{2\tau}
	\left(
		zp-p^2-\frac14
	\right)
	-\frac{1}{2\tau}
	\left(
		p'+\frac{p}{z}
	\right).
\end{align}
For $z<1$ this reproduces \eqref{e.lower.rhoin}. For
$z>1+\delta_b$, the first term vanishes by
\eqref{e.lower.HJ.identity}.

In the matching annulus $1\leq z\leq1+\delta_b$, one has
\begin{align}
	\left|
	zp_b-p_b^2-\frac14
	\right|
	&\leq C\delta_b,
&
	\left|
	p_b'+\frac{p_b}{z}
	\right|
	&\leq C\delta_b^{-1/2}.
\end{align}
Using $\d x=2\pi b^2\tau z\,\d z$ therefore gives
\begin{align}
	\label{e.lower.match.cost}
	S_{\rm match}
	&\leq
	C
	\int_{\tau_1}^{\tau_0}
	\frac{\d\tau}{\tau}
	\left(
		b^6\delta_b^3+b^2
	\right)
	\nonumber\\
	&=
	O(b^2L_b).
\end{align}

In the genuine outer region $z\geq1+\delta_b$, the Hamilton--Jacobi
part cancels and only the Laplacian remains. Hence
\begin{align}
	S_{\rm out}
	&\leq
	Cb^2
	\int_{\tau_1}^{\tau_0}\frac{\d\tau}{\tau}
	\int_{1+\delta_b}^{\infty}
	z
	\left(
	p_-'(z)+\frac{p_-(z)}{z}
	\right)^2
	\d z .
\end{align}
To estimate the last integral, set $z=\cosh u$. Then
$p_-(z)=e^{-u}/2$ and
\begin{align}
	z
	\left(
	p_-'(z)+\frac{p_-(z)}{z}
	\right)^2
	\d z
	=
	\frac{e^{-4u}}{4\sinh u\cosh u}\,\d u.
\end{align}
The integrand behaves as $1/(4u)$ as $u\downarrow0$ and is
integrable at infinity. Since
$u\simeq\sqrt{2(z-1)}$ near $z=1$, it follows that
\begin{align}
	\label{e.lower.outer.cost}
	S_{\rm out}
	=
	O\!\left(
	b^2L_b\log b
	\right).
\end{align}
In particular, both \eqref{e.lower.match.cost} and
\eqref{e.lower.outer.cost} are $o(b^6L_b)$.

\paragraph{Spatial cutoff.}
The outer Hamilton--Jacobi profile eventually becomes positive, while
we want the trial history to coincide with the free profile $h=0$ far
away. Choose a smooth nondecreasing function
$\Theta:\mathbb R\to\mathbb R$ such that
\begin{align}
	\Theta(s)=s\quad(s\leq-1),
	\qquad
	\Theta(s)=0\quad(s\geq0),
	\qquad
	0\leq\Theta'\leq1,
\end{align}
with $\Theta''$ bounded, and define
\begin{align}
	\label{e.lower.hbulk}
	h_b^{\rm bulk}
	:=
	\Theta(h_b^\sharp).
\end{align}
Since
\begin{align}
	G_{\rm out}(z)
	=
	\frac14\log(2z)-\frac18+O(z^{-2}),
	\qquad z\to\infty,
\end{align}
the support of $h_b^{\rm bulk}(t,\cdot)$ is contained in a disk
$B_{Cb}$, uniformly for $\tau_1\leq\tau\leq\tau_0$.

For any smooth $h$,
\begin{align}
	\label{e.lower.Theta.control}
	\rho[\Theta(h)]
	&=
	\Theta'(h)\rho[h]
	\nonumber\\
	&\quad
	+\frac12
	\left[
		\Theta'(h)\big(1-\Theta'(h)\big)
		-\Theta''(h)
	\right]
	|\nabla h|^2 .
\end{align}
The second line is supported on $-1\leq h\leq0$. On this set the
zero-level geometry of $h_b^\sharp$ gives
$r=O(b)$ and $|\partial_rh_b^\sharp|=O(b)$, while the radial thickness
of the set is $O(b^{-1})$. Its area is therefore $O(1)$ uniformly in
time. It follows from \eqref{e.lower.Theta.control} that the additional
cost caused by the spatial cutoff is
\begin{align}
	\label{e.lower.cutoff.cost}
	S_{\rm cutoff}=O(b^4).
\end{align}
Combining
\eqref{e.lower.Sin},
\eqref{e.lower.match.cost},
\eqref{e.lower.outer.cost}, and
\eqref{e.lower.cutoff.cost}, the action of the collapsing bulk history
is therefore
\begin{align}
	\label{e.lower.bulk.cost}
	S_{\rm bulk}
	=
	\frac{\pi b^6}{384}L_b
	+
	O(b^4L_b)
	+
	O(b^2L_b\log b)
	+
	O(b^4).
\end{align}

\paragraph{Initial matching layer.}
Let $t_0:=T-\tau_0$ and
\begin{align}
	h_{b,0}(x)
	:=
	h_b^{\rm bulk}(t_0,x).
\end{align}
The construction above gives
\begin{align}
	\operatorname{supp}h_{b,0}
	&\subset B_{Cb},
&
	\|h_{b,0}\|_\infty
	&\leq Cb^2,
\nonumber\\
	\|\nabla h_{b,0}\|_\infty
	&\leq Cb,
&
	\|\nabla^2h_{b,0}\|_\infty
	&\leq Cb^2.
	\label{e.lower.initial.bounds}
\end{align}
Choose a smooth $\eta:[0,t_0]\to[0,1]$ with
$\eta(0)=0$ and $\eta(t_0)=1$, and set
\begin{align}
	h_b(t,x)
	=
	\eta(t)h_{b,0}(x),
	\qquad
	0\leq t\leq t_0.
\end{align}
Then $h_b(0,x)=0$, and
\eqref{e.lower.initial.bounds} gives
\begin{align}
	\label{e.lower.initial.cost}
	S_{\rm initial}
	=
	O(b^6)
	=
	o(b^6L_b).
\end{align}

\paragraph{Terminal matching layer.}
Let $t_1:=T-\tau_1$ and
\begin{align}
	h_{b,1}(x)
	:=
	h_b^{\rm bulk}(t_1,x).
\end{align}
For $t_1\leq t\leq T$ we freeze the spatial profile,
\begin{align}
	h_b(t,x):=h_{b,1}(x).
\end{align}
At $\tau=\tau_1=A^2/b^2$, the similarity formulas above imply
\begin{align}
	\int_{\mathbb R^2}
	|\nabla h_{b,1}|^4\,\d x
	&=
	O(b^8),
\\
	\int_{\mathbb R^2}
	|\nabla^2h_{b,1}|^2\,\d x
	&=
	O(b^4\log b).
	\label{e.lower.terminal.bounds}
\end{align}
Indeed, inside $r\leq A$ one has
$|\nabla h_{b,1}|=O(b^2)$, while in the outer region
$|\nabla h_{b,1}|\leq Cb^2/r$; the regularized matching annulus and
the outer cutoff contribute only to the second estimate.

Since the terminal interval has length
$\tau_1=A^2/b^2$, we obtain
\begin{align}
	\label{e.lower.terminal.cost}
	S_{\rm terminal}
	&\leq
	C\tau_1
	\left(
		\|\nabla^2h_{b,1}\|_2^2
		+
		\|\nabla h_{b,1}\|_4^4
	\right)
	\nonumber\\
	&=
	O(b^6)
	=
	o(b^6L_b).
\end{align}

Putting together the initial layer, the collapsing bulk, and the
terminal layer gives a positive function $Q_b=e^{h_b}$ with
$Q_b(0,x)=1$. The time junctions may, if desired, be smoothed without
changing any of the estimates above. Define
\begin{align}
	\label{e.lower.rhob}
	\rho_b
	:=
	\frac{\partial_tQ_b-\frac12\nabla^2Q_b}{Q_b}
	=
	\partial_t h_b
	-\frac12\nabla^2h_b
	-\frac12|\nabla h_b|^2.
\end{align}
Then
\begin{align}
	Q_b=\sfZ[1,\rho_b]
\end{align}
and, by
\eqref{e.lower.bulk.cost},
\eqref{e.lower.initial.cost}, and
\eqref{e.lower.terminal.cost},
\begin{align}
	\label{e.lower.Sb}
	S[\rho_b]
	&:=
	\frac12
	\int_0^T\d t\int\d x\,\rho_b^2
	\nonumber\\
	&=
	\frac{\pi b^6}{384}L_b
	+
	O(b^6)
	+
	O(b^4L_b)
	+
	O(b^2L_b\log b)
	\nonumber\\
	&=
	\frac{\pi b^6}{384}L_b
	\big(1+o(1)\big).
\end{align}

\paragraph{Height produced by the trial history.}
Because $\operatorname{supp}f_\fc\subset B_{A/2}$, the final profile
on the support of $f_\fc$ lies strictly inside the inner region and is
unaffected by the matching and cutoff constructions. From
\eqref{e.lower.hin}, at $\tau=\tau_1$,
\begin{align}
	h_b(T,x)
	=
	-\frac{b^2}{8}L_b
	+b^2
	\left(
	-\frac14+\frac{|x|^2}{4A^2}
	\right),
	\qquad
	x\in\operatorname{supp}f_\fc .
	\label{e.lower.hfinal}
\end{align}
Hence, defining
\begin{align}
	\label{e.lower.Hb.def}
	H_b
	:=
	\log\sfZ[1,\rho_b](T,f_\fc),
\end{align}
we obtain the exact representation
\begin{align}
	H_b
	=
	-\frac{b^2}{8}L_b
	+
	\log
	\int\d x\,f_\fc(x)
	\exp\left\{
	b^2
	\left(
	-\frac14+\frac{|x|^2}{4A^2}
	\right)
	\right\}.
	\label{e.lower.Hb.exact}
\end{align}
On $\operatorname{supp}f_\fc\subset B_{A/2}$,
\begin{align}
	-\frac14
	\leq
	-\frac14+\frac{|x|^2}{4A^2}
	\leq
	-\frac{3}{16}.
\end{align}
Since $\|f_\fc\|_1>0$, it follows that
\begin{align}
	-\frac{b^2}{4}+\log\|f_\fc\|_1
	&\leq
	\log
	\int\d x\,f_\fc(x)
	\exp\left\{
	b^2
	\left(
	-\frac14+\frac{|x|^2}{4A^2}
	\right)
	\right\}
\nonumber\\
	&\leq
	-\frac{3b^2}{16}+\log\|f_\fc\|_1 .
\end{align}
Therefore
\begin{align}
	\label{e.lower.Hb}
	H_b
	=
	-\frac{b^2}{8}L_b
	+O(b^2).
\end{align}
Together with \eqref{e.lower.Sb}, this proves the two relations
summarized in \eqref{e.lower.scaling}.

Since
\begin{align}
	L_b
	&=
	\log b^2+O(1)
	\nonumber\\
	&=
	\log|H_b|
	-\log\log|H_b|
	+O(1),
	\label{e.lower.Lb.appendix}
\end{align}
eliminating $b$ between \eqref{e.lower.Sb} and
\eqref{e.lower.Hb} gives
\begin{align}
	\label{e.lower.action.final}
	S[\rho_b]
	=
	\frac{4\pi}{3}
	\frac{|H_b|^3}{L_b^2}
	\big(1+o(1)\big).
\end{align}

Finally, the explicit formula \eqref{e.lower.Hb.exact} shows that
$b\mapsto H_b$ is continuous, while
$H_b\to-\infty$ as $b\to\infty$. Its image therefore contains every
sufficiently negative value of $H$. For such an $H$, choose $b=b(H)$
with $H_b=H$. The variational formula \eqref{e.phi0.var} and
\eqref{e.lower.action.final} then give
\begin{align}
	\limsup_{H\to-\infty}
	\frac{(\log|H|)^2}{|H|^3}\phi_0(H)
	\leq
	\frac{4\pi}{3},
\end{align}
which is \eqref{e.phi0.lower.upperbound}.

\section{Remarks on the variational problem}
\label{a.var}

\paragraph{\it Definition for $\rho\in L^2$.}
For bounded $\rho$, $\sfZ[f_\ic,\rho]$ is given by the Feynman--Kac
formula. For bounded $f_\ic\geq0$ and $\rho\in L^2([0,T]\times\R^2)$,
write $\sfZ[f_\ic,\rho]=q_0+w$ with $q_0(t)=e^{\frac t2\nabla^2}f_\ic$.
Then $w(0)=0$ and $\partial_tw=\frac12\nabla^2w+\rho w+\rho q_0$, and
the argument of \eqref{e.pf.gronwall}, with
$\|\rho(t)q_0(t)\|_2\leq\|f_\ic\|_\infty\|\rho(t)\|_2$, gives the a
priori bound
\begin{align}
	\label{e.var.apriori}
	\|w(T)\|_2
	\leq
	\|f_\ic\|_\infty\sqrt{2TS_\rho}\,e^{S_\rho/c_\gd}.
\end{align}
This bound involves only $\|\rho\|_{L^2}$, which is the critical,
scale-invariant norm (Section~\ref{s.sub.rate}). For $\rho\geq0$, one
may define $\sfZ[f_\ic,\rho]$ as the increasing limit of
$\sfZ[f_\ic,\rho\wedge k]$ as $k\to\infty$, and \eqref{e.var.apriori}
shows that $\sfZ[f_\ic,\rho](T,f_\fc)<\infty$. For general $\rho$, the
Feynman--Kac weights of the truncations
$(\rho\wedge k)\vee(-k)$ are dominated by those of $\rho_+$, so that
$\sfZ[f_\ic,\rho](T,f_\fc)$ is again defined by dominated
convergence. We do not address the existence of minimizers of
\eqref{e.psi0.var} and \eqref{e.phi0.var}.

\paragraph{\it More general initial data.}
As noted in Section~\ref{r.sub.soliton}, the lower bound
\eqref{e.pf.lower} holds for any bounded nonnegative $f_\ic$. For the
upper bound, assume that $f_\ic\geq c_0$ on a ball $B_r(x_0)$, with
$c_0,r>0$, and that $f_\fc$ is continuous at $x_0$ with
$f_\fc(x_0)>0$; by translation invariance we may take $x_0=0$. Write
$Q_\gd(0,\cdot)=Q^{\rm in}+Q^{\rm out}$, with
$Q^{\rm in}:=Q_\gd(0,\cdot)\ind_{B_r(0)}
\leq c_0^{-1}\sqrt{\lambda}R_\gd(0)f_\ic$. By linearity,
\begin{align*}
	\sfZ[f_\ic,\rho_\gd]
	\geq
	\frac{c_0}{\sqrt{\lambda}R_\gd(0)}
	\Big(Q_\gd-\sfZ[Q^{\rm out},\rho_\gd]\Big),
	\qquad
	\sfZ[Q^{\rm out},\rho_\gd]
	\leq
	\sqrt{\lambda}R_\gd(\sqrt{\lambda}r)\,\sfZ[1,\rho_\gd].
\end{align*}
By \eqref{e.pf.final.bound} with $S_{\rho_\gd}=c_\gd\lambda T$,
$\sfZ[1,\rho_\gd](T,f_\fc)$ is at most polynomial in $\lambda$ times
$e^{\lambda T}$, while the main term is of order $e^{\lambda T}/\lambda$
by \eqref{e.pf.2}. Since $R_\gd$ decays exponentially, the correction
is smaller by a factor exponentially small in $\sqrt{\lambda}\,r$, and
the rest of the argument of Section~\ref{r.sub.soliton} is unchanged.
Hence \eqref{e.phi0.upper.refined} holds, with $O(1)$ terms depending
on $c_0$, $r$ and $f_\fc$.

\paragraph{\it Third cumulant.}
Expanding the solution of \eqref{e.he} to second order in $\rho$
(Duhamel's formula), with $\hk_t:=e^{\frac t2\nabla^2}$ the heat
kernel,
\begin{align*}
	\sfZ[f_\ic,\rho](T,f_\fc)
	&=
	z_0+\int\d t\d x\,q_0p_0\rho
	\\
	&\quad+\iint_{s<t}\d t\d x\,\d s\d y\;
	p_0(t,x)\rho(t,x)\hk_{t-s}(x-y)\rho(s,y)q_0(s,y)
	+O(\rho^3).
\end{align*}
Inserting $\rho=ur_1+u^2r_2+O(u^3)$ into \eqref{e.psi0.var},
stationarity at order $u$ gives $r_1=-q_0p_0$, and the terms involving
$r_2$ cancel at order $u^3$. Hence
\begin{align}
	\psi_0(u)&=z_0u-\frac{A_2}{2}u^2+A_3u^3+O(u^4),
	\\
	A_3&:=\iint_{s<t}\d t\d x\,\d s\d y\;
	p_0(t,x)^2q_0(t,x)\hk_{t-s}(x-y)p_0(s,y)q_0(s,y)^2 . \label{e.var.A3}
\end{align}
Using the remark on higher cumulants in Section~\ref{s.sub.rate.typ}
and \eqref{e.psi.psi0}, the third cumulant of $H_\e$ is
$\Bk{H_\e^3}_\c=g_{\rm R}^2\big(6A_3/z_0^3-3A_2^2/z_0^4\big)+o(\beta_\e^4)$.
For $f_\ic=1$ and $f_\fc=\hk_\delta$ one has $z_0=1$ and
$p_0(t,\cdot)=\hk_{\delta+T-t}$, and Gaussian integration gives
\begin{align}
	A_3 \label{e.var.A3.closed}
	=
	\frac{1}{16\pi^2}\int_\delta^{T+\delta}\frac{\d w}{w}
	\log\frac{4(T+\delta)-w}{3w}
	=
	\frac{1}{16\pi^2}
	\Big[\frac{L_\delta^2}{2}+L_\delta\log\frac43
	-\mathrm{Li}_2\big(\tfrac14\big)
	+\mathrm{Li}_2\Big(\frac{\delta}{4(T+\delta)}\Big)\Big],
\end{align}
while $A_2=L_\delta/4\pi$ by \eqref{e.typ.A2.heat}. This yields
\eqref{e.typ.k3}.
The closed form for $A_3$ was checked numerically against the double
integral.

\paragraph{\it Third cumulant of the smeared height.}
For \eqref{e.typ.k3.height}, write $h_{\e,1}=h^{(0)}+h^{(1)}+\dots$,
where $h^{(0)}$ solves the Edwards--Wilkinson equation
$\partial_th^{(0)}=\frac12\nabla^2h^{(0)}+\beta_\e\xi_\e$ with
$h^{(0)}(0,\cdot)=0$, and
$\partial_th^{(1)}=\frac12\nabla^2h^{(1)}+\frac12|\nabla h^{(0)}|^2$
(the deterministic shift does not affect cumulants of order $\geq2$).
Writing $X^{(i)}:=\int\d x\,\hk_\delta(x)h^{(i)}(T,x)$, the leading
contribution is
$\Bk{X_\e^3}_\c=3\Bk{X^{(0)}X^{(0)}X^{(1)}}_\c
=3\int_0^T\d t\int\d z\,p_0(t,z)\,|\nabla C(t,z)|^2$, where
$p_0(t,\cdot)=\hk_{\delta+T-t}$ and
$C(t,z):=\Bk{h^{(0)}(t,z)X^{(0)}}=\beta_\e^2\int_0^t\d s\,
\hk_{T+\delta+t-2s}(z)$ (up to the mollification). The Gaussian
integrals can be done explicitly and give, with $D:=T+\delta$,
\begin{align*}
	\Bk{X_\e^3}_\c
	\simeq
	\frac{3\beta_\e^4}{8\pi^2}\int_0^T\frac{\d t}{D-t}\,
	\log\frac{(3D+t)^2}{3(D+t)(3D-t)},
\end{align*}
which evaluates to \eqref{e.typ.k3.height}. This closed form was also
checked numerically against the space-time integral.

\section{Legendre structure and the upper tail}
\label{a.legendre}

In this appendix we explain why the generating function $\psi_0$ does
not directly capture the upper tail, and describe the expected
analytic structure, which parallels the one-dimensional weak-noise
theory. Only the first point below is proven; the rest is conditional
on the regularity assumptions stated.

\paragraph{\it Non-convexity in $Z$.}
Write $\tilde\phi_0(Z):=\phi_0(\log Z)$, and $Z_c:=e^{H_c}$. By
\eqref{e.phi0.upper.refined},
$\tilde\phi_0(Z)=c_\gd\log Z+O(\log\log Z)$ as $Z\to\infty$. A convex,
nondecreasing and nonconstant function on $[Z_c,\infty)$ grows at least
linearly, so $\tilde\phi_0$ is not convex on $[Z_c,\infty)$. On the
other hand, \eqref{e.legendre} and \eqref{e.phi0} are Legendre
transforms in $Z$, which only determine convex hulls. Moreover, the
soliton family of Section~\ref{r.sub.soliton} shows that the infimum
in \eqref{e.psi0.var} equals $-\infty$ for every $u<0$, consistently
with the power-law tail. Hence, taken literally, \eqref{e.phi0}
returns the convex hull of $\tilde\phi_0$, which misses the upper tail.

\paragraph{\it Two branches.}
Assume that $\phi_0$ is $C^2$ on $(H_c,\infty)$ and that
$\phi_0'(H)\to c_\gd$ as $H\to\infty$. By the Euler--Lagrange equations
of \eqref{e.phi0.var} (Section~\ref{s.sub.nls}), each $H$ corresponds
to the multiplier
\begin{align}
	\label{e.leg.u}
	u(H)=-\phi_0'(H)\,e^{-H},
\end{align}
with $u(H_c)=0$, $u(H)<0$ for $H>H_c$, and $u(H)\to0^-$ as
$H\to\infty$. Hence $u(H)$ reaches a minimum $u_c<0$ at some
$H_*>H_c$, where $u'(H_*)=0$, i.e.\ $\phi_0''(H_*)=\phi_0'(H_*)$; this
is an inflection point of $\tilde\phi_0$. If this inflection point is
unique, the map $u\mapsto H$ has two branches on $(u_c,0)$: the first
branch $H_c<H<H_*$, continuously connected to the typical value, and
the second branch $H>H_*$, on which the critical points of
$u\sfZ[f_\ic,\rho](T,f_\fc)+\frac12\int\d t\d x\,\rho^2$ are saddles.
Additional inflection points of $\tilde\phi_0$ would produce
further folds and branches; we expect the two-branch structure, as in
$d=1$, but cannot exclude more at this stage. 
Numerically, for $T/\delta=4$, we find a single fold, at
$u_c\simeq-2.16$, and the coefficients of $\psi_0$ confirm that it is
the singularity closest to the origin, with the exponent $3/2$; see
Appendix~\ref{a.numerics}.
Since $\psi_0'(u)=e^{H(u)}$, the first fold at $u_c$ is a branch point with
$\psi_0(u)-\psi_0(u_c)-\psi_0'(u_c)(u-u_c)\propto(u-u_c)^{3/2}$. On the
second branch, $ue^{H}=-\phi_0'(H)\to-c_\gd$, so that, as $u\to0^-$,
\begin{align}
	\label{e.leg.second}
	\psi_0^{\rm II}(u)
	=
	ue^{H(u)}+\phi_0(H(u))
	=
	c_\gd\log\frac{1}{|u|}+O\Big(\log\log\frac{1}{|u|}\Big).
\end{align}
The upper tail of $\phi_0$, and therefore of $\phi$ through
\eqref{e.psi.psi0}, is thus encoded in the continuation of $\psi_0$ to
its second sheet. Equivalently, it is captured directly by the
Legendre transform $\chi_0$ in $H$, \eqref{e.chi0}, whose domain is
bounded by $c_\gd$ irrespective of the above assumptions.

\begin{figure}[!htbp]
\centering
\includegraphics[width=\linewidth]{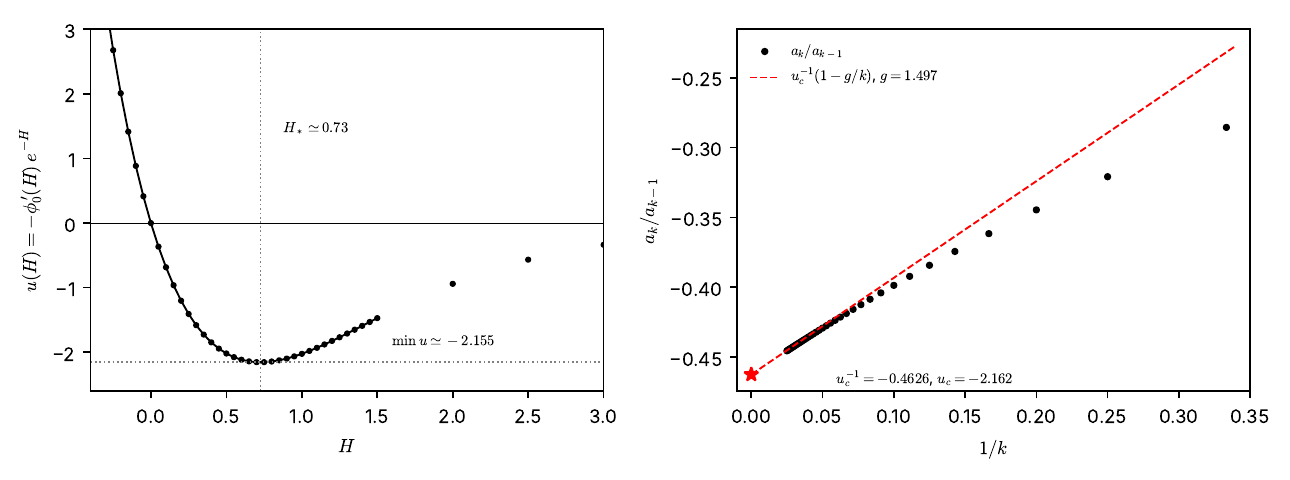}
\caption{Branch structure of $\psi_0$, for the same data as in
Figure~\ref{f.num.phi0}. Left: the multiplier
$u(H)=-\phi_0'(H)\,e^{-H}$, see \eqref{e.leg.u}. It vanishes at the
typical value $H_c=0$, is positive in the lower tail and negative in
the upper tail, where it reaches a single minimum
$u_c\simeq-2.155$ at $H_*\simeq0.73$ (dotted lines) and then tends to
$0^-$. The interval $(H_c,H_*)$ is the first branch and $H>H_*$ the
second branch of Appendix~\ref{a.legendre}. Right: ratio test on the
Taylor coefficients $a_k$ of $\psi_0'(u)=e^{H(u)}$, computed up to
$k=40$. The ratios $a_k/a_{k-1}$ extrapolate, as $1/k\to0$, to
$u_c^{-1}=-0.4626$ (star), i.e.\ $u_c=-2.162$; the dashed line is the fit
$u_c^{-1}(1-g/k)$, with $g=1.497$, consistent with a branch point of
order $3/2$. The two determinations of $u_c$ agree within the
discretization error.}
\label{f.num.branch}
\end{figure}

\paragraph{\it Location of the singularity.}
All tree diagrams have positive amplitudes (Section~\ref{s.sub.diagram}),
so that the Taylor coefficients of $v\mapsto-\psi_0(-v)$ in
\eqref{e.psi0} are nonnegative. By Pringsheim's theorem, if the radius
of convergence $R$ of \eqref{e.psi0} is finite, then $u=-R$ is a
singular point: the singularity closest to the origin lies on the
negative real axis. If moreover $\phi_0$ is analytic on $(H_c,H_*]$,
this singularity is the fold above, $R=|u_c|$, and the tree coefficients behave as $R^{-n}n^{-5/2}$ times $n!$, up to
a constant, where the exponent $5/2$ follows from the $3/2$
branch point by the standard transfer theorem for Taylor coefficients,
assuming that $u_c$ is the singularity of $\psi_0$ closest to the
origin. This can be tested numerically.

\paragraph{\it Comparison with $d=1$.}
The same structure is well established in the one-dimensional
weak-noise theory. For the droplet initial condition at short time,
the generating function is expressed through the polylogarithm
$\mathrm{Li}_{5/2}$, whose branch point is of the above
$(u-u_c)^{3/2}$ type, and the $\frac43H^{3/2}$ upper tail is obtained
on the second sheet \cite{ledoussal2016exact}; the analogue of
\eqref{e.leg.second} is then $\frac43(\log\frac{1}{|u|})^{3/2}$.
See \cite{krajenbrink2017exact,krajenbrink2021inverse,krajenbrink2022inverse}
for other initial conditions. In $d=1$ the exact solutions guarantee
this analytic structure; in $d=2$ it is expected but not established.

\paragraph{\it What may differ in $d=2$.}
First, uniqueness of the inflection point $H_*$ is not known; several
inflection points would produce additional branches, or a first-order
transition where two families of critical points of
\eqref{e.phi0.var} exchange global minimality. Second, dynamical phase
transitions associated with spontaneous symmetry breaking of the
optimal history occur in $d=1$ for some initial conditions
\cite{janas2016dynamical,smith2022exact,hartmann2021observing}, but not
for the flat one \cite{smith2018exact}; in \cite{smith2022exact} the
transition is related to the non-convexity of a large-deviation
function, as here. In $d=2$ they cannot be excluded in general: if, for
instance, $f_\fc$ vanishes near the origin and is positive on an
annulus, the optimal control is radially symmetric near $H_c$ (it is
$-uq_0p_0+O(u^2)$), while at large $H$ it should concentrate as a
Townes soliton at a point of the annulus, so that we expect rotational
symmetry to be broken at some finite $H$, with a non-analyticity of
$\phi_0$. For test functions peaked at a single point, such as
$\hk_\delta$, no such mechanism is apparent. Third, the second branch
near $u=0^-$ consists of concentrating, nearly Townes-like solutions of
the $L^2$-critical NLS; the positive solution of \eqref{e.nls.stat} is
unique up to translations \cite{kwong1989uniqueness}, but the
existence of minimizers of \eqref{e.phi0.var} is not established. In
numerical studies the second branch should be followed by continuation
in $H$ at fixed constraint, rather than in $u$.

\section{Two-dimensional boson droplets and the moment threshold}
\label{a.bosons}

\paragraph{\it Dictionary.}
By \eqref{e.deltabose},
$\Bk{Z_{T,\e}(f_\fc|f_\ic)^n}=\bk{f_\fc^{\otimes n}|e^{-T\ham_\e}|f_\ic^{\otimes n}}$,
where $\ham_\e$ is the Hamiltonian \eqref{e.deltabose.ham} of $n$
bosons with kinetic energy $\frac12p^2$ and pair interaction
$-\beta_\e^2\delta_\e$. In second-quantized form this is
$\int\frac12|\nabla\phi|^2-\frac{\beta_\e^2}{2}\int\phi^{\dagger2}\phi^2$
(for $\e\to0$), i.e.\ the model of \cite{rajeev1999condensation} with
coupling $g_{\rm Raj}=\beta_\e^2/2$ (not to be confused with our running
coupling $g_{\rm R}$). Let $-\mu^2=-t_\times^{-1}$ denote the two-body
ground-state energy, with $t_\times$ the crossover time
\eqref{e.intro.tx} (see Section~\ref{s.sub.diagram}), and $E_n$ the $n$-body ground-state energy. For the
SHF, the two-body propagator is \eqref{e.jfn.laplace}, whose pole gives
$\mu^2=e^\theta$. In the subcritical regime, the relative-coordinate
operator $-\nabla^2_\r-\beta_\e^2\delta_\e$ (cf.\ \eqref{e.uv.int})
has a single bound state with $\mu^2\asymp\e^{-2}e^{-4\pi/\beta_\e^2}
=\e^{4\pi/\beta_0^2-2}$, up to a multiplicative constant.

\paragraph{\it Rajeev's variational principle.}
In \cite{rajeev1999bound,rajeev1999condensation} the renormalized
$n$-body problem is reformulated in terms of a cutoff-independent
``principal operator'', and a mean-field ansatz (all bosons in the
same orbital) gives, for large $n$,
\begin{align}
	\label{e.rajeev}
	E_n\simeq-\mu^2\,\frac{e^{2\pi n/\xi}}{n}\,C_1,
	\qquad
	\xi=\inf_{v}\frac{\int\d x\,|v|^2\int\d x\,\frac12|\nabla v|^2}
	{\int\d x\,|v|^4},
\end{align}
see \cite[Eqs.~(32)--(35)]{rajeev1999condensation}, with an unspecified
constant $C_1$. As we point out here, the sharp Gagliardo--Nirenberg
inequality \eqref{e.gn.townes} identifies this variational constant:
$\xi=c_\gd/2=2.9252\ldots$, the infimum being attained by the Townes
profile. Within this mean-field approximation, one thus obtains
\begin{align}
	\label{e.boson.growth}
	\log|E_n|=\log\mu^2+\frac{4\pi}{c_\gd}\,n+O(\log n),
	\qquad
	e^{4\pi/c_\gd}=8.5672\ldots,
\end{align}
in agreement with the ratio $|E_{n+1}|/|E_n|\to8.567$ obtained by
Hammer and Son from the running coupling \cite{hammer2004universal}.
We note that the numerical value $\xi\approx12$ quoted in
\cite{rajeev1999condensation}, which would give
$|E_n|\propto e^{\pi n/6}$, appears to be incorrect: the infimum in
\eqref{e.rajeev} equals $N_c/4=c_\gd/2\approx2.925$, where
$N_c=\int\d x\,Q^2\approx11.70$ is the Townes mass of the solution of
$\nabla^2Q-Q+Q^3=0$, by the Pohozaev identities $\int|\nabla Q|^2=N_c$
and $\int Q^4=2N_c$. The quoted value coincides with $N_c$ itself,
which suggests a numerical slip. With the correct value, Rajeev's
variational principle reproduces the law of Hammer and Son. A product trial state
provides an upper bound on the lowest eigenvalue of the principal
operator, hence a lower bound on $|E_n|$; Hammer and Son argue that the
mean-field rate is asymptotically exact as $n\to\infty$.

Very recently, Li and Wang \cite{li2026near}
revisited this problem within the rigorous
construction of the renormalized delta Bose gas
of Gu, Quastel and Tsai \cite{gu2021moments}.
They expressed the ground-state energy exactly in terms of the bottom
of the spectrum of a principal operator
\cite[Theorem~2.5]{li2026near}, showed that its mean-field
approximation is governed by the same Townes constant,
$E_{n,\theta}^{\rm MF}/n\to-1/c_\gd$
\cite[Theorem~11.5]{li2026near}, and proved the bounds
$\exp(cn)\leq |E_n|\leq\exp(Cn\log n)$,
with positive constants depending on $\theta$.
The leading order of \eqref{e.boson.growth},
$\log|E_n|=\log\mu^2+(4\pi/c_\gd)\,n+o(n)$, has since been proved by
Frank and Seiringer \cite{frank2026large}: their rate $8\pi/a_*$,
where $a_*\approx11.70$ is the sharp Gagliardo--Nirenberg constant in
their normalization, equals $4\pi/c_\gd$ since $a_*=N_c=2c_\gd$.
This confirms the value $\xi=c_\gd/2$ identified above.

\paragraph{\it Threshold in the subcritical regime.}
As in Section~\ref{r.sub.bosons}, we take the moment order proportional
to the large-deviation speed $\beta_\e^{-2}$,
$n=s/\beta_\e^2=s\log\e^{-1}/\beta_0^2$ with $s$ of order one, so that
$s$ is the variable conjugate to $H$ in \eqref{e.moments.ld}.
Combining the two-body binding energy
$\mu^2=t_\times^{-1}\asymp\e^{-2}e^{-4\pi/\beta_\e^2}=\e^{4\pi/\beta_0^2-2}$, with \eqref{e.boson.growth},
\begin{align}
	\label{e.boson.sub}
	\log|E_n|
	=
	\frac{4\pi\log\e^{-1}}{\beta_0^2}
	\Big[\frac{s}{c_\gd}-\Big(1-\frac{\beta_0^2}{2\pi}\Big)\Big]
	+o(\log\e^{-1}).
\end{align}
Hence $|E_n|$ vanishes as a positive power of $\e$ for $s<s_c$, and
diverges as a negative power of $\e$ for $s>s_c$, with
$s_c=(1-\beta_0^2/2\pi)c_\gd$ as in Section~\ref{r.sub.bosons}. 
Since the bound state contributes $T|E_n|$ to
$\log\Bk{Z_{T,\e}(f_\fc|f_\ic)^n}$, this contribution is negligible
compared with the large-deviation scale
$\beta_\e^{-2}\asymp\log\e^{-1}$ for $s<s_c$, while for $s>s_c$ it
dominates and grows faster than any power of $\log\e^{-1}$. This is
exactly the threshold obtained from the tree theory in
\eqref{e.moments.ld}. Moreover, the size $|E_n|^{-1/2}$ of the droplet
remains large compared with $\e$ as long as $s<c_\gd$, which includes
$s=s_c$; this is the boson counterpart of the upper boundary of
\eqref{e.upper.tail.domain}. Using \eqref{e.boson.growth}, which is
derived (and proved at leading order \cite{frank2026large})
for fixed $\mu$ as $n\to\infty$, with $n$ of order
$\log\e^{-1}$, is a heuristic step.

\paragraph{\it Threshold in the weak-disorder SHF regime, $\theta\to-\infty$.}
With $\mu^2=e^\theta$ and moment order proportional to the
large-deviation speed, $n=s|\theta|/4\pi$, \eqref{e.boson.growth}
gives $|E_n|=\exp\{|\theta|(s/c_\gd-1)+o(|\theta|)\}$, so that the
bound states become relevant at speed $|\theta|/4\pi$ exactly at
$s=c_\gd$, in agreement with the slope of
$\phi_\shf=\phi_0$ in \eqref{psipsi0}. For a general value of $\xi$ in \eqref{e.rajeev} the threshold would
be at $s=2\xi$, so that the value $\xi\approx12$ quoted in
\cite{rajeev1999condensation} would place it at $s\approx24$, in
contradiction with the proven upper tail, $s=c_\gd\approx5.85$.

\paragraph{\it SHF at fixed $\theta$, high moments.}
For fixed $\theta$ and $n\to\infty$, \eqref{e.boson.growth} suggests
\begin{align}
	\label{e.shf.moments.fixed}
	\log\log\Bk{\calZ^\theta_T(f_\fc|f_\ic)^n}
	=
	\theta+\log T+\frac{4\pi}{c_\gd}\,n+O(\log n),
\end{align}
consistently with \cite{ganguly2025sharp}, where it is proved that the
moments of the SHF at fixed $\theta$ grow at least doubly
exponentially, $\Bk{(\calZ^\theta_t)^n}\geq\exp(\exp(cn))$ for some
constant $c>0$ and large $n$; our formula \eqref{e.shf.moments.fixed} predicts the
value $c=4\pi/c_\gd$ of the rate. It is also noted in
\cite{ganguly2025sharp} that $\theta$ is effectively shifted to
$\theta+\log t$, as in \eqref{e.shf.moments.fixed}.
A Legendre transform of \eqref{e.shf.moments.fixed} suggests the upper
tail
\begin{align}
	\label{e.shf.tail.fixed}
	\log\Pr\big[\calZ^\theta_T(f_\fc|f_\ic)>z\big]
	\simeq
	-\frac{c_\gd}{4\pi}\,\log z\,
	\big(\log\log z-\theta-\log T+O(1)\big),
	\qquad z\to\infty.
\end{align}
Indeed, writing $\Pr[\calZ>z]=e^{-F(\log z)}$, Laplace's method makes
$n\mapsto\log\Bk{\calZ^n}$ the Legendre transform of $F$; since the
moments are doubly exponential, the dominant order at level $z$ grows
only as $n\simeq(c_\gd/4\pi)\log\log z$, which produces the factor
$\log\log z$. The tail \eqref{e.shf.tail.fixed} is thus faster than any
power law but slower than log-normal. For $|\theta|\gg\log\log z$ it
reduces to the power law $z^{-c_\gd|\theta|/4\pi}$ implied by
$\phi_\shf=\phi_0$ and \eqref{e.phi0.upper}, so that
\eqref{e.shf.tail.fixed} describes the crossover between the
weak-disorder regime and fixed $\theta$. Since
moments growing this fast need not determine the distribution,
\eqref{e.shf.tail.fixed} is heuristic. 

These predictions can be compared with rigorous results. For
the SHF at fixed $\theta$, \cite[Theorem~1.2]{ganguly2025sharp} proves
$\Bk{(\calZ^\theta_1(\varphi))^h}\geq\exp(\exp(c_0h))$ with an absolute
constant $c_0$, and \cite[Theorem~1.4]{ganguly2025sharp} gives
upper-tail bounds of the form $\exp(-\log z\,(\log\log z)^{1+o(1)})$
and $\exp(-\Omega(1)\log z\,(\log\log z)^{1/2})$; a matching upper
moment bound would yield the form $\exp(-\Omega(1)\log z\log\log z)$
\cite[Remark~1.5]{ganguly2025sharp}.

Li and Wang \cite{li2026near} also
substantially improved the rigorous upper bounds
for fixed $\theta$. They established
\begin{align}
  \log\log\Bk{
    \calZ^\theta_T(f_\fc|f_\ic)^n
  }
  \leq C n\log n+O(1),
\end{align}
for fixed $T\geq1$ and suitable nonnegative
test functions, improving the previous
upper bound of order $n^2$ \cite{gu2021moments}.
They also obtained the upper-tail estimate
\begin{align}
  \log\Pr\big[
    \calZ^\theta_T(f_\fc|f_\ic)>z
  \big]
  \leq
  -c\,\frac{\log z\,\log\log z}
           {\log\log\log z},
\end{align}
for fixed $T\geq1$ and sufficiently large $z$,
under the hypotheses of their Theorem~2.3.
This is consistent with the leading
$\log z\,\log\log z$ dependence predicted
in \eqref{e.shf.tail.fixed}, up to a
$\log\log\log z$ correction in the bound.
Their results do not determine the coefficient
$c_\gd/(4\pi)$ predicted here.

Our predictions
\eqref{e.shf.moments.fixed}--\eqref{e.shf.tail.fixed} are consistent
with the rigorous bounds and identify the constants, $4\pi/c_\gd\approx2.148$
and $c_\gd/4\pi\approx0.466$; the double-exponential growth was
anticipated in \cite{rajeev1999condensation}, whose value of $\xi$
would give the rate $2\pi/\xi\approx0.52$ instead. In the subcritical
regime, the same bound-state argument predicts that the moments of the
point-to-plane partition function, which are log-normal up to orders
of order $(\log N)^{1/2}$ \cite{cosco2025high}, start to grow much
faster beyond $q_c=(1-\hat\beta^2)\,c_\gd\log N/(4\pi\hat\beta^2)$, with
$\hat\beta^2=\beta_0^2/2\pi$ and $N\asymp\e^{-2}$, consistently with
the order $\log N$ of the threshold found in \cite{cosco2023moments}.
Further rigorous results on moments of the SHE and of directed
polymers in the subcritical and quasi-critical regimes can be found in
\cite{cosco2024moments}, and for the SHF on shrinking balls in
\cite{liu2025moments}.

\section{Renormalization-group interpretation}
\label{a.rg}

This appendix gives a renormalization-group (RG) reading of our
results and of some known rigorous results on the two-dimensional KPZ
height. It is a physics derivation, based on RG-improved perturbation
theory. Its main tool is the Callan--Symanzik equation
\eqref{e.rg.cs} below, which expresses that physical quantities do not
depend on the choice of the ultraviolet cutoff, provided the bare
coupling is adjusted accordingly, and which we solve with the one-loop
flow; see \cite{cardy1996scaling,tauber2014critical} for introductions
and \cite{peskin1995introduction,callan1970broken,symanzik1970small}
for the general framework. For the two-dimensional delta interaction as
a simple example of a marginally relevant coupling and of dimensional
transmutation, see \cite{jackiw1991delta}. We compare the outcome with
rigorous results, and state the resulting predictions.

\paragraph{\it Running coupling.}
In a bubble chain, each bubble has a duration $s$, the time between two
successive interactions of the same pair, and contributes the weight
$\beta_\e^2\,\d s/(4\pi s)$ for $s\gg\e^2$, the return density of the
relative coordinate; see \eqref{e.uv.int}. Let $g_{\rm R}(t)$ denote the
resummed vertex weight of the chains of total duration at most $t$, so
that $t$ acts as an infrared cutoff and $\e^2$ as the ultraviolet one:
$g_{\rm R}(t):=4\pi\int_0^t\d s\,\jfn_\e(s)$, with $\jfn_\e$ the chain
weight given by \eqref{e.jfn.e} for the value of $\beta_\e$ of the
regime considered, or its limit $\jfn^\theta$ for the SHF. At
leading-logarithmic accuracy, the durations can be bounded individually
by $t$; each bubble then gives $(\beta_\e^2/4\pi)\log(t/\e^2)$, and
summing the geometric chain as in \eqref{e.geo} gives, in the
subcritical regime, the leading-logarithmic coupling
\begin{align}
\label{e.rg.gR.sub}
\tilde g_{\rm R}(t)
=
\frac{\beta_\e^2}{1-(\beta_\e^2/4\pi)\log(t/\e^2)},
\qquad
g_{\rm R}(t)=\tilde g_{\rm R}(t)\big(1+O(\tilde g_{\rm R}(t))\big),
\end{align}
the correction coming from the joint bound on the time-ordered
durations and from the short-time form of the bubbles; its first term
depends on the regularization, and for the one of
Section~\ref{s.shf} the difference $g_{\rm R}-\tilde g_{\rm R}$ is only
of order $\tilde g_{\rm R}^3$ (consistently with \eqref{e.rg.flow.4}
below). For the SHF, the exact treatment of the time convolution in
Laplace variables gives, by \eqref{e.jfn.e}--\eqref{e.jfn},
\begin{align}
\label{e.rg.gR.shf}
g_{\rm R}(t)
&=
4\pi J_\theta(t),
\qquad
J_\theta(t)
:=
\int_0^t\d s\,\jfn^\theta(s)
=
\int_0^\infty\d u\,\frac{t^ue^{\theta u}}{\Gamma(u+1)},
\nonumber\\
J_\theta(t)
&=
\frac{1}{\log(t_\times/t)-\gamma}
+O\Big(\frac{1}{\log^3(t_\times/t)}\Big),
\qquad
t_\times=e^{-\theta},
\end{align}
with $\gamma$ the Euler--Mascheroni constant; see \eqref{e.lt.J.exp}
for the next orders. Both couplings, $\tilde g_{\rm R}$ and
$g_{\rm R}$, obey the one-loop flow
\begin{align}
\label{e.rg.flow}
\frac{\d g_{\rm R}}{\d\log t}
=
\frac{g_{\rm R}^2}{4\pi}
\qquad\Longleftrightarrow\qquad
\frac{\d g_{\rm R}}{\d\log r}
=
\frac{g_{\rm R}^2}{2\pi},
\end{align}
up to corrections a priori of order $g_{\rm R}^3$, where in the second
form $r=\sqrt t$ is a length; the factor $2$ comes from
$\log t=2\log r$. For $\tilde g_{\rm R}$ there is no correction and 
\eqref{e.rg.flow} is exact. For
$g_{\rm R}$ the term of order $g_{\rm R}^3$ vanishes, and the first
correction is of order $g_{\rm R}^4$; for the SHF, \eqref{e.lt.J.exp}
gives
\begin{align}
\label{e.rg.flow.4}
\frac{\d g_{\rm R}}{\d\log t}
=
\frac{g_{\rm R}^2}{4\pi}
-\frac{\pi^2}{6}\,\frac{g_{\rm R}^4}{(4\pi)^3}
+O(g_{\rm R}^5).
\end{align}
Only the coefficients of order $g_{\rm R}^2$ and $g_{\rm R}^3$ are
independent of the choice of coupling, up to its
normalization;\footnote{\label{fn.coupling}Write a flow as
$\d g/\d l=b_0g^2+b_1g^3+O(g^4)$, with $l$ the logarithm of the scale.
Under a change of coupling $g'=g+cg^2+O(g^3)$,
$\d g'/\d l=(1+2cg)(b_0g^2+b_1g^3)+O(g^4)=b_0g'^2+b_1g'^3+O(g'^4)$,
since $g^2=g'^2-2cg'^3+O(g'^4)$: $b_0$ and $b_1$ are unchanged, while
the higher coefficients depend on the choice of coupling; rescalings
$g'=ag$, or the use of a length instead of a time, only change their
normalization. The vanishing of $b_1$ has a direct consequence.
Integrating the flow from $g=g_0$ at the microscopic scale, the
crossover, where $g$ becomes of order one, is reached at
$l_\times=1/(b_0g_0)+(b_1/b_0^2)\log g_0+O(1)$. Since $g_0=\beta_\e^2$ is
of order $1/\log(1/\e)$, a nonzero $b_1$ would produce a correction of
order $\log\log(1/\e)$ to $\log(t_\times/\e^2)$, hence to $\theta$.
Since $b_1=0$, $\log(t_\times/\e^2)=4\pi/\beta_\e^2+O(1)$, whichever
coupling is used.} for instance, $4\pi/(\log(t_\times/t)-\gamma)$, the
leading form of \eqref{e.rg.gR.shf}, obeys \eqref{e.rg.flow} exactly.
We nevertheless keep the definition of $g_{\rm R}$ as the weight of the
chains, since with it the exact variance \eqref{e.lt.var} and the RG
form \eqref{e.rg.var.a} of the variance of the height are written
directly in terms of $g_{\rm R}$, while all the properties of the flow
used below are independent of the choice of coupling.

The flow \eqref{e.rg.flow} is the one-loop flow of a marginally
relevant coupling: $g_{\rm R}$ grows with $t$ and becomes of order one
at the crossover time $t_\times$ of \eqref{e.intro.tx}, equal to
$e^{-\theta}$ for the SHF and to $\e^2e^{4\pi/\beta_\e^2}$ in the
subcritical regime, where the one-loop solution $\tilde g_{\rm R}$
diverges. For $t\ll t_\times$ the coupling is weak and the fluctuations
are of Edwards--Wilkinson type, while for $t\gg t_\times$ disorder
dominates; for the KPZ height this is the strong-coupling regime, and
for the directed polymer the disorder-dominated regime, beyond the
pinning length in the language of vortex lines. The exact $g_{\rm R}$
remains finite at $t_\times$, and grows beyond it as $e^{t/t_\times}$
for the SHF: $t_\times^{-1}$ is the binding energy of the two-replica
bound state (Section~\ref{s.sub.diagram} and
Appendix~\ref{a.bosons}), given for the SHF by the pole of
\eqref{e.jfn.laplace}. In particular, the resummed vertex weight
\eqref{e.geo} is $\tilde g_{\rm R}(1)$, with lengths measured in the
units used in \eqref{e.beta}, hence $g_{\rm R}(1)$ up to relative
corrections of order $\beta_\e^2$; for the SHF,
$g_{\rm R}(1)=4\pi/(|\theta|-\gamma)+O(|\theta|^{-3})$, which reduces to
the weight $4\pi/|\theta|$ of \eqref{e.shf.cumulant} at leading order.
At any fixed macroscopic observation time $T$,
$g_{\rm R}(T)=g_{\rm R}(1)\,[1+O(g_{\rm R}(1)\log T)]$, so that the
resummed vertex weight $g_{\rm R}$ of the main text, i.e.\
$g_{\rm R}(1)$ at this accuracy, is the effective coupling at the
observation scale, independently of $T$ at leading order as
$g_{\rm R}(1)\to0$, i.e.\ as $\e\to0$ in the subcritical regime and as
$\theta\to-\infty$ for the SHF, at fixed $T$.

\paragraph{\it Physical and mathematical scalings.}
This picture clarifies the relation between the physical and the
mathematical perspectives. Physically, $\e$ and the bare coupling
$\beta_\e^2$ are fixed, and increasing the observation time $T$ one
passes through the Edwards--Wilkinson regime $T\ll t_\times$, the
crossover $T\sim t_\times$, and the strong-coupling regime
$T\gg t_\times$. The mathematical scalings instead keep $T$ fixed as
$\e\to0$, and zoom in on a window of this flow. Along the flow, scales
are naturally compared logarithmically. Taking as ``RG time'' the
logarithm $\log(t/\e^2)$ of the ratio of the time scale to the
microscopic one, the crossover is reached at $\log(t_\times/\e^2)$, and
the position of the observation time along the flow is the
dimensionless fraction
\begin{align}
\label{e.rg.fraction}
\omega(T)
:=
\frac{\log(T/\e^2)}{\log(t_\times/\e^2)}
=
\frac{\beta_\e^2}{4\pi}\log\frac{T}{\e^2},
\end{align}
which equals $0$ at the microscopic scale and tends to $1$ at the
crossover. Under the subcritical scaling \eqref{e.beta},
$\omega(T)\to\beta_0^2/2\pi<1$ for $T$ of order one: the observation
time sits at a fixed fraction of the logarithmic distance to the
crossover. In absolute terms $T/t_\times=\e^{4\pi/\beta_0^2-2}\to0$, so
one is always on the weak-coupling side, but the coupling at the
observation scale, $\tilde g_{\rm R}(T)=\beta_\e^2/(1-\omega(T))$, keeps
the memory of the flow through the factor $(1-\beta_0^2/2\pi)^{-1}$.
The critical scaling \eqref{e.beta.critical} corresponds to
$\omega(T)\to1$, tuned so that $\log(t_\times/T)=-\theta-\log T$ remains
finite: the observation time sits at the crossover, and the
weak-disorder limit $\theta\to-\infty$ moves it back towards the
weak-coupling side. The relevant parameter is then
$\theta+\log T=-\log(t_\times/T)$, consistently with the scaling
covariance of the SHF \cite{caravenna2023critical}. In both cases the
speed of the large deviations is the logarithmic distance to the
crossover, as stated in \eqref{e.rg.speed}; in the subcritical regime
this follows from
$1/\tilde g_{\rm R}(T)=1/\beta_\e^2-\log(T/\e^2)/4\pi
=\log(t_\times/T)/4\pi$. Neither scaling reaches the strong-coupling
regime $T\gg t_\times$, which would require supercritical couplings,
for which no continuum limit is known; whether the SHF approaches the
strong-coupling regime as $\theta\to+\infty$ is, to our knowledge, not
established.

\paragraph{\it Status of the flow.}
For observables of $Z$ only the two-body problem renormalizes, through
the chains of bubbles, so that the flow is known exactly; its form
depends on the choice of coupling. If the coupling is defined in Laplace
variables, through the Laplace transform of the chain weight,
$g_{\rm T}(\mu):=4\pi\int_0^\infty\d t\,e^{-\mu t}\jfn^\theta(t)
=4\pi/(\log\mu-\theta)$, see \eqref{e.jfn.laplace}, then
$\mu\,\d g_{\rm T}/\d\mu=-g_{\rm T}^2/4\pi$ holds exactly, to all
orders. Here $\mu$ is minus the energy of the relative motion of two
replicas, and $g_{\rm T}$ is their exact two-body $T$-matrix at that
energy, whose pole at $\mu=e^\theta=t_\times^{-1}$ is the bound state.
At $\mu=1/t$, $g_{\rm T}=4\pi/\log(t_\times/t)$, and \eqref{e.lt.J.exp}
gives $g_{\rm R}(t)=g_{\rm T}+\gamma g_{\rm T}^2/4\pi+O(g_{\rm T}^3)$:
the two couplings differ by a change of coupling, which is why the flow
\eqref{e.rg.flow.4} of $g_{\rm R}$ has a term of order $g_{\rm R}^4$.
The same flow, in the form $\Delta(l)=\Delta(0)/(1-\Delta(0)\,l/2\pi)$
for the disorder strength of directed lines in $2+1$ dimensions, was
obtained by summing ladder graphs in
\cite[Eq.~(4.12)]{nelson1990correlations}; in the Cole--Hopf formulation
of the KPZ equation, the fact that the coupling is renormalized only by
the chains of bubbles, so that the $\beta$-function is exactly one-loop
with minimal subtraction, was shown in \cite{wiese1998perturbation}.

For the KPZ height $h=\log Z$, solution of
$\partial_th=\frac12\nabla^2h+\frac12|\nabla h|^2+\beta_\e\xi_\e$ (up
to a deterministic shift), the parameters of
\eqref{e.intro.kpz.general} are $\nu=1/2$, $\lambda=1$ and
$2D=\beta_\e^2$; at the microscopic scale, this gives exactly
$2D=\beta_\e^2=\tilde g_{\rm R}(\e^2)=g_{\rm KPZ}/4=g_{\rm M}/8$, with
$g_{\rm KPZ}$ and $g_{\rm M}$ the combinations of bare parameters of
\eqref{e.intro.g.general} and \eqref{e.intro.meerson.g}; 
In the dynamic RG of the height
\cite{kardar1986dynamic,frey1994two}, $\lambda$ does not run, by
Galilean invariance, and in $d=2$ the one-loop correction to $\nu$
vanishes, so that at one loop only the noise strength runs, as
$\d(2D)/\d\log r=(2D)^2/2\pi$. This is the flow \eqref{e.rg.flow} of
the vertex of $Z$, with the same initial condition, so that at one loop
$2D(r)=\tilde g_{\rm R}(r^2)$: the running noise of the height is the
running vertex of $Z$. Beyond one loop, the height and $Z$ are described by different
perturbative expansions, since $h=\log Z$ is a nonlinear function of
$Z$, and the diagrams of the height theory are considerably more
involved \cite{frey1994two}. Nevertheless, its two-loop
$\beta$-function has no cubic term in $d=2$
\cite[Eq.~(3.64)]{frey1994two} (the cubic term in
\cite[Eq.~(3.48)]{frey1994two} is due to a misprint, as noted in
\cite[Remark~1.7]{berger2026critical}), in agreement with
\eqref{e.rg.flow.4}. This agreement would follow from the invariance
of the first two coefficients (footnote~\ref{fn.coupling}) if the
running noise strength $2D(r)$ and $g_{\rm R}(r^2)$ were related by an
analytic change of coupling, $2D(r)=g_{\rm R}(r^2)+O(g_{\rm R}(r^2)^2)$,
as is plausible since both are expansions in the same bare coupling
$\beta_\e^2$; we are not aware of a proof of this relation. In the
notation of \cite{frey1994two} the coupling is $g_{\rm FT}=2D/2\pi$.

\paragraph{\it RG-improved Edwards--Wilkinson theory.}
Consider a correlation function of the height at macroscopic
separations, such as the covariance
$C(z,t;\e,g):=\mathrm{Cov}\big(h_{\e,1}(t,x),h_{\e,1}(t,x+z)\big)$ at
time $t$ of the heights at two points a distance $|z|\gg\e$ apart,
with flat initial data (by translation invariance it does not depend
on $x$), which has no ultraviolet divergence. 
It depends on the cutoff
$\e$ and on the bare coupling $g=\beta_\e^2$, but physical
quantities must not depend on the choice of cutoff provided the bare
coupling is adjusted accordingly. At one loop, keeping
$\tilde g_{\rm R}(r^2)$ of \eqref{e.rg.gR.sub} fixed at any macroscopic
scale $r$, i.e.\ $1/g-(1/2\pi)\log(r/\e)$ fixed, requires
$\d g/\d\log\e=g^2/2\pi$. Since, at this order, the coefficients of
$\nabla^2h$ and $|\nabla h|^2$ do not run and $h$ has no field
renormalization, this gives the Callan--Symanzik equation
\begin{align}
	\label{e.rg.cs}
	\Big[\e\,\frac{\partial}{\partial\e}
	+\frac{g^2}{2\pi}\,\frac{\partial}{\partial g}\Big]
	C(z,t;\e,g)
	=0 .
\end{align}
Solving it by characteristics moves $(\e,g)$ to
$(r,\tilde g_{\rm R}(r^2))$
for any intermediate scale $r$; choosing $r$ of the order of the scale
probed removes the large logarithms, and expresses $C$, up to relative
corrections of order $g_{\rm R}$, through the Edwards--Wilkinson
expression in which the noise strength at wavelength $r$ is replaced
by $D(r)$. For the
flat initial condition, the Edwards--Wilkinson equal-time variance at
time $t$ is
$2D\int\d^2k\,(2\pi)^{-2}(1-e^{-k^2t})/k^2$.
Writing $s=1/k^2$ for the time scale
of the mode of wavevector $k$, the modes with $\e^2\ll s\ll t$
contribute, at logarithmic accuracy, $(2D/4\pi)\int\d s/s$. Replacing
$2D$ by its running value at the scale of each mode,
$2D(\sqrt s)\simeq g_{\rm R}(s)$, each logarithmic shell of time scales
contributes
\begin{align}
	\label{e.rg.shell}
	\d\,\mathrm{Var}\,h
	=
	\frac{g_{\rm R}(s)}{4\pi}\,\d\log s,
	\qquad
	\e^2\ll s\ll t ,
\end{align}
and fluctuations at scales $\sqrt s<|z|$ do not contribute to the
covariance at separation $z$. For the KPZ equation in $d=2$, this RG-improved description, including
the running noise strength and the resulting exponentially slow
crossover from logarithmic to power-law roughening, was obtained from
the one-loop flow in \cite{tang1990multicritical,nattermann1992kinetic}.

\paragraph{\it Comparison with rigorous results.}
In the subcritical regime, integrating \eqref{e.rg.shell} with the
leading-logarithmic coupling \eqref{e.rg.gR.sub} from $s=\e^2$ to $s=1$
gives the variance of the height at a point at time $T=1$,
\begin{align*}
\mathrm{Var}\,h_{\e,1}(1,x)
\simeq
\int_{\e^2}^1\frac{\tilde g_{\rm R}(s)}{4\pi}\,\d\log s
=
-\log\Big(1-\frac{\beta_\e^2}{4\pi}\log\e^{-2}\Big)
=
\log\frac{1}{1-\beta_0^2/2\pi}
=
\sigma_{\beta_0}^2,
\end{align*}
as $\e\to0$, in agreement with the variance in \eqref{e.kpz.pointwise}.
In fact, \eqref{e.rg.shell} is precisely the multi-scale representation
of \cite[Remark~2.9]{caravenna2017universality}, in which $\log Z$ is a
sum of independent Gaussian contributions from all scales, with
variance $\hat\beta^2\,\d\tau/(1-\hat\beta^2\tau)$ for
$\tau=\log(\sqrt s/\e)/\log\e^{-1}$ and $\hat\beta^2=\beta_0^2/2\pi$. In
the subcritical limit all corrections to \eqref{e.rg.shell} vanish,
since $g_{\rm R}(s)=O(1/\log\e^{-1})$ at all scales, which explains why
the one-loop computation reproduces an exact result. For a separation
$|z|$ of order one, the same integral from $s=|z|^2$ to $s=t$ gives
$(g_{\rm R}/4\pi)\log(t/|z|^2)$ to leading order, with
$g_{\rm R}=\beta_\e^2/(1-\beta_0^2/2\pi)$: this is the
Edwards--Wilkinson covariance with the effective noise strength
\eqref{e.kpz.effective.noise} \cite{caravenna2020two}. For the SHF,
\eqref{e.rg.gR.shf} gives
$g_{\rm R}(s)/4\pi\simeq1/(\log(1/s)-\theta-\gamma)$, and for the
logarithm of the SHF mollified at the scale $\sqrt\delta$, 
i.e.\
the observable $H_{\theta,\delta}(x)$ of \eqref{e.shf.kpz.height} with
$f_\ic=1$ (since $\calZ^\theta$ is a measure, the logarithm can only be
taken after mollification, and the variance of $H_{\theta,\delta}$
coincides at leading order with that of a linearly smeared height, see
Section~\ref{s.sub.kpz}),
\begin{align}
\label{e.rg.loglog}
\mathrm{Var}\,H_{\theta,\delta}(x)
\simeq
\int_{\delta}^{T}\frac{\d\log s}{\log(1/s)-\theta-\gamma}
=
\log\frac{\log(1/\delta)-\theta-\gamma}{\log(1/T)-\theta-\gamma}
\simeq\log\log\frac1{\delta},
\end{align}
as $\delta\to0$, with mean $\Bk{H_{\theta,\delta}(x)}\simeq
-\frac12\mathrm{Var}\,H_{\theta,\delta}(x)$ at the same order, since
$\Bk{\calZ^\theta_T(\hk_\delta^{(x)}|1)}=1$. The divergence
$\log\log(1/\delta)$ with coefficient one, and the mean
$-\frac12\log\log(1/\delta)$, agree with
\cite[Theorem~1.4]{berger2026critical}; see also \cite{gu2026log}. This
holds at fixed $\theta$, although $g_{\rm R}$ is of order one at
macroscopic scales: since $g_{\rm R}(s)\simeq4\pi/\log(1/s)\to0$ as
$s\to0$, the SHF is asymptotically free at short scales, and the
divergent part of the variance comes from scales where the RG-improved
theory is exact.

\paragraph{\it Predictions.}
The same argument gives the covariance kernel of the Critical 2d KPZ
Process, $K^\theta_T(z):=\lim_{\delta\to0}\mathrm{Cov}\big(
H_{\theta,\delta}(x),H_{\theta,\delta}(x+z)\big)$ for $z\neq0$, with
$H_{\theta,\delta}$ as in \eqref{e.shf.kpz.height} and $f_\ic=1$: only
the shells with $\sqrt s\gtrsim|z|$ contribute, and integrating
\eqref{e.rg.shell} from $s=|z|^2$ to $s=T$ gives, near the diagonal,
\begin{align}
\label{e.rg.kernel}
K^\theta_T(z)
\simeq
\log\frac{\log(1/|z|^2)-\theta-\gamma}{\log(1/T)-\theta-\gamma},
\qquad
|z|^2\ll T,\quad \theta+\log T\ll -1,
\end{align}
This is consistent with the $\log\log(1/|z|)$ behavior of
\cite[Eq.~(1.25)]{berger2026critical}, and specifies its dependence on
$\theta$ and $T$. Moreover, at tree level the $n$-th cumulant of $H$
involves $n-1$ resummed vertices, see \eqref{e.cumulant}; RG
improvement thus suggests that the cumulants of order $n\geq3$ of
$H_{\theta,\delta}(x)$ behave as $\int c_n\,g_{\rm R}(s)^{n-1}\d\log s$,
which converges at small $s$. Hence only the variance diverges as
$\delta\to0$, while the cumulants of order $\geq3$ remain bounded,
consistently with the Gaussian limit of
\cite[Theorem~1.4]{berger2026critical} after normalization by
$(\log\log(1/\delta))^{1/2}$, and with the non-Gaussianity of the limiting field itself, without this
normalization \cite[Theorem~1.6]{berger2026critical}, which in this
picture comes from the bounded cumulants of order $\geq3$, generated at
macroscopic scales, where $g_{\rm R}=O(1)$.

\paragraph{\it Stationary state.}
The same argument applies to the stationary state of the phase
increments in a finite system, which is the setting of the polariton
experiments discussed in Section~\ref{s.outlook}. It is the
RG-improved Edwards--Wilkinson description of the stationary state,
below the exponentially large crossover length, which underlies the
logarithmic-to-power-law crossover predicted in
\cite{tang1990multicritical} and analyzed in detail in
\cite{nattermann1992kinetic}. In the physical variables of
\eqref{e.intro.kpz.general}, with $\Lambda$ the ultraviolet momentum
cutoff ($\Lambda\sim1/\e$ in the notation used above; for the
condensate, it is set by the healing length), the one-loop running
coupling is
$g_{\rm KPZ}(r)=g_{\rm KPZ}/[1-(g_{\rm KPZ}/8\pi)\log(r\Lambda)]$, which
diverges at $\ell_\times$ of \eqref{e.out.lx}. (In terms of the running
vertex of $Z$, $g_{\rm KPZ}(r)=4\tilde g_{\rm R}(r^2)$ with
$\e=1/\Lambda$, by \eqref{e.rg.gR.sub} and $g_{\rm KPZ}=4\beta_\e^2$.)

With $a_s=D/(2\pi\nu)$, in the Edwards--Wilkinson stationary state each
logarithmic shell of length scales $\ell$, between $1/\Lambda$ and the
scale probed, contributes $2a_s\,\d\log\ell$ to the variance
$C_{\varphi\varphi}$ of the phase increment, see Section~\ref{s.outlook}. At one loop, only $D$
runs, so that $a_s$ is replaced in each shell by its running value,
\begin{align}
\label{e.rg.phase.shell}
\d C_{\varphi\varphi}
=
2a_s\,\frac{g_{\rm KPZ}(\ell)}{g_{\rm KPZ}}\,\d\log\ell .
\end{align}
In the Gaussian approximation $g^{(1)}\simeq e^{-C_{\varphi\varphi}/2}$,
integrating the shells, and using $g_{\rm KPZ}/8\pi=1/\log(\ell_\times\Lambda)$,
gives
\begin{align}
\label{e.rg.g1}
g^{(1)}(\Delta r,0)
\simeq
\Big[1-\frac{\log(\Delta r\Lambda)}{\log(\ell_\times\Lambda)}\Big]^{8\pi a_s/g_{\rm KPZ}},
\qquad
g^{(1)}(0,\Delta t)
\simeq
\Big[1-\frac{u}{\log(\ell_\times\Lambda)}\Big]^{8\pi a_s/g_{\rm KPZ}},
\end{align}
with $u=\log(\Lambda\sqrt{\nu\Delta t})$, since for time increments the
modes are cut off at the scale $\sqrt{\nu\Delta t}$. As
$g_{\rm KPZ}\to0$ at fixed $\Delta r$, writing $L=\log(\Delta r\Lambda)$,
$g^{(1)}(\Delta r,0)=(1-g_{\rm KPZ}L/8\pi)^{8\pi a_s/g_{\rm KPZ}}\to
e^{-a_sL}$: these reduce to the Edwards--Wilkinson power laws
$(\Delta r\Lambda)^{-a_s}$ and $(\Lambda\sqrt{\nu\Delta t})^{-a_s}$;
the exponent
$8\pi a_s/g_{\rm KPZ}=4\nu^2/\lambda^2$ is fixed, and the only further
parameter is $\ell_\times$, up to $O(1)$ constants inside the
logarithms. The local exponent \eqref{e.out.as} follows. Corrections
of relative order $g_{\rm KPZ}$ without logarithmic enhancement, the
non-Gaussian cumulants, vortices and finite-size effects are neglected.

\paragraph{\it Accuracy and first correction.}
Since the $\beta$-function has no cubic term, \eqref{e.rg.loglog} and
\eqref{e.rg.kernel} hold at next-to-leading logarithmic accuracy
without modification: a cubic term would have produced corrections of
order $\log\log/\log^2$ in $g_{\rm R}$, hence $\log\log\log$ terms in
the variance and a $\log\log$ shift of $\theta$
(footnote~\ref{fn.coupling}). The remaining corrections, the finite
one-loop corrections to each shell and the two-loop running of the
coefficient of $\nabla^2h$, are of the form
$\int g_{\rm R}(s)^2\d\log s=4\pi\,\Delta g_{\rm R}$ by
\eqref{e.rg.flow}, i.e.\ of order $g_{\rm R}$ at the outermost scale.
We have computed this correction for the observable
$H_{\theta,\delta}(0)$ of \eqref{e.shf.kpz.height}, with $f_\ic=1$. To
second order in $1/|\theta|$,
$\mathrm{Var}\,H_{\theta,\delta}(0)=\kappa_2-\kappa_3+\frac52\kappa_2^2$,
where $\kappa_n$ are the cumulants of $\calZ^\theta_T(\hk_\delta|1)$;
$\kappa_2$ is given exactly by \eqref{e.lt.var} in
Appendix~\ref{a.largetheta}, and $\kappa_3$ at this order by the tree
value $6A_3(4\pi/|\theta|)^2$, with $A_3$ as in \eqref{e.var.A3}. The terms
of order $L_\delta^2/\theta^2$ combine into
$-\frac12L_\delta^2/\theta^2$, as required by the RG form, which
provides a nontrivial check. Matching the remaining terms gives
\begin{align}
\label{e.rg.var.a}
\mathrm{Var}\,H_{\theta,\delta}(0)
=
\log\frac{J_\theta(T+\delta)}{J_\theta(\delta)}
+a\,\big[J_\theta(T+\delta)-J_\theta(\delta)\big]
+O(J_\theta^2),
\qquad
a=-6\log\frac43,
\end{align}
with $J_\theta$ as in \eqref{e.rg.gR.shf}. The constant $a$ refers to
the definition $g_{\rm R}=4\pi J_\theta$ of the running coupling. If
instead the running coupling is taken of the one-loop form
$4\pi/(\log(t_\times/t)-c)$ for some constant $c$, then $a$ changes, and
only the combination $c+a=\gamma-6\log\frac43$ is independent of this
choice; $g_{\rm R}=4\pi J_\theta$ corresponds to $c=\gamma$, by
\eqref{e.rg.gR.shf}. As $\delta\to0$ at fixed $\theta$,
$J_\theta(\delta)\simeq1/(\log(1/\delta)-\theta-\gamma)\to0$, only
logarithmically, by \eqref{e.rg.gR.shf}, and the correction reduces to
$a\,J_\theta(T+\delta)$, valid for $\theta+\log T\ll-1$. At fixed
$\theta$ and $T$, the $O(1)$ constant in the variance comes from
macroscopic scales, where $g_{\rm R}=O(1)$, and is non-perturbative.

\section{Systematic large-\texorpdfstring{$|\theta|$}{|theta|} expansion of the weak-disorder SHF}
\label{a.largetheta}

In Section~\ref{s.shf.ld} the large deviations of $\calZ^\theta$ were
obtained at leading order as $\theta\to-\infty$, by replacing the
renormalized propagator by $(4\pi/|\theta|)\delta_0(t)$, see
\eqref{e.shf.cumulant}. Here we describe the structure of the
corrections. Two mechanisms contribute at the next order: loops other
than bubbles, which are suppressed by a factor $4\pi/|\theta|$ each,
and the finite duration of the renormalized propagator, which encodes
the running of the coupling of Remark~\ref{r.shf.rg}.

\paragraph{\it Exact variance.}
Take $f_\ic=1$ and $f_\fc=\hk_\delta$. The second cumulant involves a
single renormalized propagator, see \eqref{e.shf.cumulant}: the two
particles meet at a time $s$, stay bound until time $t$, with weight
$4\pi\jfn^\theta(t-s)$ while their center of mass diffuses, and then
separate. Integrating over $s$ and over the position of the center of
mass gives the exact formula
\begin{align}
\label{e.lt.var}
\Bk{\calZ^\theta_T(\hk_\delta|1)^2}_\c
=
\int_0^T\d t\,\frac{J_\theta(t)}{T+\delta-t}
=
\frac{1}{4\pi}\int_0^T\d t\,\frac{g_{\rm R}(t)}{T+\delta-t},
\end{align}
with $J_\theta$ and $g_{\rm R}$ as in \eqref{e.rg.gR.shf}: the vertex
at time $t$ carries the running coupling at its age $t$.

To expand \eqref{e.lt.var} at large $|\theta|$, we write the integral
representation of $J_\theta$ in \eqref{e.rg.gR.shf} as
$J_\theta(t)=\int_0^\infty\d u\,e^{-\Lambda u}/\Gamma(1+u)$,
with $\Lambda=\log(t_\times/t)=-\theta-\log t$. Expanding the entire
function $1/\Gamma(1+u)=1+\gamma u+(\gamma^2/2-\pi^2/12)u^2+\dots$ and
integrating term by term gives the asymptotic expansion
\begin{align}
\label{e.lt.J.exp}
J_\theta(t)=\frac1\Lambda+\frac{\gamma}{\Lambda^2}
+\frac{\gamma^2-\pi^2/6}{\Lambda^3}+O(\Lambda^{-4})
=\frac{1}{\Lambda-\gamma}-\frac{\pi^2}{6\Lambda^3}+O(\Lambda^{-4}),
\end{align}
so that the running coupling $4\pi/(\log(t_\times/t)-\gamma)$ is
accurate up to relative corrections of order $\Lambda^{-2}$. Since
$\Lambda\ge|\theta|-\log T$ on $(0,T]$, this expansion is uniform in
time, and can be inserted in \eqref{e.lt.var} and integrated term by
term; the term $-\pi^2/6\Lambda^3$ contributes only at order
$|\theta|^{-3}$. Expanding further $1/(\Lambda-\gamma)$ in powers of
$1/|\theta|$ produces powers of $\log t$, whose integrals against
$1/(D-t)$, with $D:=T+\delta$, give dilogarithms. With
$L_\delta=\log(D/\delta)$, one finds
\begin{align}
\label{e.lt.var.exp}
\Bk{\calZ^\theta_T(\hk_\delta|1)^2}_\c
=
\frac{L_\delta}{|\theta|-\log D-\gamma}
+\frac{\mathrm{Li}_2(\delta/D)-\pi^2/6}{\theta^2}
+O(|\theta|^{-3}),
\end{align}
which we have checked against a direct numerical evaluation of
\eqref{e.lt.var}: for $T=1$, $\delta=1/4$, the difference behaves as
$-2.55/|\theta|^3$ for $\theta$ between $-10$ and $-80$. The leading
correction is absorbed by evaluating the coupling at the macroscopic
scale, $4\pi/|\theta|\to4\pi/(|\theta|-\log D-\gamma)$, while the second
term is a genuine finite correction. The exact formula \eqref{e.lt.var}
is the specialization to flat initial data and a heat-kernel test
function of the second-moment formula of the SHF
\cite{caravenna2019moments,caravenna2023critical}; its leading term
agrees with the weak-disorder fluctuations of \cite{caravenna2025quasi},
while, to our knowledge, the expansion \eqref{e.lt.var.exp}
beyond leading order is new.

\paragraph{\it Structure of the first correction to the rate function.}

At leading order, the speed $|\theta|/4\pi$ of
Section~\ref{s.shf.ld} is the inverse of the vertex weight
$4\pi/|\theta|$. As the variance \eqref{e.lt.var.exp} shows, the first
correction is absorbed by replacing this weight by the running coupling
at a macroscopic time scale $\tau$ of the observable,
$g_{\rm R}(\tau)=4\pi J_\theta(\tau)\simeq4\pi/(\log(t_\times/\tau)-\gamma)$
by \eqref{e.lt.J.exp}; for the variance, $\tau=D=T+\delta$. 
Any choice
of $\tau$ of order $T$ changes the inverse coupling
$4\pi/g_{\rm R}(\tau)$ only by a constant, and we take $\tau=T$, i.e.\ $g_{\rm R}(T)\simeq4\pi/\Lambda_{\rm eff}$ with
$\Lambda_{\rm eff}=\log(t_\times/T)-\gamma$: the large deviations then
proceed at speed $1/g_{\rm R}(T)$, as anticipated in
Remark~\ref{r.shf.rg}, and the remaining corrections are of order one.
Accordingly, we expect
\begin{align}
	\label{e.lt.ldp}
	\log\Pr\big[\calZ^\theta_T(f_\fc|f_\ic)=e^{H}\big]
	=
	-\frac{\Lambda_{\rm eff}}{4\pi}\,\phi_0(H)-\phi_1(H)+o(1),
	\qquad
	\Lambda_{\rm eff}:=|\theta|-\log T-\gamma,
\end{align}
where $\Pr$ denotes the probability density of
$H=\log\calZ^\theta_T(f_\fc|f_\ic)$, up to an additive constant
independent of $H$ fixed by normalization; for the density of
$\calZ^\theta_T(f_\fc|f_\ic)$ itself, $\phi_1(H)$ is replaced by
$\phi_1(H)+H$.

Here $\phi_1=\phi_1^{\rm nl}+\phi_1^{\rm loop}$ collects these
remaining corrections. Both concern the renormalized propagator of
Section~\ref{s.shf}, i.e.\ the sum of the bubble chain describing a
bound pair during a time $\tau$, whose center of mass diffuses freely
and whose weight is $4\pi\jfn^\theta(\tau)$, see \eqref{e.jfn.laplace}.
At leading order this weight acts as an instantaneous vertex,
$(4\pi/|\theta|)\delta_0(\tau)$; $\phi_1^{\rm nl}$ comes from its
non-locality, i.e.\ the finite duration of the bound pair, and
$\phi_1^{\rm loop}$ from diagrams containing loops other than bubbles.
The definition of $\Lambda_{\rm eff}$ is thus a convention up to a
constant, as the variance, which involves $\log D$ instead of $\log T$,
illustrates: changing it by $a$ shifts $\phi_1$ by $-a\,\phi_0/4\pi$.

To compute $\phi_1^{\rm nl}$, we expand the weight $4\pi\jfn^\theta(\tau)$
around the instantaneous vertex
$(4\pi/\Lambda_{\rm eff})\delta_0(\tau)$.
Since $\log z-\theta=\Lambda_{\rm eff}+\log(zT)+\gamma$,
its Laplace transform \eqref{e.jfn.laplace} reads
$1/(\log z-\theta)=1/\Lambda_{\rm eff}-(\log(zT)+\gamma)/\Lambda_{\rm eff}^2
+O(\Lambda_{\rm eff}^{-3})$. The Laplace transform of the
plus-distribution $(1/\tau)_+^{[T]}$ defined below being
$-\log(zT)-\gamma$, inverting the Laplace transform gives
\begin{align*}
	4\pi\jfn^\theta(\tau)
	=
	\frac{4\pi}{\Lambda_{\rm eff}}\,\delta_0(\tau)
	+\frac{4\pi}{\Lambda_{\rm eff}^2}
	\Big(\frac1\tau\Big)_{\!+}^{[T]}
	+O(\Lambda_{\rm eff}^{-3}),
\end{align*}
where $(1/\tau)_+^{[T]}$ is the plus-distribution defined by
\begin{align*}
	\int_0^\infty\d\tau\,\Big(\frac1\tau\Big)_{\!+}^{[T]}\varphi(\tau)
	:=
	\int_0^T\d\tau\,\frac{\varphi(\tau)-\varphi(0)}{\tau}
	+\int_T^\infty\d\tau\,\frac{\varphi(\tau)}{\tau}.
\end{align*}
Resumming the diagrams which are trees of renormalized propagators
leads to a tree action of the form \eqref{e.action}, in which the local
interaction is replaced by the non-local term
\be 
-\frac12\iint\d s\,\d t\iint\d x\,\d y\,\hatsfZ(t,x)^2\,
4\pi\jfn^\theta(t-s)\,\hk_{(t-s)/2}(x-y)\,\sfZ(s,y)^2 :
\ee two lines
entering through $\sfZ(s,y)^2$ form at $(s,y)$ a bound state, whose
center of mass diffuses until it separates at $(t,x)$ into two lines
entering through $\hatsfZ(t,x)^2$. In the expansion of
$4\pi\jfn^\theta$, the $\delta_0$ term gives back the local interaction,
hence the first term of \eqref{e.lt.ldp}, while the plus-distribution
term is a bilocal interaction of relative order $1/\Lambda_{\rm eff}$,
i.e.\ a correction of order one. By the envelope theorem, it can be
evaluated at the saddle point $(P_H,Q_H)$ of the local tree action,
Section~\ref{s.sub.nls}, which gives
\begin{align}
	\label{e.lt.phi1nl}
	\phi_1^{\rm nl}(H)
	=
	-\frac{1}{8\pi}\int\!\!\int_{0<s<t<T}\d s\,\d t\,
	\Big(\frac{1}{t-s}\Big)_{\!+}^{[T]}
	\int\!\!\int\d x\,\d y\;
	P_H(t,x)^2\,\hk_{(t-s)/2}(x-y)\,Q_H(s,y)^2 .
\end{align}
Near the typical value, $P_H\simeq-u\,p_0$ and $Q_H\simeq q_0=1$, with
the free solutions $p_0$ and $q_0$ of \eqref{e.typ.qp}, and
\eqref{e.lt.phi1nl} gives
$\phi_1^{\rm nl}\simeq H^2\,\mathrm{Li}_2(T/D)/(2L_\delta^2)$. By the
reflection formula of the dilogarithm, this reproduces exactly the
order-one term of $H^2/2\Bk{\calZ^\theta_T(\hk_\delta|1)^2}_\c$ given by
\eqref{e.lt.var.exp}, including the term $L_\delta\log(D/T)$ which
accounts for the different scales, $\log T$ and $\log D$, in
$\Lambda_{\rm eff}$ and in \eqref{e.lt.var.exp}; at this order
$\phi_1^{\rm loop}$ does not contribute.

The second contribution, $\phi_1^{\rm loop}$, comes from the Gaussian
fluctuations around the saddle point,
$\phi_1^{\rm loop}(H)=\frac12\log\det_{\rm ren}
\big[\sigma''(P_H,Q_H)/\sigma''(P_0,Q_0)\big]$, where $\sigma''$ is the
second variation of the action \eqref{e.action}. The normalization by
the typical saddle point $(P_0,Q_0)=(0,q_0)$, i.e.\ $u=0$, removes the
contributions independent of $H$, including the ultraviolet divergences
of free propagation, so that $\phi_1^{\rm loop}(H_c)=0$, where $H_c$
is the typical value of the tree theory, at which $\phi_0$ vanishes; the subscript indicates that the logarithmically
divergent two-propagator (bubble) contribution, which depends on $H$,
is also removed, since it is already included in the running coupling. In
diagrammatic terms, $\phi_1^{\rm loop}$ collects the diagrams with one
loop other than a bubble. Its evaluation requires the solution of the
linearized NLS problem around the saddle; in radial geometry this is a
well-defined numerical problem, which we leave for future work.

\paragraph{\it Third cumulant.}
At order $|\theta|^{-3}$, the third cumulant receives two
contributions: the tree diagrams evaluated with the full kernel
$4\pi\jfn^\theta$, and the diagrams with three renormalized vertices,
i.e.\ with one loop which is not a bubble. For three particles there
are twelve such sequences of pair interactions, all with the same
weight, $12(4\pi/|\theta|)^3I_3$, where, with $D=T+\delta$,
\begin{align*}
	I_3=\int_{0<\tau_1<\tau_2<\tau_3<T}
	\frac{\d\tau_1\d\tau_2\d\tau_3}
	{4\pi(\tau_3-\tau_1)\,4\pi(D-\tau_3)\,
	2\pi\big(D-\tau_2+\frac{D-\tau_3}2+v\big)},
\end{align*}
with $v=(\tau_3+\tau_2-2\tau_1)(\tau_3-\tau_2)/[2(\tau_3-\tau_1)]$.
For $f_\ic=1$, $f_\fc=\hk_\delta$, $T=1$, $\delta=1/4$, we find
numerically
\begin{align}
	\label{e.lt.k3}
	\Bk{\calZ^\theta_T(\hk_\delta|1)^3}_\c
	=
	\frac{6A_3\,(4\pi)^2}{\Lambda_{\rm eff}^2}
	+\frac{C_{\rm nl}+C_{\rm loop}}{|\theta|^3}
	+O(|\theta|^{-4}),
	\qquad
	\Lambda_{\rm eff}=|\theta|-\log T-\gamma,
\end{align}
with $A_3$ as in \eqref{e.var.A3}, $C_{\rm nl}\simeq-23.8$, obtained
by evaluating numerically the tree diagrams with the exact weight
$4\pi\jfn^\theta$ for $\theta$ between $-20$ and $-160$ and extracting
the coefficient of $\Lambda_{\rm eff}^{-3}$, and
$C_{\rm loop}=12(4\pi)^3I_3\simeq26.16$ from the one-loop diagrams, with
$I_3$ evaluated numerically. The structure of this expansion is thus analytic, and only the two
coefficients $C_{\rm nl}$ and $C_{\rm loop}$ are evaluated numerically;
both could in principle be obtained in closed form.
The two corrections nearly cancel, $C_{\rm nl}+C_{\rm
loop}\simeq2.4$, and the leading term with the running coupling
$4\pi/\Lambda_{\rm eff}$ is accurate to about $1\%$ already at
$|\theta|=20$. As a check of this numerical evaluation, the same computation with the
exact weight replaced by the instantaneous vertex
$(4\pi/|\theta|)\delta_0$ reproduces the closed form
\eqref{e.var.A3.closed} of $A_3$ to machine precision.

\section{Symmetries, conservation laws and the structure of optimal histories}
\label{a.structure}

This appendix derives the identities stated in Section~\ref{s.sub.sym}
and uses them to describe the optimal upper-tail history. The
derivations are formal: they assume that $P$ and its derivatives decay
fast enough at infinity for integrations by parts, which holds since
$P(T,\cdot)=-uf_\fc$, while $Q$ may tend to a constant. We write the
NLS system \eqref{e.nls} as
$\partial_tQ=\frac12\nabla^2Q+PQ^2$,
$\partial_tP=-\frac12\nabla^2P-QP^2$, and set
\begin{align*}
	\rho=PQ,
	\qquad
	J=P\nabla Q-Q\nabla P,
	\qquad
	M(t)=\int\d x\,|x|^2\rho(t,x).
\end{align*}

\subsection{Conservation laws and the virial identity}

\paragraph{\it Mass and momentum.} The equations give
$\partial_t\rho=\frac12(P\nabla^2Q-Q\nabla^2P)=\frac12\nabla\cdot J$,
so that $\int\d x\,\rho$ is conserved; by \eqref{e.mass.slope} it equals
$\phi_0'(H)$. In $\partial_tJ$, the cubic terms combine into
$\nabla(P^2Q^2)$, and the linear ones,
$\frac12(P\nabla\nabla^2Q+Q\nabla\nabla^2P-\nabla^2P\,\nabla Q
-\nabla^2Q\,\nabla P)$, form a divergence; hence $\int\d x\,J$ is
conserved, and the centre $\int\d x\,x\rho$ moves linearly in time.

\paragraph{\it Energy.} For $E$ defined in \eqref{e.sym.E}, an
integration by parts and the equations give
\begin{align*}
	\frac{\d E}{\d t}
	&=\int\d x\,\Big[\partial_tP\Big(-\frac12\nabla^2Q-PQ^2\Big)
	+\partial_tQ\Big(-\frac12\nabla^2P-QP^2\Big)\Big]
	\\
	&=\int\d x\,\big[-\partial_tP\,\partial_tQ+\partial_tQ\,\partial_tP\big]
	=0 .
\end{align*}
For the stationary soliton \eqref{e.soliton}, the Pohozaev identities
$\int|\nabla R_\gd|^2=\int R_\gd^4=2c_\gd$ give $E=0$.

\paragraph{\it Virial identity.} The continuity equation gives
$M'=\frac12\int\d x\,|x|^2\nabla\cdot J=-\int\d x\,x\cdot J$.
Differentiating once more, the cubic terms contribute
$-\int\d x\,x\cdot\nabla(P^2Q^2)=d\int\d x\,P^2Q^2$, and the linear ones,
after integration by parts and use of the bilinear Pohozaev identity
$\int\d x\,[(x\cdot\nabla P)\nabla^2Q+(x\cdot\nabla Q)\nabla^2P]
=(d-2)\int\d x\,\nabla P\cdot\nabla Q$, contribute
$-2\int\d x\,\nabla P\cdot\nabla Q$. Thus, in dimension $d$,
\begin{align*}
	M''=-2\int\d x\,\nabla P\cdot\nabla Q+d\int\d x\,P^2Q^2 .
\end{align*}
Only for $d=2$ is the right-hand side proportional to the conserved
energy, $M''=-4E$, which gives \eqref{e.sym.virial}: \emph{for any
solution of \eqref{e.nls}, and in particular for the optimal control,
the second moment is an exact parabola in time.} This holds for every
$H$, in both tails.

\subsection{The Appell transformation and the invariant $I$}

\paragraph{\it Origin.} For the linear heat equation
$\partial_tu=\frac12\nabla^2u$ in dimension $d$, the classical Appell
transformation \cite{appell1892equation},
\begin{align*}
	\tilde u(t,x)=\frac{e^{-c|x|^2/(2(1+ct))}}{(1+ct)^{d/2}}\,
	u\Big(\frac{t}{1+ct},\frac{x}{1+ct}\Big),
\end{align*}
maps solutions to solutions. It combines a reparametrization of time
by the M\"obius map $t\mapsto s=t/(1+ct)$, a rescaling of space,
$y=x/(1+ct)$, and a Gaussian factor; together with time translations
and dilations it generates the group of space-time transformations of
the heat equation. For the controlled equation \eqref{e.he}, and for
the NLS system \eqref{e.nls}, the potential $\rho$ and the cubic
nonlinearity must transform consistently with the linear part, which,
as shown below, happens only for $d=2$. This is the counterpart of the
pseudo-conformal invariance of the cubic NLS in two dimensions
\cite{talanov1970focusing,sulem1999nonlinear}.

\paragraph{\it Precise statement.} Let $c\in\R$, and consider a time
interval on which $1+ct>0$. Let $\tilde\sfZ$ and $\tilde\rho$ be given
by \eqref{e.sym.appell}, i.e.\
\begin{align*}
	\tilde\sfZ(t,x)=\frac{e^{-c|x|^2/(2(1+ct))}}{1+ct}\,\sfZ(s,y),
	\qquad
	\tilde\rho(t,x)=\frac{\rho(s,y)}{(1+ct)^2},
	\qquad
	s=\frac{t}{1+ct},\quad y=\frac{x}{1+ct}.
\end{align*}
If $\sfZ$ solves \eqref{e.he} with control $\rho$ on $[0,T]$, with
initial data $f_\ic$, then $\tilde\sfZ$ solves \eqref{e.he} with control
$\tilde\rho$ on $[0,\tilde T]$, where $\tilde T=T/(1-cT)$ is the time
at which $s=T$ (this requires $cT<1$), with initial data
$\tilde\sfZ(0,x)=e^{-c|x|^2/2}f_\ic(x)$. At the final time,
$1+c\tilde T=1/(1-cT)$, and
\begin{align}
	\label{e.sym.appell.obs}
	\int\d x\,\tilde f_\fc(x)\,\tilde\sfZ(\tilde T,x)
	=\int\d x\,f_\fc(x)\,\sfZ(T,x),
	\qquad
	\tilde f_\fc(x)=\frac{e^{c|x|^2/(2(1+c\tilde T))}}{1+c\tilde T}\,
	f_\fc\Big(\frac{x}{1+c\tilde T}\Big):
\end{align}
the quantity constrained in \eqref{e.phi0.var} is the same for the two
problems. The cost is also the same,
$\int\d t\,\d x\,\tilde\rho^2=\int\d s\,\d y\,\rho^2$. Since the map
$\rho\mapsto\tilde\rho$ is a bijection between admissible controls, with
inverse given by the transformation with $-c$, the variational problems
\eqref{e.psi0.var}--\eqref{e.phi0.var} for the data $(f_\ic,f_\fc,T)$
and $(e^{-c|x|^2/2}f_\ic,\tilde f_\fc,\tilde T)$ have the same values:
$\phi_0$ and $\psi_0$ coincide.

In the NLS formulation, $Q=\sfZ$ transforms as $\tilde\sfZ$, and $P$ as
\begin{align*}
	\tilde P(t,x)=\frac{e^{+c|x|^2/(2(1+ct))}}{1+ct}\,P(s,y),
\end{align*}
with the inverse Gaussian factor, so that the product
$\tilde\rho=\tilde P\tilde Q$ carries no Gaussian factor, as in
\eqref{e.sym.appell}. The pair $(\tilde P,\tilde Q)$ solves
\eqref{e.nls}, and the final condition $P(T,\cdot)=-uf_\fc$ becomes
$\tilde P(\tilde T,\cdot)=-u\tilde f_\fc$, with the same multiplier $u$.

\paragraph{\it Verification.} A direct computation, using
$\partial_ts=(1+ct)^{-2}$ and $\nabla_x=(1+ct)^{-1}\nabla_y$, gives
\begin{align*}
	\Big(\partial_t-\frac12\nabla^2\Big)\tilde Q
	=\frac{e^{-c|x|^2/(2(1+ct))}}{(1+ct)^{3}}
	\Big[\Big(\partial_s-\frac12\nabla_y^2\Big)Q\Big](s,y),
	\qquad
	\tilde P\tilde Q^2=\frac{e^{-c|x|^2/(2(1+ct))}}{(1+ct)^{3}}\,(PQ^2)(s,y),
\end{align*}
and the analogous identities for $\tilde P$, with the opposite Gaussian
factor and $\partial_t$ replaced by $-\partial_t$. The equations
\eqref{e.nls} are therefore mapped onto themselves. In dimension $d$,
with the prefactor $(1+ct)^{-d/2}$ of the heat equation, the linear
terms would acquire $(1+ct)^{-d/2-2}$ and the cubic term
$(1+ct)^{-3d/2}$, which agree only for $d=2$. Similarly, the cost is
invariant because $\tilde\rho^2=(1+ct)^{-4}\rho^2$ and
$\d x\,\d t=(1+ct)^{d}(1+ct)^{2}\,\d y\,\d s=(1+ct)^4\,\d y\,\d s$ for
$d=2$. Finally, \eqref{e.sym.appell.obs} and the final condition for
$\tilde P$ follow from the definition of $\tilde f_\fc$, after the
change of variables $x=(1+c\tilde T)y$, in which the Gaussian factors
of $\tilde f_\fc$ and $\tilde\sfZ(\tilde T,\cdot)$ cancel.

\paragraph{\it The invariant $I$.} The transformation maps Gaussians to
Gaussians. For $f_\ic=e^{-a|x|^2/2}$ and $f_\fc=Ke^{-b|x|^2/2}$, the
transformed data are $\tilde f_\ic=e^{-a'|x|^2/2}$ and
$\tilde f_\fc=K'e^{-b'|x|^2/2}$, with $K'=K/(1+c\tilde T)=K(1-cT)$ and
\begin{align*}
a'=a+c,
\qquad
T'=\tilde T=\frac{T}{1-cT},
\qquad
b'=(1-cT)\,[\,b(1-cT)-c\,].
\end{align*}
Hence $1+a'T'=(1+aT)/(1-cT)$ and $1+b'T'=(1-cT)(1+bT)$, so that the
product $(1+aT)(1+bT)$, i.e.\ the invariant $I$ of \eqref{e.sym.I}, is
preserved. Dilations, $(a,b,T,K)\mapsto(\mu^2a,\mu^2b,T/\mu^2,\mu^2K)$,
preserve $aT$ and $bT$, hence $I$ as well. The two transformations
together act transitively on the Gaussian problems with a given value
of $I$, up to the prefactor $K$. The latter, and the transformations,
act on $H$ through the typical value
$H_c=\log\int\d x\,f_\fc\,e^{\frac T2\nabla^2}f_\ic
=\log[2\pi K/(a+b+abT)]$, i.e.\ the value of the constraint for
$\rho=0$. Since $\rho=0$ is mapped to $\tilde\rho=0$ and the constraint
is preserved, $H_c$ is invariant; explicitly, dilations multiply both
$K$ and $a+b+abT$ by $\mu^2$, and the Appell transformation gives
$K'=K(1-cT)$ and $a'+b'+a'b'T'=(1-cT)(a+b+abT)$. Moreover, multiplying
$f_\fc$ by a constant shifts $H$ and $H_c$ by the same amount. This
proves \eqref{e.sym.reduction}. For flat initial data, $a=0$, and the
heat-kernel test function $\hk_\delta$, $b=1/\delta$,
$K=1/(2\pi\delta)$, this gives $I=T/\delta$ and $H_c=0$, the dilation
invariance of Section~\ref{s.sub.sym}.

\paragraph{\it Exact Townes solutions with a time-dependent scale
parameter.} Applied to the stationary soliton \eqref{e.soliton} with
scale parameter $\lambda_0$, the transformation gives exact solutions of
\eqref{e.nls} with $\rho=\lambda(t)R_\gd(\sqrt{\lambda(t)}x)^2$ and
\begin{align}
\label{e.struct.appell.family}
\lambda(t)=\frac{\lambda_0}{(1+ct)^2},
\qquad\text{i.e.}\qquad
\lambda(t)^{-1/2}=\lambda_0^{-1/2}\,|1+ct| .
\end{align}
These are Townes profiles whose width $\lambda^{-1/2}$ shrinks linearly
to zero at $t=-1/c$ for $c<0$ (a collapse), or grows linearly for $c>0$,
with mass exactly $c_\gd$, and with $1/\lambda(t)$ a perfect square in
$t$. They serve as the reference family for the optimal upper-tail
history in Section~\ref{a.structure.upper} below. Their energy follows from \eqref{e.sym.virial}: since
$M(t)=c_\gd\langle y^2\rangle(1+ct)^2/\lambda_0$, one has
$E=-M''/4=-c^2c_\gd\langle y^2\rangle/2\lambda_0$, which vanishes only
for the stationary soliton, $c=0$, and is negative otherwise, as for
collapsing solutions of the critical NLS \cite{glassey1977blowing}.

\subsection{Time reversal and the symmetric frame}

\paragraph{\it Time reversal.} For any control,
$\int\d x\,f_\fc\sfZ[f_\ic,\rho](T,x)$ is the matrix element between
$f_\fc$ and $f_\ic$ of the propagator of
$\partial_t=\frac12\nabla^2+\rho(t,\cdot)$, whose generators are
self-adjoint. Exchanging $f_\ic$ and $f_\fc$ while reversing the
control, $\rho(t)\mapsto\rho(T-t)$, leaves it unchanged, and so is the
cost. Hence the problem with data $(f_\ic,f_\fc,T)$ is equivalent to
the one with $(f_\fc,f_\ic,T)$. When the two data are proportional
Gaussians with the same width, $a=b$, the problem is mapped to itself,
and if its optimal control is unique it is symmetric under time
reversal; in particular, it focuses at the midpoint of the interval.

\paragraph{\it The symmetric frame.} For general Gaussian data,
$a\ne b$, the Appell transformation can be used to reach such a
symmetric problem. By the transformation rules for $(a,b,T)$ given
above, the transformed problem has $1+a'T'=(1+aT)/(1-cT)$ and
$1+b'T'=(1-cT)(1+bT)$, whose product is $1+I$. The condition $a'=b'$
therefore reads
\begin{align*}
1+a'T'=1+b'T'=\sqrt{1+I}.
\end{align*}
For flat initial data, $a=0$, and $f_\fc=\hk_\delta$, $b=1/\delta$,
$I=T/\delta$, this gives $1/(1-cT)=\sqrt{1+I}$, i.e.
\begin{align*}
cT=1-\frac{1}{\sqrt{1+I}},
\qquad
T'=\frac{T}{1-cT}=T\sqrt{1+I},
\qquad
cT'=\frac{cT}{1-cT}=\sqrt{1+I}-1 .
\end{align*}
The transformed problem lives on $[0,T']$, and its optimal history
focuses at $t'=T'/2$.

\paragraph{\it Focusing time in the original frame.} The time of the
original problem is $s=t/(1+ct)$, see \eqref{e.sym.appell}, so that the
midpoint $t'=T'/2$ corresponds to
\begin{align*}
s=\frac{T'/2}{1+cT'/2}
=\frac{T\sqrt{1+I}/2}{1+(\sqrt{1+I}-1)/2},
\end{align*}
that is,
\begin{align}
\label{e.struct.tf}
t_f=T\,\frac{\sqrt{1+I}}{1+\sqrt{1+I}} .
\end{align}
It increases from $T/2$ for $I\to0$ to $T$ for $I\to\infty$: the
narrower the test function, the later the focus. Two remarks are in
order. First, the argument assumes that the optimal control is unique.
Second, the scale parameters in the two frames are related by
$\lambda(s)=(1+ct)^2\tilde\lambda(t)$, where $\tilde\lambda$ refers to
the symmetric frame, so that the maximum of $\lambda$ is the image of
the maximum of $\tilde\lambda$ only when the latter is sharp; hence
\eqref{e.struct.tf} is exact as $H\to\infty$, with corrections at
finite $H$. The same relation shows that the optimal history in the
original frame is the image of a time-symmetric one, which explains the
asymmetric shape of $\lambda(t)$ in Figure~\ref{f.num.spacetime}.

\subsection{Hamilton--Jacobi relation}

This relation is used in Section~\ref{s.sub.sym} to show that $E\le0$
for flat initial data, which makes the second moment $M(t)$ a convex
parabola and underlies the focusing of the optimal upper-tail history
(Section~\ref{r.sub.soliton}); it also identifies the limit of $E$ as
$H\to+\infty$ with $\partial_TB$, where $B$ is the constant in
\eqref{e.phi0.upper.conj}.

In the language of optimal control, \eqref{e.he} is the state equation
$\partial_t\sfZ=F(\sfZ,\rho)$, with $F(\sfZ,\rho)=\frac12\nabla^2\sfZ
+\rho\sfZ$. It is enforced by a Lagrange multiplier field, the costate
$p$, which here is $p=-P$, and the optimality conditions are those of
Pontryagin's minimum principle \cite{liberzon2012calculus}: the control
minimizes the Hamiltonian $\frac12\int\rho^2+\int p\,F(\sfZ,\rho)$,
which involves the right-hand side of the state equation but no time
derivative, and gives $\rho=-p\sfZ=PQ$; at the optimum this Hamiltonian
equals $E$. The problem being autonomous, the optimal cost depends on $T$ only
through the duration of the interval, and its derivative with respect
to this duration equals the optimal value of the Hamiltonian, which
gives \eqref{e.sym.hj}. This is the analogue of the Hamilton--Jacobi
relation between the classical action and the energy in mechanics.
Expanded order by order in $u$, the conservation laws, the virial
identity and \eqref{e.sym.hj} yield identities between the tree
integrals, which provide consistency checks of the tree coefficients.

\subsection{Structure of the optimal upper-tail history}
\label{a.structure.upper}

\paragraph{\it Townes profiles with a time-dependent scale parameter.}
Consider
\begin{align*}
Q(t,x)=A(t)\sqrt{\lambda(t)}\,R_\gd\big(\sqrt{\lambda(t)}\,x\big),
\qquad
\frac{A'(t)}{A(t)}=\lambda(t).
\end{align*}
The control which produces it through \eqref{e.he},
$\rho=(\partial_tQ-\frac12\nabla^2Q)/Q$, is, using
$\frac12\nabla^2R_\gd=R_\gd-R_\gd^3$ and writing
$y=\sqrt{\lambda(t)}\,x$,
\begin{align*}
\rho(t,x)=\lambda(t)R_\gd(y)^2+\frac{\lambda'(t)}{2\lambda(t)}
\Big(1+\frac{y\cdot\nabla R_\gd(y)}{R_\gd(y)}\Big).
\end{align*}
Its cost per unit time is, with $\d x=\d y/\lambda(t)$,
\begin{align*}
\frac12\int\d x\,\rho(t,x)^2
=\frac{\lambda(t)}2\int\d y\,R_\gd^4
+\frac{\lambda'(t)}{2\lambda(t)}\int\d y\,R_\gd^2
\Big(1+\frac{y\cdot\nabla R_\gd}{R_\gd}\Big)
+O\Big(\frac{\lambda'(t)^2}{\lambda(t)^3}\Big).
\end{align*}
The first term equals $c_\gd\lambda(t)$, by the Pohozaev identity
$\int R_\gd^4=2c_\gd$. The second, linear in $\lambda'(t)$, vanishes,
since $\int\d y\,R_\gd^2(1+y\cdot\nabla R_\gd/R_\gd)=\int R_\gd^2
+\frac12\int y\cdot\nabla(R_\gd^2)=0$ in $d=2$: dilations are a zero
mode of the $L^2$-critical problem. Hence, to leading order,
the cost of a Townes profile is $c_\gd\int\lambda\,\d t$ whatever the
function $\lambda(t)$, while $H\simeq\int\lambda\,\d t$. The stationary
choice $\lambda=H/T$ of the upper bound is only one member of this
family, and it pays the boundary cost $c_\gd\log(H/T)$ of
\eqref{e.phi0.upper.refined}, which comes from the emergence of the
core from the initial data and from its projection on $f_\fc$. The
optimal history uses the freedom in $\lambda(t)$ to reduce this cost:
the function $\lambda(t)$ is selected at subleading order.

\paragraph{\it Inner region.} Recall that the scale parameter
$\lambda(t)$ is an inverse squared length, the Townes core having width
$\lambda^{-1/2}$. At large $H$, the core becomes very narrow,
$\lambda T\gg1$, around a focusing time $t_f$, and in this region the
profile is a Townes profile. There the second moment is dominated by
the core, $M\simeq c_\gd\langle y^2\rangle/\lambda$, with
$\langle y^2\rangle=\int|y|^2R_\gd^2/\int R_\gd^2\simeq0.594$, and the
exact parabola \eqref{e.sym.virial} becomes the law
\eqref{e.upper.inner} for the squared width,
$1/\lambda(t)\simeq\alpha+\beta(t-t_f)^2$, with
\begin{align}
\label{e.struct.beta}
\beta=-\frac{2E}{c_\gd\langle y^2\rangle}.
\end{align}
Since $E$ is of order $1/T$, so is $\beta$.
The width is minimal at $t_f$,
where $1/\lambda(t_f)=\alpha=1/\lambda_f$, and the inner region carries
the whole leading cost, $\int\lambda\,\d t\simeq\pi/\sqrt{\alpha\beta}
\simeq H$. Hence $\alpha\simeq\pi^2/(\beta H^2)$ is small, of order $T/H^2$: the
minimal width is of order $\sqrt T/H$, and the peak value $\lambda_f$ of
the scale parameter is of order $H^2/T$.

\paragraph{\it Outer regions and matching.} Away from the focus, the
inner law becomes $1/\lambda\simeq\beta(t-t_f)^2$, a parabola with a
double root: the width $\lambda^{-1/2}$ grows linearly with $|t-t_f|$,
which is the form \eqref{e.struct.appell.family} of the exact collapsing
Townes solutions, for which $\lambda^{-1/2}=\lambda_0^{-1/2}|1+ct|$. When
$|t-t_f|$ is of order $T$, the solution is no longer a Townes profile,
and its extent $(M/\!\int\!\rho\,\d x)^{1/2}$ is set by the length
scales of the data, $\sqrt T$ and $\sqrt\delta$. In these two outer regions, near
$t=0$ and $t=T$, the optimal history solves the full NLS system with
the initial data, respectively the final condition, at one end, and
approaches the collapsing Townes form, with mass $c_\gd$ in the limit
$H\to\infty$, at the other. The coefficient $\beta$ is the amplitude of
this collapse, and is therefore fixed by the outer problem; by the
results above, it depends only on $I$, and in the symmetric frame the
two outer problems are mirror images of each other. Thus the three
constants of \eqref{e.upper.inner} are determined as follows:
\begin{center}
\begin{tabular}{lll}
constant & fixed by & status\\\hline
$t_f$ & time reversal in the symmetric frame, \eqref{e.struct.tf} & exact\\
$\alpha$ & $\int\lambda\,\d t\simeq H$, given $\beta$ & explicit\\
$\beta$ & matching to the outer regions & numerical
\end{tabular}
\end{center}
The outer problem is well posed and independent of $H$ at leading
order, but we have not solved it analytically. It is of the same type
as the determination of a blow-up profile from given initial data for
the critical NLS; there, the blow-up solutions of minimal mass are known
exactly, as pseudo-conformal images of the ground state
\cite{merle1993determination}, but the
analogous solutions \eqref{e.struct.appell.family} of our problem start
from a Townes profile times a Gaussian, not from the initial data
$Q=1$, so that they describe the outer solutions only near $t_f$. Numerically, $\beta\simeq2.36$
for $I=4$ (Appendix~\ref{a.numerics}).

\paragraph{\it Consequence for the subleading term.} Two further
relations close the analysis. First, at $t_f$ the profile is close to a Townes profile whose mass
$\int\d x\,\rho=\phi_0'(H)$, see \eqref{e.mass.slope}, is slightly
above $c_\gd$, i.e.\ $\rho\simeq(\phi_0'(H)/c_\gd)\,\lambda_f
R_\gd(\sqrt{\lambda_f}x)^2$. Inserting it into \eqref{e.sym.E} and using
the Pohozaev identities gives
\begin{align}
\label{e.struct.energy}
E\simeq\phi_0'(H)\,\lambda_f\Big(1-\frac{\phi_0'(H)}{c_\gd}\Big)
\simeq-\lambda_f\big(\phi_0'(H)-c_\gd\big),
\end{align}
the equality case of the sharp Gagliardo--Nirenberg inequality.
Second, the constraint $\int_0^T\lambda\,\d t\simeq H$ fixes $\alpha$.
If the inner law \eqref{e.upper.inner} held for all $t\in\R$, it would
give $\int\lambda\,\d t=\pi/\sqrt{\alpha\beta}$. On the interval
$[0,T]$, the tails $\lambda\simeq1/[\beta(t-t_f)^2]$ beyond $t=0$ and
$t=T$ are missing, which subtracts
$\beta^{-1}[t_f^{-1}+(T-t_f)^{-1}]$; the outer regions, where the inner
law no longer holds, change the result by a further amount of order
one. Altogether, $H\simeq\pi/\sqrt{\alpha\beta}-K$, with $K$ of order
one. The constraint gives $\lambda_f=1/\alpha=\beta(H+K)^2/\pi^2$, so that
the energy relation yields
$\phi_0'(H)-c_\gd\simeq-E\pi^2/[\beta(H+K)^2]$; since
$-E/\beta=c_\gd\langle y^2\rangle/2$ by \eqref{e.struct.beta}, both $E$
and $\beta$ drop out, and
\begin{align}
\label{e.struct.slope}
\phi_0'(H)-c_\gd\simeq\frac{C}{(H+K)^2},
\qquad
C=\frac{\pi^2}{2}c_\gd\langle y^2\rangle\simeq17.14 .
\end{align}
The coefficient $C$ is universal: it does not depend on $\beta$, nor on
the data. Integrating gives \eqref{e.phi0.upper.conj}, with no
logarithmic term; the constant $B$, like $K$, depends on the outer
problem, and by \eqref{e.sym.hj} the limit $E_\infty$ of the energy is
$\partial_TB$. The relations of this paragraph and of the inner region
are asymptotic, and have been checked numerically to a few percent
(Appendix~\ref{a.numerics}); a controlled derivation would require a
matched-asymptotics analysis of the inner and outer regions, which is
why \eqref{e.phi0.upper.conj} is stated as a conjecture.

\subsection{Lower tail}

The identities \eqref{e.sym.virial} and \eqref{e.sym.hj} hold in the
lower tail as well, where $\rho<0$, and so does the argument of
Section~\ref{s.sub.sym} giving $E\le0$ for flat initial data, so that
$M(t)$, now negative, is again a convex parabola. Its end values
$M(0)=\int\d x\,|x|^2P(0,x)$, for $f_\ic=1$, and
$M(T)=-u\int\d x\,|x|^2f_\fc Q(T,x)$ are determined by the data and the
final profile, and the parabola constrains the geometry of the
collapsing history. The Hamilton--Jacobi relation also gives a
testable consequence of the conjecture \eqref{e.phi0.lower.conj}. For
$f_\ic=1$ and $f_\fc=\hk_\delta$, $\phi_0$ depends on $T$ only through
$I=T/\delta$, so that $E=\delta^{-1}\partial_I\phi_0$; since the
conjectured leading term does not depend on $I$, the latter can only
enter subleading terms, e.g.\ as
$\frac{4\pi}3|H|^3/(\log|H|+\ell(I))^2$, and then
$E/\phi_0\simeq-2\ell'(I)/(\delta\log|H|)\to0$ as $H\to-\infty$.
Whether these properties can be used to prove the matching lower bound
for \eqref{e.phi0.lower.conj} is left open.

\section{Numerical solution of the tree theory}
\label{a.numerics}

We have solved the variational problem \eqref{e.phi0.var} numerically
for $f_\ic=1$ and $f_\fc=\hk_\delta$, with $T=1$ and $\delta=1/4$, in
radial geometry. The control $\rho$ is discretized on a radial grid
refined near the origin and on a time grid refined in the second half
of the interval; the forward equation for $\sfZ$ is integrated by a
positivity-preserving implicit scheme, and $\frac12\int\rho^2$ is
minimized at fixed $H$ with the exact discrete gradient, by an
augmented-Lagrangian method, with continuation in $H$. Working at fixed
$H$ rather than at fixed $u$ allows us to follow the second branch
beyond the fold. Results at three time resolutions converge, and the
values quoted below are extrapolated.

\paragraph{\it Checks.} Near $H=0$, the numerical rate function
reproduces the quadratic coefficient $1/(2A_2)$ of \eqref{e.typ.phi},
with $A_2=\log(1+T/\delta)/4\pi$ given by \eqref{e.typ.A2.heat}, and the cubic coefficient implied by the
third cumulant \eqref{e.typ.k3}, to a relative accuracy of about
$10^{-4}$ after extrapolation. The identity \eqref{e.mass.slope} holds to
numerical accuracy along all computed optimal controls.

\paragraph{\it Rate function.} The function $\phi_0$ is shown in
Figure~\ref{f.num.phi0}. In the upper tail, $\phi_0'(H)$ rises to a
maximum $\simeq6.97$ near $H\simeq2$ and then decreases slowly towards
$c_\gd$ from above ($\phi_0'\simeq6.49$, $6.29$, $6.17$, $6.09$ at
$H=4,5,6,7$). Accordingly, $\phi_0(H)-c_\gd H$, which the bounds
\eqref{e.phi0.upper.refined} allow to grow like $\log H$, is negative at
moderate $H$ and increases slowly, changing sign near $H\simeq4.5$.
Larger values of $H$, up to $H=12$, reached by working in the
time-symmetric frame of Appendix~\ref{a.structure}, are discussed in
the paragraph on the upper-tail subleading behavior below; there
$\phi_0(H)-c_\gd H$ saturates, consistently with the conjecture
\eqref{e.phi0.upper.conj}. In the lower tail, $\phi_0$ grows faster
than quadratically, with a local exponent
$\d\log\phi_0/\d\log|H|$ increasing from $2.1$ at $H=-1$ to $2.5$ at
$H\simeq-7$; the logarithmic denominator of \eqref{e.intro.lower.conj}
can only be tested at much larger $|H|$. Consistently, the ratio
$E/\phi_0$, which the Hamilton--Jacobi relation predicts to decay like
$1/\log|H|$ if \eqref{e.intro.lower.conj} holds
(Appendix~\ref{a.structure}), is still nearly constant in the computed
range, $E/\phi_0\simeq-0.53$ at $H=-1$ and $-0.58$ at $H=-6.5$.

\paragraph{\it Branch structure.} The multiplier
$u(H)=-\phi_0'(H)e^{-H}$ has a single minimum over the computed range,
$u_c\simeq-2.155$ at $H_*\simeq0.73$, see Figure~\ref{f.num.branch}.
Independently, we computed numerically the Taylor coefficients $a_k$ of
$\psi_0'(u)=e^{H(u)}=\sum_ka_ku^k$ up to $k=40$. 
Expanding $P$ and $Q$ in powers of $u$, $Q=\sum_{k\ge0}u^kQ_k$ and
$P=\sum_{k\ge1}u^kP_k$, the system \eqref{e.nls} gives at each order a
pair of linear heat equations, forward for $Q_k$ and backward for
$P_k$, with sources involving only lower orders; these are solved
numerically, order by order, on the same space-time grid as the
variational problem, and $a_k=\int\d x\,f_\fc\,Q_k(T,x)$. These coefficients reproduce
$a_1=-A_2$ and $a_2=3A_3$ (Appendix~\ref{a.var}) to about $10^{-3}$, and
obey $a_k/a_{k-1}\simeq u_c^{-1}(1-g/k)$ with $u_c=-2.162$ and
$g=1.497$, stable under changes of the fitted range of $k$: the
singularity of $\psi_0$ closest to the origin is the fold of
Appendix~\ref{a.legendre}, a branch point of order $3/2$, in agreement
with the minimum of $u(H)$.

\begin{figure}[!htbp]
\centering
\includegraphics[width=\linewidth]{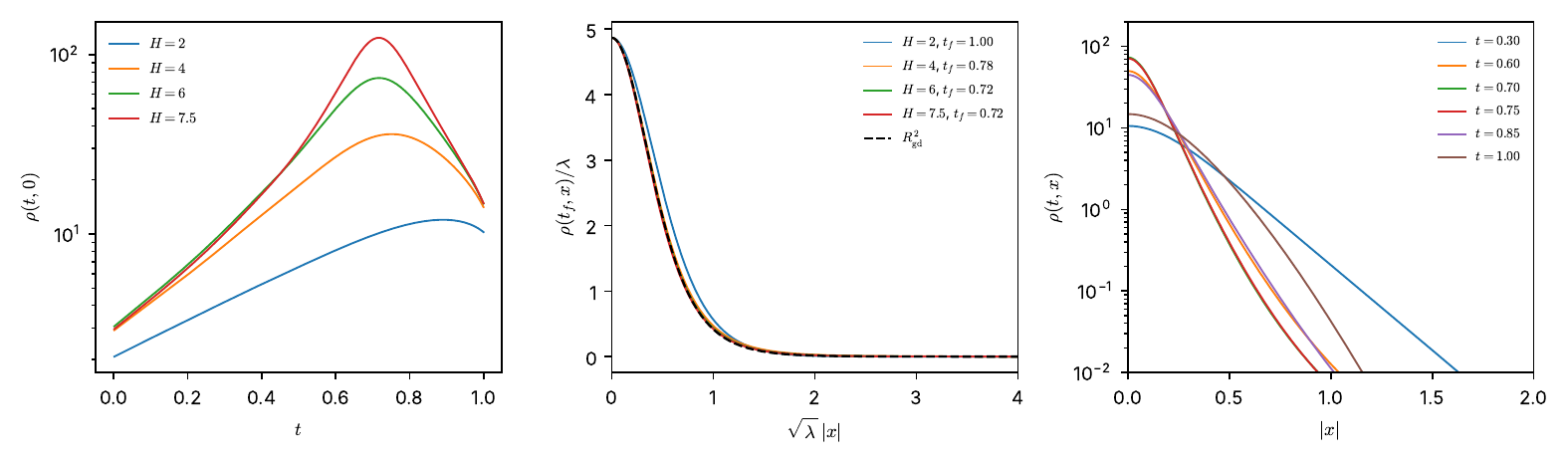}
\caption{Optimal controls in the upper tail. Left: $\rho(t,0)$ for
$H=2,4,6,7.5$; the scale parameter $\lambda(t)$ of the Townes core reaches its
maximum, i.e.\ the core is narrowest, at an intermediate time $t_f$,
see Figure~\ref{f.num.spacetime}.
Middle: the profile at the focusing time $t_f$,
rescaled as $\rho(t_f,x)/\lambda$ against $\sqrt\lambda\,|x|$, with
$\lambda$ fixed by $\rho(t_f,0)=\lambda R_\gd(0)^2$, compared with the
Townes profile $R_\gd^2$ (dashed); the cores agree to about $1\%$.
Right: snapshots of $\rho(t,x)$ at $H=6$.}
\label{f.num.upper}
\end{figure}

\paragraph{\it Optimal histories.} In the upper tail the optimal
control is, in its inner region, a Townes profile with a time-dependent
scale parameter $\lambda(t)$, rather than the stationary soliton of the
upper bound (Figures~\ref{f.num.upper} and~\ref{f.num.spacetime}). We
define $\lambda(t)$ by $\rho(t,0)=\lambda(t)R_\gd(0)^2$, which coincides
with the scale parameter in the core and is only a convention outside
it, and write $\lambda_f=\lambda(t_f)$ for its maximum. At the focusing
time $t_f$, the core coincides with
$\lambda_fR_\gd(\sqrt{\lambda_f}\,x)^2$ to about $1\%$. The peak value
$\lambda_f\simeq7.5$, $15.3$, $25.1$ at $H=4$, $6$, $7.5$ agrees within
about $15\%$ with the prediction $\lambda_f\simeq\beta(H+K)^2/\pi^2$ of
Appendix~\ref{a.structure}, with $\beta\simeq2.36$ and $K\simeq2.10$, and
$t_f\simeq0.73$, $0.71$, $0.72$ approaches the exact value $0.691$ of
\eqref{e.struct.tf} for $T/\delta=4$. The growth $\int_0^T\lambda(t)\,\d t$,
which should equal $H$ at leading order, gives
$\int_0^T\lambda(t)\,\d t/H=0.94$, $1.00$, $1.03$ at $H=4$, $6$, $7.5$.
Finally, the end values $\lambda(0)\simeq0.6$ and $\lambda(T)\simeq3$ are
essentially independent of $H$, as expected since the profile is spread
there over the length scales of the data
(Section~\ref{r.sub.soliton}).

\begin{figure}[!htbp]
\centering
\includegraphics[width=0.8\linewidth]{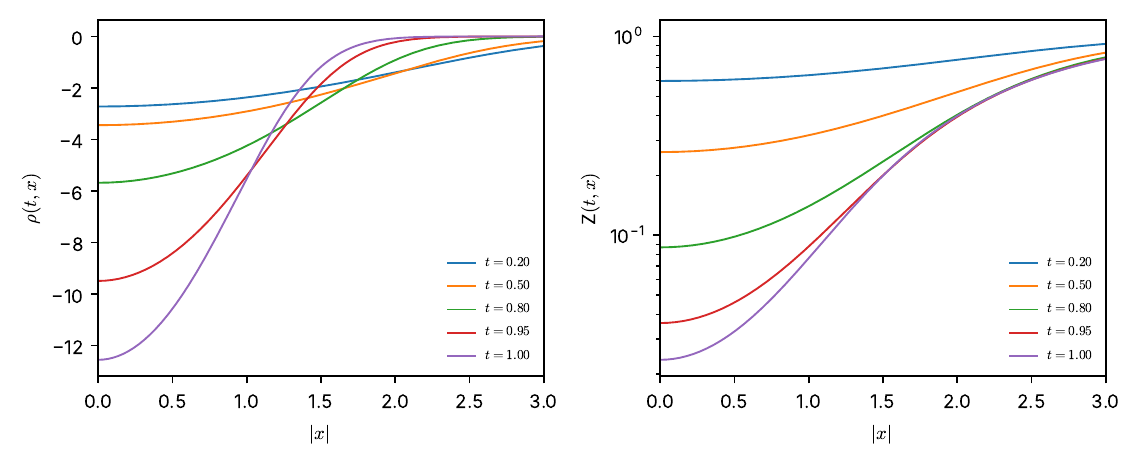}
\caption{Optimal control in the lower tail, at $H=-3$. Left:
$\rho(t,x)$, negative and growing in magnitude towards $t=T$. Right:
the corresponding $\sfZ(t,x)$, which is depleted near the origin, i.e.\
on the support of $f_\fc$.}
\label{f.num.lower}
\end{figure}

\begin{figure}[!htbp]
\centering
\includegraphics[width=\linewidth]{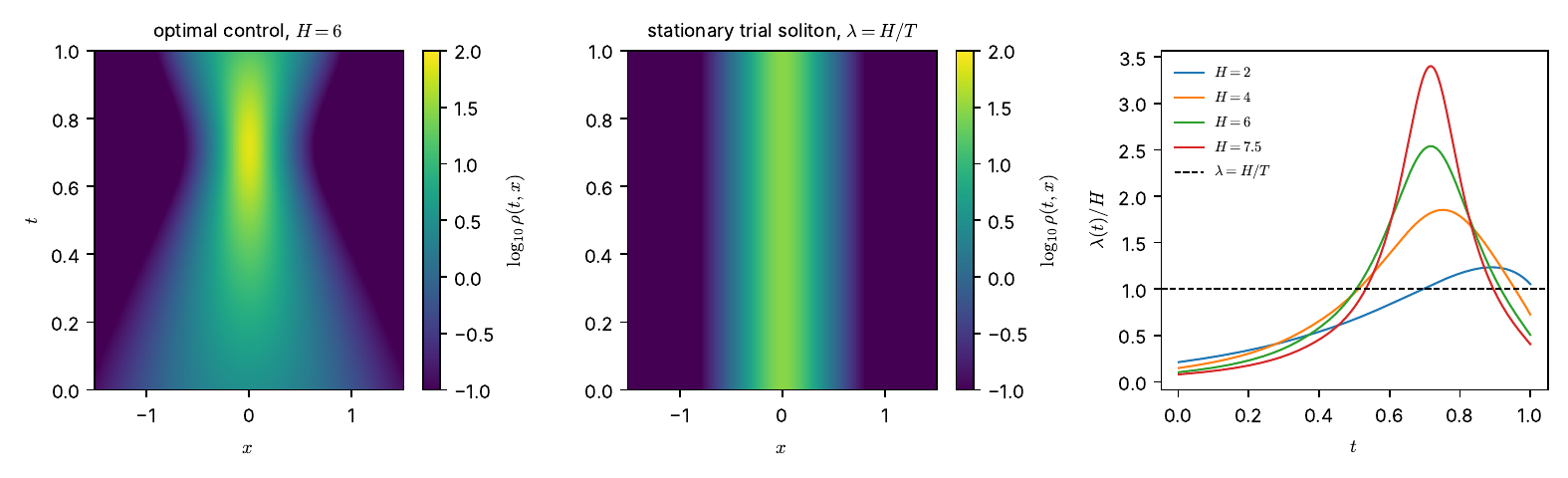}
\caption{Space-time structure of the optimal upper-tail history,
for the same data as in Figure~\ref{f.num.phi0}. Left: $\log_{10}\rho(t,x)$
for the optimal control at $H=6$. Middle: the stationary trial soliton
with the same $H$, $\lambda=H/T$. Right: the ratio $\lambda(t)/H$, for $H=2,4,6,7.5$, where the scale
parameter $\lambda(t)$ is defined by $\rho(t,0)=\lambda(t)R_\gd(0)^2$
(which is only a convention outside the core); 
the dashed line is the stationary trial soliton, $\lambda(t)/H=1/T$.
Each curve peaks at a focusing time $t_f$, which depends on $H$ and
tends to the value \eqref{e.struct.tf} as $H\to\infty$. The peak value
of the plotted ratio, $\lambda(t_f)/H$, increases with $H$: it is about
$1.9$, $2.5$, $3.3$ at $H=4$, $6$, $7.5$, i.e.\ roughly $0.45\,H/T$, so
that $\lambda(t_f)\simeq0.45\,H^2/T$. At the same time, the integral of
each curve over $[0,T]$ remains close to that of the dashed line, since
$\int_0^T\lambda\,\d t\simeq H$: the optimal history concentrates the
same total growth around $t_f$. The leading cost is the same for both
histories, see Appendix~\ref{a.structure}.}
\label{f.num.spacetime}
\end{figure}

\paragraph{\it Exact identities and symmetry.} Along all computed
optimal histories, the mass $\int\rho\,\d x$ is conserved to $10^{-13}$.
The second moment $M(t)$ is a parabola in $t$ to a relative accuracy of
$0.06$--$1.3\%$ for $H=2$--$7.5$, and $4\times10^{-5}$ at $H=-3$, and
$M''=-4E$ holds to $0.4\%$ at $H=2$ and $4$ and to $0.6\%$ at $H=-3$;
the larger deviations at $H=6$ and $7.5$ reflect the limited resolution
near the focusing time $t_f$, where the core is narrowest. There the two
terms of \eqref{e.sym.E}, $\frac12\int\nabla P\cdot\nabla Q$ and
$\frac12\int P^2Q^2$, are each of order $c_\gd\lambda_f$, much larger
than their difference $E$, so that small discretization errors in the
narrow core spoil the numerical conservation of $E$.
The Appell symmetry was checked by solving independently the problem
with $T=2$, $f_\ic=e^{-|x|^2/4}$, $f_\fc=\pi^{-1}e^{-3|x|^2/8}$, which
has the same invariant $I=4$ and the same typical value $H_c=0$ as our
reference problem, and therefore, by \eqref{e.sym.reduction} of
Section~\ref{s.sub.sym}, has exactly the same rate function for every $H$.
Numerically, the two rate functions agree to $10^{-4}$ in the upper tail
and $10^{-3}$ in the lower tail, i.e.\ within the discretization error.
Finally, solving at
$I=3,3.5,4.5,5$ and differentiating in $I$, the Hamilton--Jacobi
relation \eqref{e.sym.hj} holds to $0.2$--$0.6\%$ for $H=1$--$4$, and
with the same accuracy in the lower tail.
The prediction \eqref{e.struct.tf} was checked by solving the
problem directly in the symmetric frame of Appendix~\ref{a.structure},
with $T'=\sqrt5$ and equal Gaussian data: the optimal control is
symmetric under time reversal to $4\times10^{-4}$, focuses at $T'/2$
for all $H\ge1.5$, and reproduces $\phi_0$ of the original problem;
mapped back, its focusing time is $t_f=0.691$, in agreement with
\eqref{e.struct.tf} for $I=4$, and the focusing time measured in the
original frame, $0.78$, $0.72$, $0.72$ at $H=4$, $6$, $7.5$, approaches
this value.

\paragraph{\it Upper-tail subleading behavior.} Near the focusing time,
$1/\lambda(t)$ is well fitted by a parabola. Its curvature agrees with
the value predicted by \eqref{e.struct.beta}, where $E$ is computed
independently from \eqref{e.sym.E} at early times: we find
$E\simeq-4.10$ at both $H=4$ and $H=6$, hence
$\beta=-2E/(c_\gd\langle y^2\rangle)\simeq2.36$, while the fitted
curvature is $2.35$ at $H=4$ and $2.40$ at $H=6$, i.e.\ the agreement is
$0.4\%$ and $2\%$. The relation \eqref{e.struct.energy} between the
energy and the profile at the focusing time, with $\lambda_f$ and
$\phi_0'(H)$ measured independently, holds to about $10\%$, limited by
the resolution near $t_f$ and by the smallness of $\phi_0'(H)-c_\gd$.
We estimate the
constant $K$ of \eqref{e.struct.slope} by its truncation part,
$K\simeq\beta^{-1}[t_f^{-1}+(T-t_f)^{-1}]$, which accounts for the
tails of the inner law cut off by the interval $[0,T]$
(Appendix~\ref{a.structure}, paragraph ``Consequence for the subleading
term''); with the value $\beta\simeq2.36$ just obtained and the measured
focusing time $t_f\simeq0.72$, this gives $K\simeq2.10$. With this value, the
conjecture \eqref{e.phi0.upper.conj} can be tested quantitatively. To
reach large $H$, we solved the problem in the time-symmetric frame of
Appendix~\ref{a.structure}, with $T'=\sqrt5$ and equal Gaussian data,
which has the same invariant $I=4$ and hence the same $\phi_0$. There
the optimal control is symmetric under time reversal and focuses at
$T'/2$, so that only its first half has to be computed, on a time grid
refined near the focusing time, with steps $\d t\le\eta/\rho(t,0)$. Two
resolutions, $\eta=0.03$ and $\eta=0.015$ with the base step halved,
were used, and the results extrapolated linearly in the step. The
computed slopes $\phi_0'(H)$, obtained directly from the conserved mass
\eqref{e.mass.slope}, compare as follows with the parameter-free
prediction \eqref{e.struct.slope} and with the slope $c_\gd+1.93/H$ of
the best logarithmic fit $\phi_0\simeq c_\gd H+1.93\log H+{\rm const}$
to the data for $H\le7$:
\begin{center}
\begin{tabular}{c|ccc|cc}
$H$ & $\eta=0.03$ & $\eta=0.015$ & extrapolated
& $c_\gd+\frac{C}{(H+K)^2}$ & $c_\gd+\frac{1.93}{H}$\\\hline
6 & 6.062 & 6.116 & 6.170 & 6.112 & 6.172\\
9.5 & 5.879 & 5.933 & 5.987 & 5.978 & 6.054\\
12 & 5.831 & 5.885 & 5.939 & 5.937 & 6.011
\end{tabular}
\end{center}
At $H=9.5$ and $12$ the extrapolated slopes $\phi_0'(H)$ agree with
\eqref{e.struct.slope} to $0.15\%$ and $0.03\%$, while the logarithmic
fit misses them. A sharper test uses three combinations of the data,
\begin{center}
\begin{tabular}{c|ccccc}
$H$ & 4 & 6 & 8 & 10 & 12\\\hline
$\phi_0-c_\gd H+C/(H+K)$ & 2.588 & 2.801 & 2.872 & 2.897 & 2.906\\
$(\phi_0'-c_\gd)(H+K)^2$ & 23.7 & 20.9 & 19.2 & 18.2 & 17.6\\
$(\phi_0'-c_\gd)\,H$ & 2.55 & 1.92 & 1.50 & 1.24 & 1.06
\end{tabular}
\end{center}
which discriminate between the two hypotheses. If
\eqref{e.phi0.upper.conj} holds, with the correction $-C/(H+K)$ implied
by \eqref{e.struct.slope}, the first row tends to the constant $B$, the
second to $C\simeq17.14$, and the third to zero. If instead $\phi_0$
contained a term $A\log H$ with $A\ne0$, the first row would grow like
$A\log H$, the second like $AH$, and the third would tend to $A$. The
data show the first row converging to $B\simeq2.91$, the second
decreasing towards $C$, and the third decreasing steadily, all
consistent with the conjecture. The coarser run alone dips below
$c_\gd$ for $H\gtrsim11$, a resolution effect which disappears in the
extrapolation; the extrapolated slopes carry an uncertainty of a few
hundredths. These data support \eqref{e.phi0.upper.conj} over the whole
computed range; a third resolution and larger values of $H$ would make
the test sharper.

\bibliographystyle{unsrt}
\bibliography{refs}

\end{document}